\documentclass[journal]{IEEEtran}

\usepackage{cite}
\usepackage{amsmath,amssymb}
\usepackage{graphicx}
\usepackage{booktabs}
\usepackage{tabularx}
\usepackage{array}
\usepackage{ragged2e}
\usepackage{multirow}
\usepackage{stfloats}
\usepackage{afterpage}
\usepackage{morefloats}
\usepackage{xcolor}
\usepackage{tikz}
\usepackage{needspace}
\usetikzlibrary{arrows.meta,positioning,calc,fit,backgrounds}
\definecolor{accessblue}{cmyk}{1,0.3,0,0.2}
\PassOptionsToPackage{hyphens}{url}
\usepackage[hidelinks]{hyperref}
\makeatletter
\g@addto@macro{\UrlBreaks}{\UrlOrds}
\makeatother
\newcolumntype{L}[1]{>{\RaggedRight\arraybackslash}p{#1}}
\newcolumntype{C}[1]{>{\Centering\arraybackslash}p{#1}}
\newcolumntype{Y}{>{\RaggedRight\arraybackslash}X}
\newcommand{\tabnote}[1]{\par\vspace{3pt}{\scriptsize\raggedright #1\par}}

\newcommand{\hbfull}{\tikz[baseline=-0.6ex]\fill[black] (0,0) circle (0.8ex);}
\newcommand{\hbhalf}{\tikz[baseline=-0.6ex]{\draw[black,line width=0.45pt] (0,0) circle (0.8ex);\fill[black] (0,0) -- (90:0.8ex) arc (90:270:0.8ex) -- cycle;}}
\newcommand{\hbnone}{\tikz[baseline=-0.6ex]\draw[black,line width=0.45pt] (0,0) circle (0.8ex);}

\definecolor{fgdark}{HTML}{1D4670}
\definecolor{fgmid}{HTML}{6690D9}
\definecolor{fglight}{HTML}{DFEAFC}
\definecolor{fgpale}{HTML}{F2F6FD}
\definecolor{fgink}{HTML}{0B0B0B}
\definecolor{fggray}{HTML}{8A8A85}

\tikzset{
  chainbox/.style   = {draw=fgdark, line width=0.5pt, fill=fgpale, rounded corners=1.5pt,
                       align=center, inner sep=2.2pt, font=\scriptsize},
  codebox/.style    = {draw=none, align=center, inner sep=1.2pt, font=\tiny, text=fgink},
  stagebox/.style   = {draw=fgdark, line width=0.5pt, fill=fglight, rounded corners=1.5pt,
                       align=center, inner sep=2.2pt, font=\scriptsize},
  plainbox/.style   = {draw=fggray, line width=0.4pt, fill=white, rounded corners=1.5pt,
                       align=center, inner sep=2.2pt, font=\scriptsize},
  flowarr/.style    = {-{Stealth[length=4pt,width=3pt]}, draw=fgdark, line width=0.6pt},
  weakarr/.style    = {-{Stealth[length=4pt,width=3pt]}, draw=fggray, line width=0.5pt, dashed},
  custody/.style    = {draw=fgdark, fill=white, line width=0.5pt, inner sep=1pt,
                       minimum size=4.5pt, font=\tiny},
}

\begin{document}

\title{Beyond the Attack Surface: A Lifecycle Survey of Printed Circuit Board Assembly Security, Accountability, and Assurance}
\author{Xavier Ramus\textsuperscript{*}, Parsa Mirfasihi\textsuperscript{*}, Muhtasim Alam Chowdhury, Md Sadman Shahil, Josh Dean, Sujan Ghimire, Pratik Satam, and Soheil Salehi%
\thanks{The authors are with the School of Electrical, Computing, and Software Engineering, The University of Arizona, Tucson, AZ, USA.}%
\thanks{Corresponding authors: Parsa Mirfasihi
(email: parsamirfasihi@arizona.edu) and Soheil Salehi (email: ssalehi@arizona.edu).}}
\maketitle

\begin{abstract}
Printed Circuit Board Assemblies (PCBAs) pass through design houses, tool vendors, material and component suppliers, fabricators, assemblers, provisioning services, distributors, operators, and recyclers. 
Each of these organizations can introduce a security exposure that a subsequent organization must detect.
This survey is organized around the lifecycle stage at which an exposure originates rather than around attack technique. It follows one analytical chain, from lifecycle stage to exposure, attack mechanism, consequence, responsible actor, control, verification evidence, and residual gap. This chain is applied to eight lifecycle stages, thirteen exposure classes, seven consequence classes, and nine control categories, with adversary access and capability rated by the attack-potential factors of ISO/IEC~18045.
Each control is mapped to clauses of SAE AS5553E, AS6081A, AS6171A, IPC-1791E, IPC-1782B, NIST SP~800-53 Rev.~5, IEC~62443-4-2, and ISO/IEC~19790. The evidence behind each control category is graded on a five-level scale that distinguishes a single demonstration from a standardized test method. We code 107 primary works and report where the literature sits.
37 of the works address field access and 42 address manufacturing, whereas no work treats raw materials as an adversarial exposure, 8 address tier-1 provisioning, and 12 address end of life and recycling. Because publication count measures research attention rather than risk, we define an ordinal exposure-salience index over exposure diversity, accessibility, required capability, documented consequence, control-evidence deficit, and incident evidence. The index places sub-tier sourcing, warehousing and distribution, and field access jointly highest and ranks manufacturing sixth although it is the most studied stage. 
Four residual exposures left open by the literature receive extended technical treatment: inspection coverage on multilayer and high-density assemblies, provenance that scales beyond the immediate supplier, integrity of the board design toolchain, and attestation spanning the full lifecycle rather than boot alone.
The survey also examines two related governance gaps: the need for independent validation and scheduled maintenance of the standards crosswalk, and the unassigned responsibilities that arise at organizational handoffs between separate standards communities. The final analysis synthesizes these findings with the runtime-control, evidence, standards, and incident results into six open problems organized across five assurance domains. The first domain is physical hardware assurance. The second domain pertains to  firmware, EDA, and provisioning assurance. The third domain encompasses runtime and continuous assurance. The fourth domain is supply-chain provenance and custody. The fifth domain pertains to standards, governance, and evidence infrastructure. Large Language Models (LLMs) are considered only within the final domain as bounded evidence-integration aids subordinate to deterministic verification and accountable review.
\end{abstract}

\begin{IEEEkeywords}
Printed circuit board assembly, hardware security, supply-chain security, lifecycle assurance, counterfeit electronics, provenance, attestation, hardware inspection, design toolchain security, large language models.
\end{IEEEkeywords}

\section{Introduction}\label{sec:intro}
\IEEEPARstart{A}{} Printed Circuit Board Assembly (PCBA) is the point at which a design released as machine-readable files, components bought from independent suppliers, a board fabricated by a third party, firmware, and cryptographic identities become one operational system. Between design release and disposal, every organization that handles the assembly can observe, copy, substitute, or alter part of it, and the record of such events is extensive. A 2012 investigation by the U.S. Senate Armed Services Committee identified about 1,800 cases of suspect counterfeit electronic parts in the defense supply chain, involving more than one million parts supplied through more than 650 companies~\cite{SASC2012Counterfeit}. The U.S. Department of Commerce reported that detected counterfeit incidents rose from 3,868 in 2005 to 9,356 in 2008~\cite{BIS2010Counterfeit}. Recycled and remarked components, which are typically harvested from discarded boards, account for more than 80\% of counterfeit incidents~\cite{Guin2014ProcIEEE}. Deliberate board-level modification is also documented. Two counterfeit Cisco Catalyst 2960-X switches analyzed in 2020 defeated the platform's secure-boot authentication, one with add-on circuitry wired to a boot EEPROM and the other with a redesigned board that replaced the EEPROM with an unmarked integrated circuit~\cite{Janushkevich2020FakeCisco}, and a U.S. court sentenced the operator of a counterfeit Cisco equipment business to 78 months in prison after the scheme generated more than US\$100 million in revenue~\cite{DOJ2024Aksoy}.

Public discussion has also relied on contested reports. A 2018 account of implants on server motherboards~\cite{Robertson2018BigHack} was denied by the companies it named and has not been independently confirmed. It is therefore treated here as a contested case report rather than verified evidence, while subsequent work analyzed the technical feasibility and detection of such implants~\cite{Mehta2020BigHack}. Harrison, Jessurun, and Tehranipoor~\cite{Harrison2025SoK} showed that the attacks most often cited as motivation for PCBA security research trace to missing security architecture and to implementation errors, and that many proposed tamper-detection methods target attacks that sound architecture already prevents. This survey adopts that position. Secure architecture and implementation discipline are the first line of defense, and inspection, provenance, and tamper sensing are justified where an exposure remains after architecture has been applied.

\subsection{Why Technique-Centered Organization Is Insufficient}
The established surveys organize the field by technique. Trojan surveys classify malicious modifications by insertion phase, trigger, and payload~\cite{Tehranipoor2010Survey,Karri2010Trustworthy,Bhunia2014Trojan,Xiao2016Trojans}. Counterfeit surveys classify fraudulent parts and the tests that find them~\cite{Guin2014ProcIEEE}. Reverse-engineering surveys classify imaging and image-analysis methods~\cite{Quadir2016Survey,Botero2021Tutorial}. Test-infrastructure surveys classify threats by test standard~\cite{Valea2019Survey}. And, signal-injection surveys classify attacks by coupling mechanism~\cite{Giechaskiel2020Taxonomy}. Each is authoritative within its technique, and together they describe most of what an adversary can do to a board.

What they do not answer is the question an engineering organization has to answer. Given a specific exposure, where in the lifecycle did it enter, which organization was able to prevent or detect it, which control was available to that organization at that point, what evidence would show that the control operated, and what is left over when it did not. Technique-centered organization cannot answer this because one technique appears at several stages under different owners, and one stage hosts several unrelated techniques. X-ray tomography, for example, is an attacker's reconstruction method at S7 and a verifier's inspection method at S5, and the two uses are governed by different actors, different economics, and different standards. Conversely, the single decision to route an unauthenticated bus is made once at design and is then inherited, unchanged, by fabricators, distributors, and every operator for the life of the product.

\begin{figure*}[!htb] 
\centering 
\includegraphics[ width=0.75\textwidth]{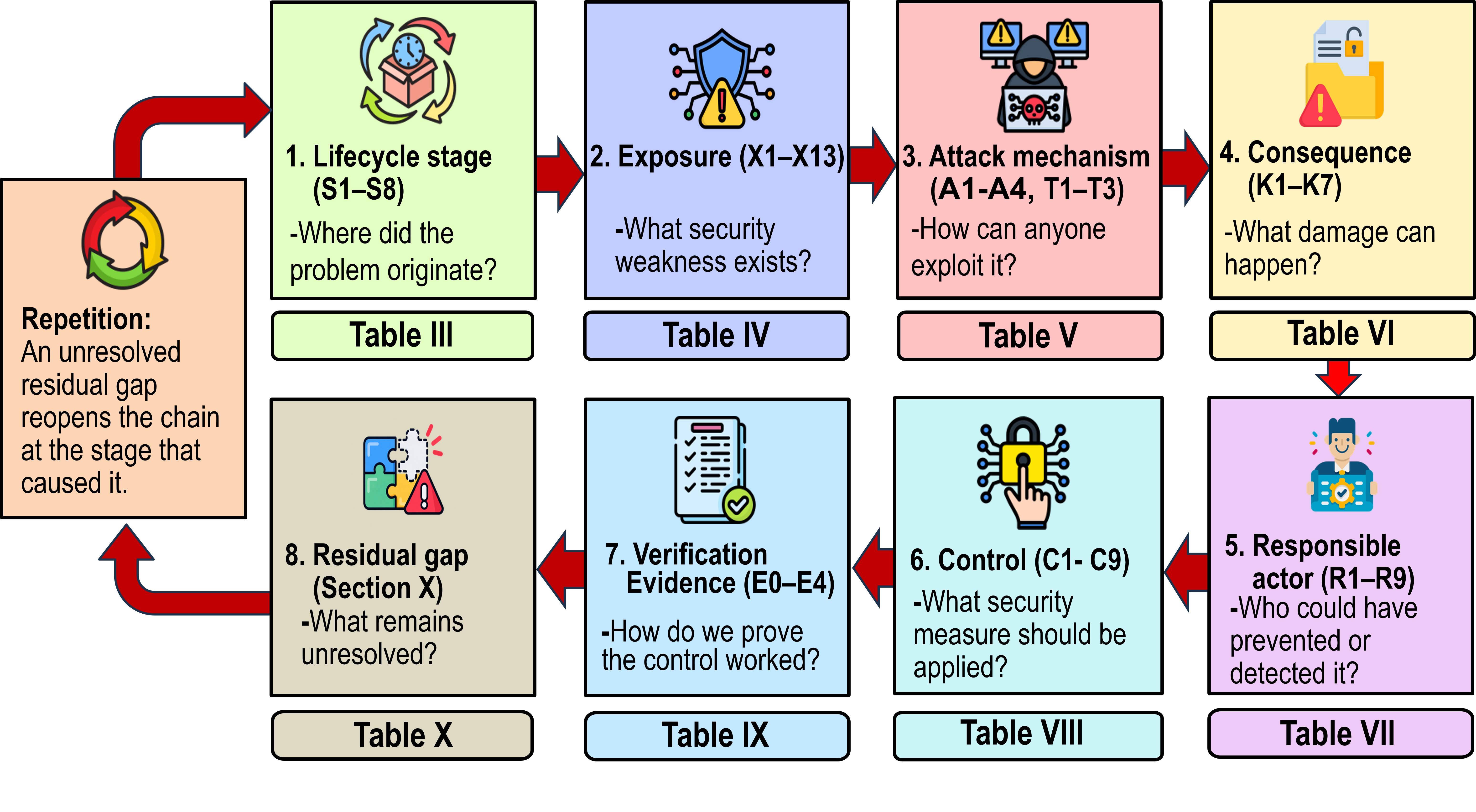}
\vspace{-1.0em}
\caption{The analytical chain used throughout this survey. The lifecycle stage at which an exposure is introduced is the primary axis. Access class, capability tier, attack technique, control category, and evidence grade are secondary dimensions attached to it. The stage at which an exposure is discovered is recorded separately from the stage at which it was introduced.} 
\label{fig:chain} 
\vspace{-1.5em}
\end{figure*}

The consequence is a systematic accountability gap. Exposures are usually discovered at a stage later than the one that created them, and a survey organized by the point of discovery assigns responsibility to whoever was holding the board when the failure surfaced. The counterfeit switches were found by an operator after a software upgrade failed, years after the counterfeiter built them and after the buyer's procurement function accepted them from a non-authorized channel~\cite{Janushkevich2020FakeCisco}. The authentication bypass tracked as CVE-2021-22681 in Rockwell Automation controllers stems from a key held in recoverable form by the engineering software, a design decision disclosed in 2021~\cite{CISA2021Rockwell} and exploited in July 2026 against more than 30 water and wastewater systems in Minnesota~\cite{Belmonte2026Water}. In neither case could the organization that discovered the problem have prevented it.

Standards address parts of the problem in isolation and are written by communities that do not share a vocabulary. SAE AS5553E and AS6081A govern counterfeit avoidance by equipment manufacturers and by independent distributors~\cite{SAE_AS5553E,SAE_AS6081A}, IPC-1791E governs trusted design, fabrication, and assembly organizations~\cite{IPC_1791E}, NIST SP~800-161r1 tailors supply-chain risk-management controls~\cite{Boyens2024SP800161}, IEC~62443-4-2 states component requirements for industrial systems~\cite{IEC62443_4_2}, and the U.S. Department of Defense funds evidence-based microelectronics assurance~\cite{OUSD2026TAM}. No prior survey maps PCBA exposures to the clauses of these documents, states which actor each clause binds, or measures how the literature is distributed across the stages where exposures originate.

\subsection{Research Questions and Contributions}
To systematically analyze PCBA security exposures, this survey examines how vulnerabilities originate, are exploited, and are addressed across the lifecycle. Fig.~\ref{fig:chain} illustrates the analytical chain
linking lifecycle exposures to their consequences, responsible actors, controls, verification evidence, and residual gaps.

The lifecycle stage is the primary axis throughout. Attack techniques, adversary capability, inspection methods, standards, datasets, and emerging automation are secondary dimensions used to explain what happens at a stage. Six research questions follow the chain and are answered in the sections indicated.

\begin{itemize}
\item \textbf{RQ1.} At which lifecycle stages are PCBA security exposures introduced, and what classes of exposure characterize each stage? (Sections~\ref{sec:model} and~\ref{sec:exposures})
\item \textbf{RQ2.} Which attack mechanisms exploit those exposures, and which consequences do they produce? (Section~\ref{sec:exposures})
\item \textbf{RQ3.} Which actor is able to control each exposure, and where does responsibility fail to transfer between organizations? (Sections~\ref{sec:exposures} and~\ref{sec:standards})
\item \textbf{RQ4.} Which controls are available at each stage, what evidence demonstrates that they operated, and how strong is that evidence? (Sections~\ref{sec:mitigation} and~\ref{sec:inspection})
\item \textbf{RQ5.} How is the literature distributed across stages, exposure classes, consequence classes, and controls, and which stages deserve attention that publication counts alone do not identify? (Section~\ref{sec:findings})
\item \textbf{RQ6.} Which residual gaps remain after the available controls and evidence are applied, how do those gaps recur across the lifecycle, and which bounded forms of evidence-integration automation could reduce them without replacing deterministic verification or accountable assurance decisions? (Section~\ref{sec:open})
\end{itemize}

\begin{figure*}[!htb] 
\centering 
\includegraphics[ width=0.85\textwidth, keepaspectratio ]{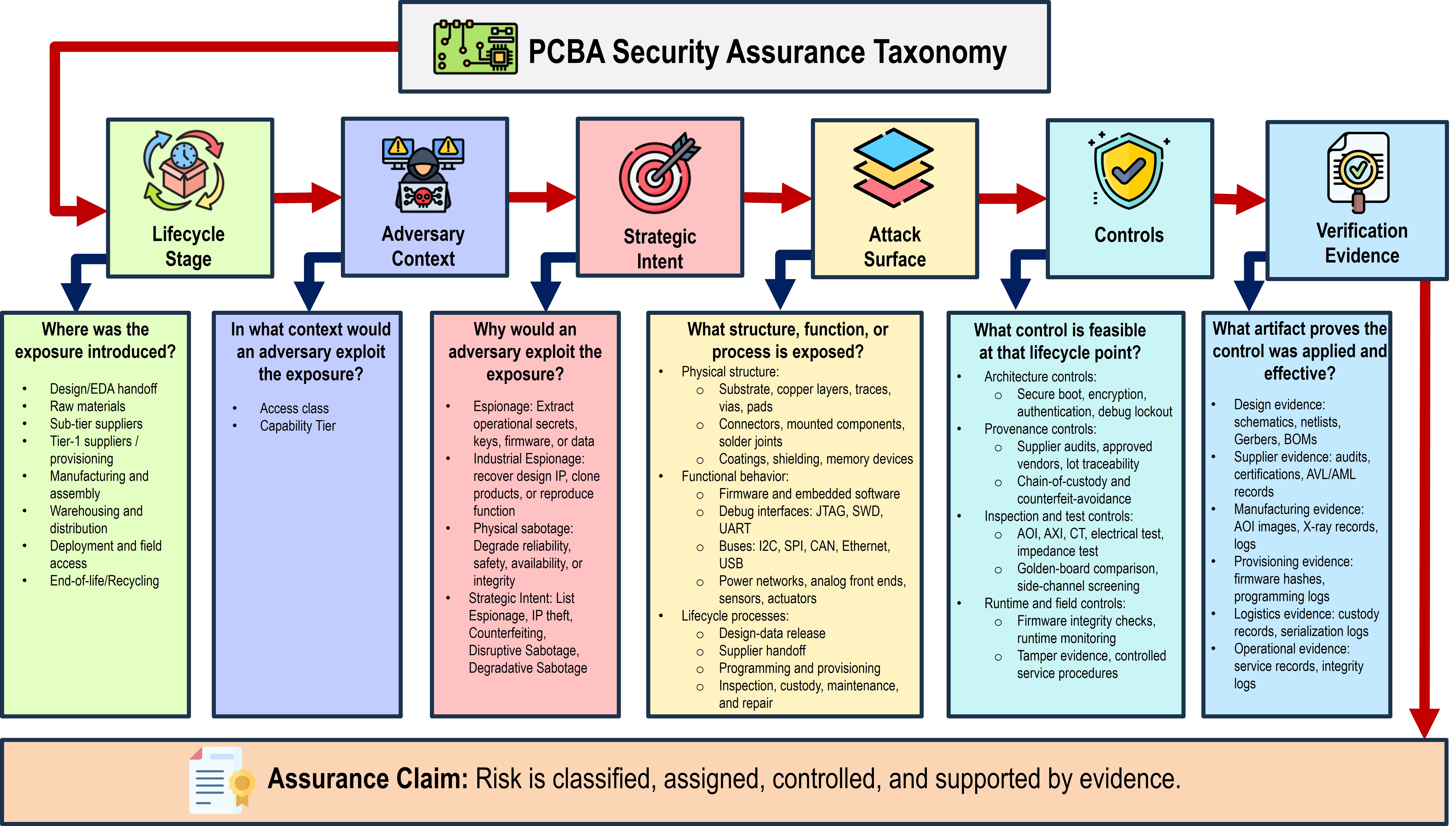} 
\vspace{-0.8em}
\caption{PCBA security assurance taxonomy. Lifecycle stage, adversary context, strategic intent, attack surface, controls, and verification evidence form a traceable sequence from exposure identification to an evidence-supported assurance claim.}
\label{fig:taxonomy} 
\vspace{-1.5em}
\end{figure*}

The contributions are as follows.
\begin{enumerate}
\item A lifecycle exposure model with eight stages, thirteen exposure classes, and seven consequence classes, combined with four adversary access classes and three capability tiers grounded in the attack-potential factors of ISO/IEC~18045 as applied by the Joint Interpretation Library~\cite{ISO18045,JIL2023AttackPotential} (Section~\ref{sec:model}).
\item A stage-by-stage analysis of where exposures originate, which attacks they enable, which consequences follow, and which actor holds each one, including four topics that previous PCBA surveys leave open. These are the integrity of the board design toolchain (Section~\ref{sec:toolchain}), inspection coverage on multilayer and high-density assemblies (Section~\ref{sec:hdi}), provenance that scales past the immediate supplier (Section~\ref{sec:ntier}), and attestation spanning the whole lifecycle rather than boot alone (Section~\ref{sec:attest}).
\item A control-to-exposure mapping in which every control carries the evidence it produces and a five-level grade for the strength of that evidence, so that a conceptual match is never read as a demonstrated one (Sections~\ref{sec:mitigation} and~\ref{sec:inspection}).
\item A coded corpus of 107 primary works and a quantitative account of research concentration by stage, exposure class, consequence class, and control, with an explicit separation between corpus results and interpretation (Section~\ref{sec:findings}).
\item An ordinal exposure-salience index that makes the phrase ``most vulnerable stage'' defensible by defining what it is computed from, and which ranks the stages differently from publication counts (Section~\ref{sec:salience}).
\item A clause-level crosswalk together with a responsibility alignment across the standards communities that own the clauses, and a maintenance and independent-validation protocol for the crosswalk itself (Section~\ref{sec:standards}).
\item Three documented incidents are traced end to end through the lifecycle chain to test whether the exposure, actor, control, evidence, and standards mappings remain coherent when applied to field evidence (Section IX). The residual gaps established by the lifecycle, control, corpus, standards, and incident analyses are then synthesized into six open problems across five assurance domains (Section X). Four of these problems are given an extended technical treatment in earlier sections. Runtime continuous assurance and evidence integration are synthesized from the control-coverage, evidence-maturity, dataset, standards, and incident findings. Large language models are examined in Section X-F only as one candidate implementation mechanism within OP6, with deterministic verification and accountable review retained as the assurance authority.
\end{enumerate}

Table~\ref{tab:prior} positions this survey against prior work. Section~\ref{sec:method} describes the corpus and its validity limits, and Section~\ref{sec:conclusion} states the principal findings.
Section~\ref{sec:open} closes the analytical chain by deriving six open problems from the residual exposures, incomplete lifecycle bindings, evidence limitations, standards seams, and documented incidents established in Sections III–IX. The problems are organized into five assurance domains rather than as a new taxonomy, and emerging language-model assistance is considered only within evidence integration, subordinate to deterministic verification.
Fig.~\ref{fig:taxonomy} summarizes the broader PCBA security assurance framework.


\begin{table*}[!tb]
\centering
\caption{Comparison With Prior Surveys and Systematizations Along the Analytical Chain}
\label{tab:prior}
\footnotesize
\setlength{\tabcolsep}{3.2pt}
\renewcommand{\arraystretch}{1.12}
\begin{tabularx}{\textwidth}{@{}L{2.65cm}YC{1.5cm}C{1.35cm}C{1.7cm}C{1.5cm}C{1.35cm}C{1.4cm}C{1.5cm}@{}}
\toprule
Work & Organizing axis & Stage is primary axis & Exposure classes & Consequence model & Actor responsibility & Evidence grading & Clause mapping & Corpus quantification \\
\midrule
Tehranipoor and Koushanfar~\cite{Tehranipoor2010Survey} & Trojan class and detection technique & \hbnone & \hbnone & \hbhalf & \hbnone & \hbnone & \hbnone & \hbnone \\
Karri et al.~\cite{Karri2010Trustworthy} & Insertion phase, abstraction, activation, effect, location & \hbhalf & \hbnone & \hbhalf & \hbnone & \hbnone & \hbnone & \hbnone \\
Bhunia et al.~\cite{Bhunia2014Trojan} & Trojan attacks and countermeasure type & \hbhalf & \hbnone & \hbhalf & \hbnone & \hbnone & \hbnone & \hbnone \\
Guin et al.~\cite{Guin2014ProcIEEE} & Counterfeit type, detection, and avoidance & \hbhalf & \hbhalf & \hbhalf & \hbhalf & \hbhalf & \hbhalf & \hbhalf \\
Quadir et al.~\cite{Quadir2016Survey} & Reverse engineering at chip, board, and system level & \hbnone & \hbnone & \hbnone & \hbnone & \hbnone & \hbnone & \hbnone \\
Xiao et al.~\cite{Xiao2016Trojans} & Hardware Trojans by adversarial model & \hbhalf & \hbnone & \hbhalf & \hbnone & \hbnone & \hbnone & \hbnone \\
Valea et al.~\cite{Valea2019Survey} & Test infrastructure by IEEE test standard & \hbnone & \hbnone & \hbnone & \hbnone & \hbnone & \hbhalf & \hbnone \\
Giechaskiel and Rasmussen~\cite{Giechaskiel2020Taxonomy} & Out-of-band signal injection by coupling mechanism & \hbnone & \hbnone & \hbhalf & \hbnone & \hbnone & \hbnone & \hbnone \\
Mehta et al.~\cite{Mehta2020BigHack} & PCB implants from attacker and investigator views & \hbhalf & \hbhalf & \hbnone & \hbnone & \hbnone & \hbnone & \hbhalf \\
Botero et al.~\cite{Botero2021Tutorial} & Imaging and image-analysis challenges & \hbnone & \hbnone & \hbnone & \hbnone & \hbhalf & \hbnone & \hbhalf \\
Harrison et al.~\cite{Harrison2025SoK} & Architectural root cause and mitigability & \hbhalf & \hbhalf & \hbhalf & \hbhalf & \hbhalf & \hbnone & \hbnone \\
\midrule
This survey & Lifecycle stage, then exposure, consequence, actor, control, and evidence & \hbfull & \hbfull & \hbfull & \hbfull & \hbfull & \hbfull & \hbfull \\
\bottomrule
\end{tabularx}
\tabnote{\hbfull\ systematic treatment. \hbhalf\ partial or incidental treatment. \hbnone\ not treated. \emph{Stage is primary axis} means that the work is organized by the lifecycle stage at which an exposure originates rather than by technique. \emph{Evidence grading} means that the strength of the evidence behind a control is stated on a defined scale rather than asserted.}
\end{table*}

\section{Survey Methodology and Literature Corpus}\label{sec:method}
This section states how the corpus was assembled and coded, and what the resulting counts can and cannot support. The counts themselves are reported in Section~\ref{sec:findings}.

\subsection{Scope}
The survey covers exposures that involve the board, the components mounted on it, its interfaces, its firmware and provisioning, the tools and files from which it is produced, and the records that describe its provenance. Transistor-level fabrication attacks are treated only where their effect is inherited by the board, and software attacks only where they depend on board-level firmware, debug, or boot mechanisms. Contested incidents are used only for the mechanisms they illustrate. Attack mechanisms are described at the level needed to select a control, without exploitation procedures.

\subsection{Search and Selection}
We searched IEEE Xplore, the ACM Digital Library, the IACR ePrint archive and the IACR Transactions on Cryptographic Hardware and Embedded Systems, the USENIX Security and NDSS proceedings, and arXiv. Queries combined the terms \emph{printed circuit board}, \emph{PCB}, \emph{PCBA}, \emph{board level}, \emph{hardware Trojan}, \emph{counterfeit}, \emph{recycled}, \emph{tamper}, \emph{reverse engineering}, \emph{side channel}, \emph{fault injection}, \emph{provenance}, \emph{traceability}, \emph{attestation}, \emph{design toolchain}, and \emph{large language model}. Backward and forward snowballing started from the reference lists of the systematization by Harrison et al.~\cite{Harrison2025SoK} and of the surveys in Table~\ref{tab:prior}. Standards, regulations, and government reports were obtained from the issuing bodies.

The search window is 2010 to 2026, so that the corpus represents contemporary supply chains, current inspection technology, and modern assurance practice. Work published before 2010 was admitted without restriction when it established an attack or defense area, gave the original demonstration of a technique still in use, defined a threat model that later work relies on, or is repeatedly treated as authoritative. That rule admits, among others, the first demonstration that display emanations can be reconstructed at a distance~\cite{vanEck1985}, differential power analysis~\cite{Kocher1999DPA}, fault attacks on public-key signatures~\cite{Boneh1997Faults}, the analysis of tamper-resistant devices~\cite{Anderson1996Tamper,Weingart2000Physical}, the conductive-anodic-filament failure mechanism~\cite{Lando1979CAF}, moisture-induced package cracking~\cite{Kitano1988Cracking}, and the compiler-level trust argument that a toolchain can subvert everything built with it~\cite{Thompson1984Trust}. An original source is never replaced by a later survey merely because it predates the window. The resulting distribution is dominated by recent work. 47 of the 107 coded works appeared in 2020 or later, and 11 before 2010.

A work entered the \emph{analysis corpus} if its primary contribution is an attack, a defense, an inspection or verification method, a threat model, a dataset or benchmark, a security analysis, or an incident analysis that applies to PCBAs or to the board-mounted components, interfaces, firmware, and design files through which PCBAs are attacked. Standards, regulations, acquisition instruments, weakness catalogs, textbooks, news reports, and reliability studies that describe a failure mechanism without modeling an adversary are cited as \emph{supporting sources} and are excluded from the corpus. The laminate, solder-joint, and moisture literature is a good example of supporting sources. The corpus contains 107 works and the bibliography 177 entries in total, of which 70 are supporting sources. Every bibliographic record was checked against the publisher record, the digital object identifier registry, or the issuing organization.

\subsection{Coding Scheme}
\begin{figure}[!htb] 
\centering 
\includegraphics[ width=0.80\columnwidth,
    keepaspectratio]{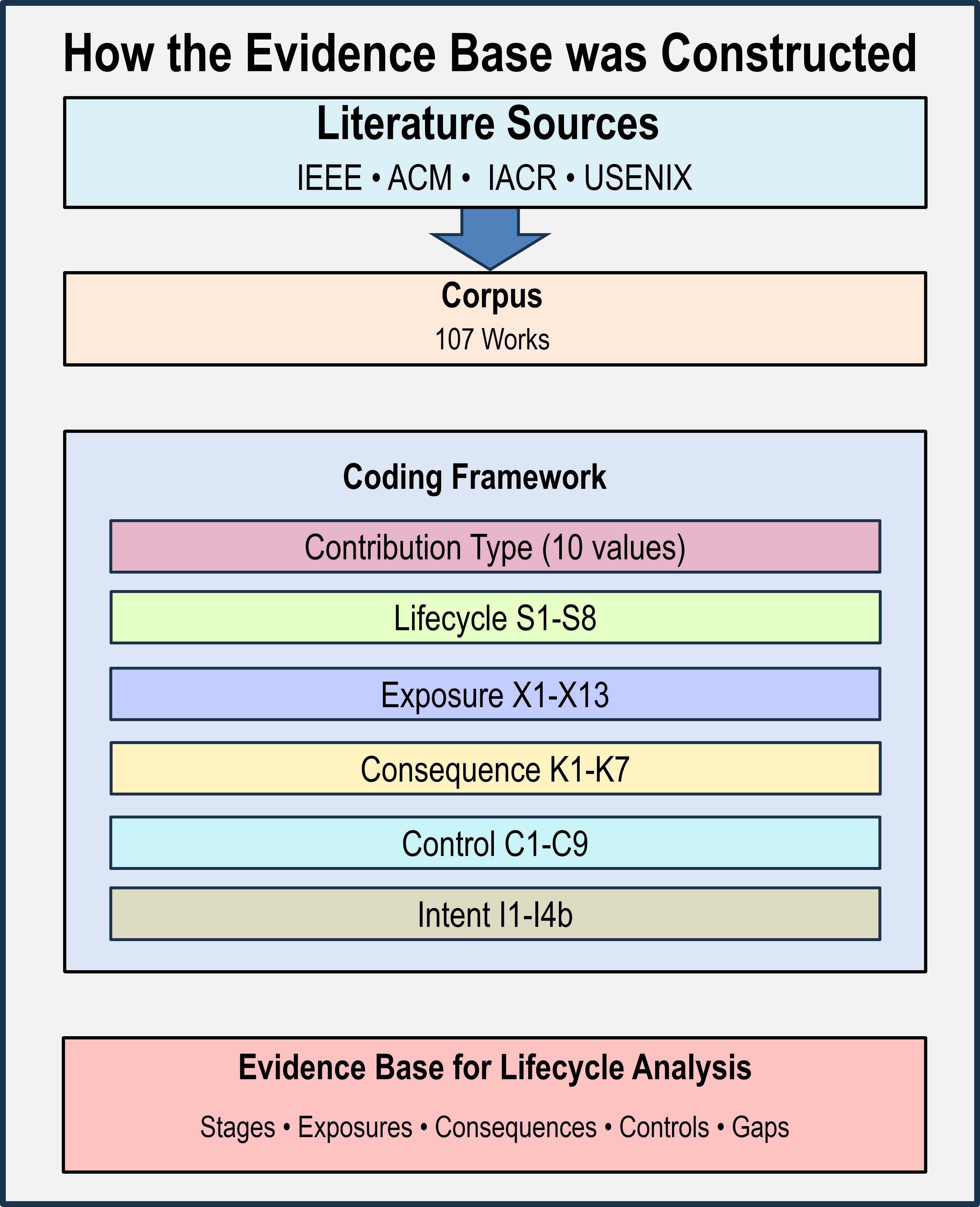}
    \vspace{-0.5em}
\caption{Construction of the survey evidence base. Literature sources are filtered into the coded analysis corpus and classified by contribution type, lifecycle stage, exposure class, consequence class, control category, and strategic intent. Standards, regulations, and other supporting sources are excluded from the corpus but inform the lifecycle-centered analysis.}
\label{fig:evidence-base_Construction} 
\vspace{-1.2em}
\end{figure}

Each corpus work carries exactly one contribution type and multi-label codes on the dimensions summarized in Table~\ref{tab:coding} and Fig.~\ref{fig:evidence-base_Construction}. Lifecycle stage is recorded separately as exposure-introduction stage, control-application stage, and discovery/detection stage. The exposure-introduction stage is the primary lifecycle axis used for stage-based corpus counts. The S1--S8 stage definitions and the exposure, consequence, and control label sets are defined in Section~III. Strategic intent is retained for comparability with intent-organized surveys but is not used to derive the principal findings. Because the dimensions other than contribution type are multi-label wherever applicable, their aggregate row and column totals may exceed the number of works. Works that analyze an attack without proposing or evaluating a control carry no control code, which applies to 17 works.

Two dimensions are new relative to previous PCBA surveys and deserve comment. The \emph{exposure class} records what is actually at risk rather than the technique used against it, which is what allows one attack technique to be attributed to the stage that created the condition it exploits. The \emph{consequence class} records what the attack produces for the system owner. We use consequence categories rather than adversary motive because motive is often unobservable and because two adversaries with different motives that exploit the same exposure impose the same cost. Strategic intent is retained as an additional dimension, coded as in earlier work, so that the corpus remains comparable with intent-organized surveys, but it is not used to derive any of the principal findings. Note that ``counterfeiting'' and ``sabotage,'' which are sometimes listed as consequences, are mechanisms rather than outcomes. Counterfeiting produces economic loss (K7) together with reliability degradation (K5) and sometimes integrity compromise (K3), and sabotage produces K3, K4, K5, or K6 depending on its mode.

\begin{table}[!htb] 
\centering 
\caption{Coding Scheme Applied to the 107 Corpus Works} 
\label{tab:coding} 
\scriptsize 
\setlength{\tabcolsep}{3pt} 
\renewcommand{\arraystretch}{1.14} 
\begin{tabularx}{\columnwidth}{@{}L{1.65cm}L{1.05cm}Y@{}} 
\toprule 
Dimension & Labels & Coding rule \\ 

\midrule 
Contribution type & 10 values & Exactly one value per work: attack (30), defense (20), survey (16), inspection method (15), security analysis (9), dataset (5), benchmark (4), incident analysis (4), systematization (3), or evaluation (1) \\ 
Exposure-introduction stage & S1--S8 & Every stage at which an exposure studied by the work is introduced. This is the primary lifecycle axis used for exposure-stage corpus counts (Table~\ref{tab:stages}) \\ 
Control-application stage & S1--S8 & Every stage at which a control proposed, evaluated, or studied by the work is applied (Table~\ref{tab:stages}) \\ 
Discovery/\allowbreak detection stage & S1--S8 & Every stage at which an exposure is observed or detected, where the work or incident provides that information (Table~\ref{tab:stages}) \\ 
Exposure class & X1--X13 & Every applicable exposure class that the work studies or addresses (Table~\ref{tab:exposures}) \\ 
Consequence class & K1--K7 & Every applicable consequence that the work's threat model produces or that the proposed control prevents (Table~\ref{tab:consequences}) \\ 
Control category & C1--C9 & Every control that the work proposes or evaluates. 17 works analyze attacks without proposing or evaluating a control and carry no control code (Table~\ref{tab:controls}) \\ 
Strategic intent & I1--I4b & Every applicable code: I1 espionage, I2 IP theft, I3 counterfeiting, I4a disruptive sabotage, I4b degradative sabotage. Retained for comparability with intent-organized surveys and not used to derive the principal findings \\ 
\bottomrule 
\end{tabularx} 
\tabnote{Contribution type is single-label. All other dimensions are multi-label wherever applicable, so their totals may exceed 107. Exposure-introduction stage is the primary lifecycle axis used for stage-based corpus counts, while control-application and discovery/detection stages are recorded separately. The coding sheet, the counting scripts, and the figure scripts are released with this article.} 
\end{table}

\subsection{Validity Limitations}\label{sec:validity}
Five limitations bound what the corpus results can be used for, and every quantitative statement in this survey should be read against them.

\textit{Publication count is not risk.} A corpus measures where a research community has directed effort. It does not measure how often an exposure is exploited in the field, how many products are affected, or how much loss results. We therefore never write that the most-published stage is the most attacked or the most vulnerable one. Where the survey needs a notion of which stages deserve attention, it defines an explicit index and states its inputs (Section~\ref{sec:salience}).

\textit{Single-coder reliability.} The coding was performed once by the authors and was not repeated by an independent second coder, so no inter-rater agreement statistic is available and the counts indicate relative emphasis rather than exact measurements. The introduction and control-application stage fields were derived from the lifecycle stages originally coded for each work by applying the stage mappings of Tables~\ref{tab:exposures} and~\ref{tab:controls}, with manual overrides. The rule and the overrides are documented in the released repository. The exposure and consequence dimensions are the most judgment-dependent, because assigning an exposure class to a work that does not itself use the term requires interpretation. To make the coding auditable rather than merely asserted, the complete sheet is released so that a second coder can repeat it.

\textit{Venue and language bias.} The corpus is drawn from English-language peer-reviewed venues and preprint servers. Board-level security work that appears in trade publications, vendor application notes, classified or export-controlled programs, or non-English venues is absent. This most likely understates industrial practice, particularly for inspection and for provisioning, where much of the relevant knowledge is proprietary.

\textit{Absence of evidence.} A stage with no coded works, such as raw materials, indicates that no work meeting the inclusion criteria was found. It does not establish that the stage carries no risk, and the opposite reading is equally consistent with the data. An exposure that nobody studies is also an exposure that nobody has learned to detect.

\textit{Reported results are not comparable.} The performance figures quoted in Sections~\ref{sec:mitigation} and~\ref{sec:inspection} are reported by the original authors on their own boards, datasets, and threat models. They are reproduced to show what has been demonstrated and under which conditions, not to rank methods against one another. Where the survey compares controls, it compares applicability, coverage, and evidence strength rather than headline accuracy.
\section{Lifecycle, Exposure, and Analysis Model}\label{sec:model}
This section defines the label sets used by the rest of the survey: eight lifecycle stages, thirteen exposure classes, four access classes and three capability tiers, seven consequence classes, nine actor groups, nine control categories, and a five-level evidence scale. Together they instantiate the chain of Fig.~\ref{fig:chain}.

\subsection{Terminology and the Design-Data Package}
A printed circuit board (PCB) is the bare board comprised of substrate and dielectric layers, copper layers, traces, vias, pads, solder mask, and silkscreen. A printed circuit board assembly (PCBA) is the board after components are mounted, soldered, programmed, and tested. Aerospace and defense documents use \emph{circuit card assembly} for the same object. This survey uses PCBA throughout. The distinction matters because several exposure classes exist only after assembly, among them firmware in nonvolatile memory, enabled debug interfaces, and keys provisioned into secure elements.

A board is defined by a design-data package that leaves the design organization in machine-readable form. It normally contains the schematic and netlist, photoplotter data in Gerber RS-274X or ODB++ form or an IPC-2581C product model~\cite{IPC_2581C}, the fabrication drawing, the bill of materials (BOM) with approved manufacturer part numbers, placement data, test programs, and firmware images. Workmanship acceptance is defined by IPC-6012F for rigid bare boards~\cite{IPC_6012F}, IPC-A-610J for assemblies~\cite{IPC_A610J}, J-STD-001J for soldered connections~\cite{IPC_JSTD001H}, with high-density interconnect construction being defined by IPC-2226A~\cite{IPC_2226A}. These documents state what a conforming board looks like. None models an adversary, and a board built from altered design data can conform to all of them.

\subsection{Lifecycle Stages}\label{sec:stages}
\begin{figure*}[!htb] 
\centering 
\includegraphics[ width=.85\textwidth, keepaspectratio ]{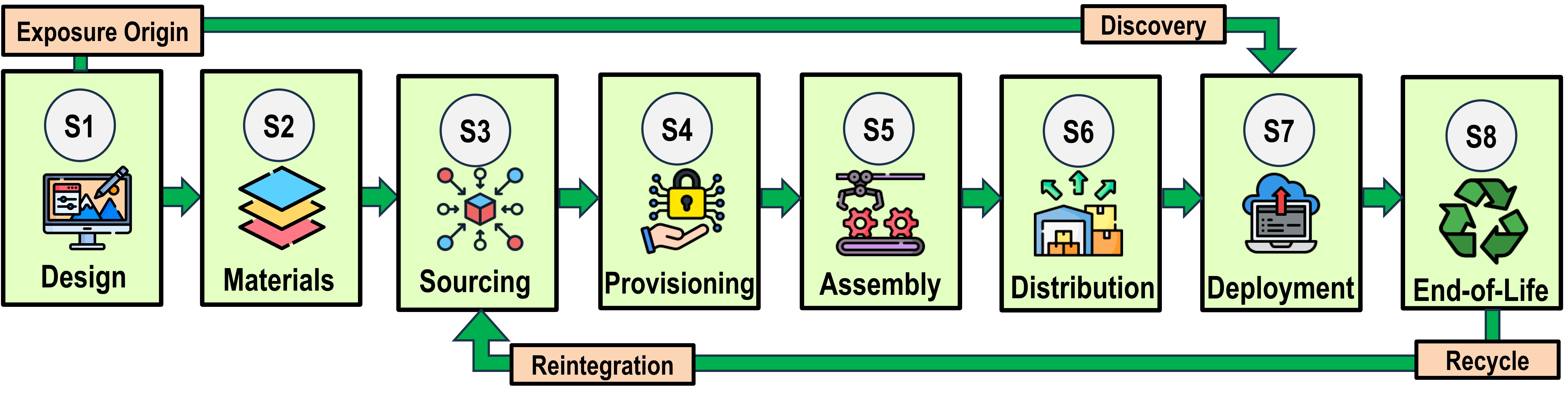}
\vspace{-0.5em} 
\caption{Flow of design data, material, and custody across the eight lifecycle stages. The upper path distinguishes the stage at which an exposure originates from the later stage at which it may be discovered. The return path from end of life and recycling (S8) to sub-tier sourcing (S3) represents harvested components re-entering the supply chain.}
\label{fig:lifecycle_flow} 
\vspace{-1.2em}
\end{figure*}

Table~\ref{tab:stages} defines eight stages, and Fig.~\ref{fig:lifecycle_flow} shows how material, data, and custody move among them. Design and EDA handoff (S1) is a stage in its own right because a modification inserted into design data is reproduced on every manufactured board and passes any inspection that uses the altered data as its reference. End of life and recycling (S8) is included because boards harvested for components are the principal source of recycled counterfeit parts~\cite{Guin2014ProcIEEE,SASC2012Counterfeit}.

The stages follow the flow of a board, but exposures do not. Three cross-stage properties govern the rest of this survey.

\textit{Introduction and discovery are different events.} An exposure is always recorded at the stage that introduced it, and the stage at which it was discovered is recorded separately. Classifying by discovery assigns responsibility to whoever held the board when the failure surfaced, which is the accountability error described in Section~\ref{sec:intro}.

\textit{The lifecycle is not acyclic.} A part harvested at S8 re-enters the chain at S3, as illustrated in Fig.~\ref{fig:lifecycle_flow}, which is why end-of-life controls are a sourcing problem for a different organization than the one that decommissioned the board.

\textit{Custody transfer is where evidence is lost.} At every boundary between two organizations, the receiving party inherits the object but not the process records that would explain it. Table~\ref{tab:actors} makes these transfers explicit.

\begin{table*}[!tb]
\centering
\caption{Lifecycle Stages, Artifacts, Responsible Actors, and Characteristic Exposure Classes}
\label{tab:stages}
\footnotesize
\setlength{\tabcolsep}{4pt}
\renewcommand{\arraystretch}{1.12}
\begin{tabularx}{\textwidth}{@{}L{2.3cm}L{4.5cm}L{3.0cm}L{1.6cm}Y@{}}
\toprule
Stage & Scope and principal artifacts & Primary responsible actors & Exposure classes & Characteristic exposures \\
\midrule
S1 Design and EDA handoff & Schematic, netlist, layout, Gerber, ODB++, or IPC-2581C data, BOM, placement data, test programs, firmware source, EDA tools and libraries & R1 design organization, R2 tool and library vendors & X1, X2, X3 & Tampering with or theft of released design data, compromised tools, libraries, or third-party blocks, architecture decisions that create permanent field exposure \\
S2 Raw materials & Laminates, prepreg, copper foil, solder mask, surface finishes, solder paste & R3 material suppliers, R5 incoming quality & X4, X12 & Substituted or out-of-specification materials, falsified certificates of conformance \\
S3 Sub-tier sourcing & Components, bare boards, and services bought from suppliers of the tier-1 supplier, including brokers and independent distributors & R4 procurement, R3 sub-tier suppliers & X5, X1, X12 & Recycled, remarked, overproduced, cloned, or tampered parts, unauthorized fabrication, design data held by subcontractors \\
S4 Tier-1 provisioning & Firmware loading, key and identity injection, configuration, lifecycle-state transitions, programming fixtures & R6 provisioning organization, R5 contract manufacturer & X6, X3, X12 & Unlocked debug or non-release configuration, leaked images or keys, shared unlock credentials, unauthorized programming \\
S5 Manufacturing and assembly & Bare-board fabrication, paste printing, placement, reflow, rework, coating, test & R5 fabricator and assembler & X8, X7, X5 & Added or rerouted conductors, implants and embedded dies, unauthorized rework, altered reflow or moisture handling, counterfeit insertion \\
S6 Warehousing and distribution & Storage, packaging, shipping, customs, resale, returns & R7 logistics, distribution, receiving inspection & X9, X5, X7 & Custody breaks, substitution, relabeling, diversion, interdiction, moisture and electrostatic exposure \\
S7 Deployment, field access, and maintenance & Operation, service, repair, updates, teardown by owners or third parties & R8 asset owner, operator, service organization & X10, X11, X3 & Debug and bus access, firmware extraction and modification, side channels, fault and signal injection, reverse engineering, remote firmware sabotage \\
S8 End of life and recycling & Decommissioning, sanitization, resale, e-waste processing, component harvesting & R8 asset owner, R9 disposition provider and recycler & X13, X5 & Data remanence, harvested and remarked parts re-entering supply at S3, reconstruction of discarded boards \\
\bottomrule
\end{tabularx}
\tabnote{The \emph{Exposure classes} column lists the classes characteristic of a stage, including exposures introduced earlier and exercised there. Table~\ref{tab:exposures} gives the introducing stages.}
\end{table*}

\subsection{Exposure Classes}\label{sec:exposureclasses}
An \emph{exposure} is a condition of the product, its data, or its records that an adversary can exploit, stated independently of the technique used against it. Table~\ref{tab:exposures} defines thirteen classes. The classes are deliberately about what is at risk rather than about how it is attacked, for three reasons. First, one exposure supports several unrelated attacks. An enabled debug port (X10) serves key extraction, firmware theft, reprogramming of a harvested part, and boot-loader overwriting. Second, one attack exploits different exposures at different stages. A counterfeit board may exploit stolen design data (X1), component substitution (X5), and a custody break (X9) at once. Third, and most important for this survey, an exposure has a single owner at the moment it is created, whereas an attack has none.

Four of the classes are not recognizable in technique-centered taxonomies and carry much of the analysis that follows. X2, toolchain and library integrity, covers the EDA tools, symbol and footprint libraries, scripts, third-party blocks, and computer-aided-manufacturing steps that transform a design between release and fabrication (Section~\ref{sec:toolchain}). X9, custody and handling integrity, covers what happens to an object between organizations rather than inside one. X12, record and evidence integrity, covers certificates, traceability data, test reports, and attestation results, which are the objects most controls actually produce and therefore the objects an adversary must falsify to defeat them. X13 covers residual data and material after decommissioning.

\begin{table*}[!tb]
\centering
\caption{Exposure Classes, the Stages That Introduce Them, and the Property They Place at Risk}
\label{tab:exposures}
\footnotesize
\setlength{\tabcolsep}{3.5pt}
\renewcommand{\arraystretch}{1.12}
\begin{tabularx}{\textwidth}{@{}L{2.65cm}L{1.45cm}L{1.35cm}YL{2.6cm}@{}}
\toprule
Exposure class & Introduced at & Typical consequences & Definition and characteristic instances & Representative sources \\
\midrule
X1 Design-data integrity and confidentiality & S1, S3 & K1, K2, K3, K4 & The released design package can be altered or copied by anyone who legitimately handles it, including subcontractors who must edit it for panelization and manufacturability & \cite{Russ2021MCU,Russ2022WLAN,Zhu2021PCBench} \\
X2 Toolchain, library, and third-party block integrity & S1 & K3, K4, K5 & The tools, symbol and footprint libraries, scripts, third-party blocks, and CAM steps that transform a design can themselves be defective or subverted & \cite{Thompson1984Trust,Zhao2025PCBFen,Mankali2025RTLBreaker} \\
X3 Architectural exposure by construction & S1 & K1, K3, K4 & Unauthenticated or cleartext interfaces, absent root of trust, recoverable secrets, unbounded update paths, and layouts that emit or couple; all are created once and inherited for the life of the product & \cite{Harrison2025SoK,Maene2018Trusted,Mell2024IR8517} \\
X4 Material authenticity and conformity & S2 & K5, K6 & Laminate, prepreg, copper, finish, or solder that does not meet the qualified specification, whether substituted for cost or with degradative intent & \cite{Lando1979CAF,Goyal2002ENIG,IPC_6012F} \\
X5 Component authenticity and provenance & S3, S5, S6, S8 & K5, K7, K1 & Recycled, remarked, overproduced, cloned, out-of-specification, or tampered parts entering through brokers, subcontractors, or the open market & \cite{Guin2014ProcIEEE,Pecht2006Bogus,Obermaier2020DropIn} \\
X6 Provisioning secrets and lifecycle state & S4 & K1, K2, K3 & Keys, identities, images, unlock credentials, and debug or lifecycle state written at provisioning, and the fixtures and stations that write them & \cite{Ender2020Starbleed,Obermaier2017Shedding,OpenTitan2026Lifecycle} \\
X7 Process integrity & S5, S6 & K5, K6 & Reflow profile, moisture handling, electrostatic control, rework authorization, and panelization require proper control because deviations can produce  boards that appear conforming but fail later & \cite{Yunus2003Voids,Bernasko2009Reflow,JEDEC_JSTD033D} \\
X8 Structural modification of the assembly & S5, S6 & K1, K3, K4 & Conductors, components, dies, or antennas added, removed, rerouted, or concealed relative to the approved design & \cite{Kabin2024Stealth,Janushkevich2020FakeCisco,Kinugawa2019Interceptor} \\
X9 Custody and handling integrity & S6, S3, S8 & K7, K1, K5 & Breaks in the chain of custody during storage, transport, customs, resale, return, or repair, including interdiction and diversion & \cite{SASC2012Counterfeit,DOJ2024Aksoy,Appelbaum2013ANT} \\
X10 Field interface, boot, and update exposure & S7 & K1, K2, K4 & Debug and test ports, external buses, boot chain, and update and management paths reachable by whoever holds or can reach the deployed board & \cite{Rosenfeld2010JTAG,Vasile2018Firmware,Lee2016Ukraine} \\
X11 Physical observability and reconstructability & S7, S5, S8 & K1, K2 & Emissions, power and timing behavior, and physical structure that disclose keys, firmware, or the design itself to measurement or imaging & \cite{vanEck1985,Kocher1999DPA,Asadizanjani2017PCBRE} \\
X12 Record and evidence integrity & S2--S8 & K3, K7 & Certificates of conformance, traceability data, inspection and test reports, custody records, and attestation results, which can be forged, omitted, or reused & \cite{Guin2014ProcIEEE,Xia2023SBOM,IPC_1782} \\
X13 Residual data and material at disposal & S8 & K1, K2, K7 & Data remaining in nonvolatile memory after decommissioning, and boards and parts leaving controlled channels intact enough to harvest & \cite{Skorobogatov2005Remanence,Wei2011SSD,Balde2024Ewaste} \\
\bottomrule
\end{tabularx}
\tabnote{The stage column names the stages at which the exposure is \emph{introduced}, which is often earlier than the stage at which it is discovered. Consequence codes are defined in Table~\ref{tab:consequences}, and the column lists the consequences typical of each class.}
\end{table*}

\subsection{Adversary Access and Capability}\label{sec:adversary}
An exposure becomes an attack only if some adversary can reach it and afford it. Two orthogonal dimensions capture this, and Table~\ref{tab:adversary} defines both.

The \emph{access class} describes the channel through which an adversary reaches the board, its data, or its records: A1 remote and design-infrastructure access, A2 insider and supplier access, A3 logistics and custody access, and A4 physical and field access. The \emph{capability tier} describes what the adversary can accomplish with that access, and is defined with the attack-potential factors of ISO/IEC~18045~\cite{ISO18045} as rated by the Joint Interpretation Library for hardware devices with security boxes~\cite{JIL2023AttackPotential}. JIL rates an attack path by summing points for elapsed time, expertise, knowledge of the target, access to samples, equipment, and window of opportunity, separately for identification and exploitation. Table~\ref{tab:adversary} groups these factor values into three tiers and aligns them with the adversary capability scale of NIST SP~800-30~\cite{NIST80030r1}, the tiered threat taxonomy of the U.S. Defense Science Board~\cite{DSB2013Resilient}, and the three attacker classes defined at IBM~\cite{Abraham1991TSS}.

Access and capability are independent, and this independence is what the tiers are for. A maintenance technician and a well-equipped national laboratory that bought the same product both hold A4 access and can accomplish very different attacks. Equally, the tier needed to \emph{introduce} an exposure often differs from the tier needed to \emph{exploit} it. An architecture decision that leaves a bus unauthenticated is introduced at no adversarial cost at all, and exploited at T1.

\begin{table*}[!tb]
\centering
\caption{Adversary Access Classes and Capability Tiers}
\label{tab:adversary}
\footnotesize
\setlength{\tabcolsep}{3.5pt}
\renewcommand{\arraystretch}{1.12}
\begin{tabularx}{\textwidth}{@{}L{1.9cm}L{4.4cm}L{2.5cm}YL{2.4cm}@{}}
\toprule
\multicolumn{5}{@{}l}{\textit{Access classes: the channel through which the adversary reaches the board, its data, or its records}} \\
\midrule
A1 Remote and design infrastructure & Design repositories, EDA and product lifecycle management systems, build and signing servers, supplier portals, update servers, device management networks & Window unlimited once inside & Knowledge restricted to sensitive, standard computing equipment, no samples needed for data theft & \cite{Lee2016Ukraine,Ladisa2023SoK} \\
A2 Insider and supplier & Personnel and organizations with legitimate roles in design, fabrication, assembly, provisioning, or test, and therefore with design data, fixtures, and process settings & Window easy during contracted work & Sensitive knowledge, production and specialized equipment, many samples & \cite{Russ2021MCU,Kabin2024Stealth} \\
A3 Logistics and custody & Storage, transport, customs, resale, return, and repair channels in which boards or parts are handled but not built & Window moderate, bounded by transit and storage time & Public to restricted knowledge, standard repackaging and relabeling equipment, bulk samples & \cite{SASC2012Counterfeit,DOJ2024Aksoy} \\
A4 Physical and field & Possession of a deployed or decommissioned board by an operator, maintainer, purchaser, thief, or recycler & Window easy for owners, difficult for outsiders & Public to restricted knowledge, standard to bespoke equipment, one to several samples & \cite{Vasile2018Firmware,Asadizanjani2017PCBRE} \\
\midrule
\multicolumn{5}{@{}l}{\textit{Capability tiers: what the adversary can accomplish, rated by the attack-potential factors of ISO/IEC~18045 as applied by JIL~\cite{ISO18045,JIL2023AttackPotential}}} \\
\midrule
T1 Opportunistic & Up to one week, layman or proficient, public knowledge, one sample, standard equipment such as debug probes, logic analyzers, and soldering stations & JIL below basic to enhanced-basic, SP~800-30 very low to low, DSB I--II, IBM Class I & Use enabled debug ports, read unprotected memory, probe exposed buses, remark or swap accessible parts & \cite{Rosenfeld2010JTAG,Guin2014ProcIEEE} \\
T2 Skilled & Up to one month, expert, restricted knowledge, several samples, specialized equipment such as electromagnetic probes, glitch generators, X-ray systems, and fault-injection stations & JIL moderate, SP~800-30 moderate to high, DSB III--IV, IBM Class II & Side-channel key recovery, fault-assisted protection bypass, tomography-based board reconstruction, add-on implant circuits & \cite{Genkin2015Radio,Chen2021VoltPillager,Asadizanjani2017PCBRE} \\
T3 Highly resourced & Above one month, multiple experts, sensitive knowledge such as design data, many samples, bespoke equipment, window reached through a supply-chain position & JIL high, SP~800-30 very high, DSB V--VI, IBM Class III & Modify design data or fabrication, redesign and manufacture counterfeit boards, compromise provisioning, falsify provenance or inspection records & \cite{Janushkevich2020FakeCisco,Kabin2024Stealth} \\
\bottomrule
\end{tabularx}
\tabnote{DSB Tiers V and VI denote actors able to create vulnerabilities by influencing products during design, development, or manufacturing, or within the supply chain~\cite{DSB2013Resilient}. IBM Classes I, II, and III denote clever outsiders, knowledgeable insiders, and funded organizations~\cite{Abraham1991TSS}. The tiers are indicative and a specific attack path should be rated with the full JIL tables.}
\end{table*}

\subsection{Consequence Classes}\label{sec:consequenceclasses}
Table~\ref{tab:consequences} defines seven consequence classes. They describe what the system owner loses, which is the quantity a risk decision needs and the quantity that survives disagreement about adversary motive. Property-based threat models such as STRIDE name the property violated but not what the owner loses, and place counterfeiting and design theft in the same cell~\cite{Shostack2014Threat}, which is why a separate consequence dimension is needed. We avoid ranking attack classes by informal severity language. Where this survey identifies attack classes of particular concern, it does so by naming the consequence class and the evidence for it, for example that the two documented firmware-bricking campaigns produced availability loss (K4) across tens of thousands of units and, in one, loss of remote control of about 5,800 wind turbines, which is a safety-relevant (K6) outcome~\cite{Viasat2022KASAT,GuerreroSaade2022AcidRain}.

Three properties of the class set matter for the analysis. Consequences are \emph{not} exclusive. A counterfeit board that bypasses authentication produces K7 for the buyer, K3 for the platform, and K5 in service~\cite{Janushkevich2020FakeCisco}. Consequences are \emph{separated in time} from the exposure that produces them, so the reliability and safety classes in particular accrue long after acceptance. And consequence severity is \emph{product-dependent}. The same integrity compromise is an inconvenience in a consumer device and a K6 outcome in a mission computer, which is why the Missile Defense Agency assessed that failure of suspect devices in THAAD mission computers would likely have caused the missile to fail~\cite{SASC2012Counterfeit}.

\begin{table}[!htb]
\centering
\caption{Consequence Classes}
\label{tab:consequences}
\scriptsize
\setlength{\tabcolsep}{3pt}
\renewcommand{\arraystretch}{1.13}
\begin{tabularx}{\columnwidth}{@{}L{1.55cm}L{1.25cm}Y@{}}
\toprule
Class & Corpus works & Definition and documented instance \\
\midrule
K1 Confidentiality loss & 46 & Keys, data, or operational information leave the system while it continues to function, as exemplified by electromagnetic key extraction at a distance~\cite{Genkin2015Radio} \\
K2 Intellectual-property loss & 20 & Design data, firmware, or calibration is recovered with sufficient fidelity to enable reproduction or competition, as exemplified by board reconstruction from tomography~\cite{Asadizanjani2017PCBRE} \\
K3 Integrity compromise & 39 & The assembly performs a function, or reaches a state that the design does not authorize, as exemplified by added circuitry that bypasses boot authentication~\cite{Janushkevich2020FakeCisco} \\
K4 Availability disruption & 17 & Service is denied at once or on a trigger, as exemplified by field devices rendered inoperable by attacker-supplied firmware~\cite{Lee2016Ukraine,Viasat2022KASAT} \\
K5 Reliability degradation & 24 & Service life, margin, or accuracy is reduced so that resulting failures resemble normal wear-out, as exemplified by voids and intermetallic growth that shorten joint fatigue life~\cite{Yunus2003Voids} \\
K6 Safety or mission impact & 8 & A failure reaches people, the environment, or a mission objective, as exemplified by suspect parts assessed as likely to cause mission-computer failure~\cite{SASC2012Counterfeit} \\
K7 Economic loss and fraud & 24 & Value is transferred to the adversary or destroyed through fraud, warranty, recall, or replacement, as exemplified by a counterfeit networking business that generated more than US\$100 million~\cite{DOJ2024Aksoy} \\
\bottomrule
\end{tabularx}
\tabnote{Counts are multi-label over the 107 coded works. Counterfeiting and sabotage are mechanisms rather than consequences. Counterfeiting produces K7 with K5 and sometimes K3, and sabotage produces K3, K4, K5, or K6 depending on its mode.}
\end{table}

\subsection{Responsible Actors and Responsibility Transfer}\label{sec:actors}
Table~\ref{tab:actors} names nine actor groups, states what each is uniquely able to control, what evidence each is able to produce, and what is lost at the transfer to the next actor. The last column is the operative one. An exposure is controllable only by an actor who holds both the object and the knowledge, and the two separate at almost every boundary in Fig.~\ref{fig:lifecycle_flow}.

Two structural patterns recur and are developed in Sections~\ref{sec:ntier} and~\ref{sec:standards}. First, \emph{assurance} becomes harder to establish as parts pass through additional supply-chain tiers because sourcing, custody, and provenance evidence are distributed among multiple organizations. The Senate investigation found electromagnetic interference filters for SH-60B helicopters whose parts changed hands five times before a subcontractor bought them, with neither the prime contractor nor the Department of Defense knowing their origin~\cite{SASC2012Counterfeit}. The case illustrates why contractual flow-down alone does not establish end-to-end provenance. Second, \emph{the actor who can prevent an exposure is frequently not the actor who bears its consequence}. The design organization (R1) decides whether a bus is authenticated, while the asset owner (R8) absorbs the result a decade later. No standard in Section~\ref{sec:standards} creates an obligation that crosses that gap.

\begin{table*}[!tb]
\centering
\caption{Actor Groups, What Each Controls, What Each Can Evidence, and What Is Lost at the Next Custody Transfer}
\label{tab:actors}
\footnotesize
\setlength{\tabcolsep}{3.5pt}
\renewcommand{\arraystretch}{1.12}
\begin{tabularx}{\textwidth}{@{}L{2.55cm}L{0.95cm}L{4.35cm}L{4.25cm}Y@{}}
\toprule
Actor group & Stages & Uniquely able to control & Able to produce as evidence & What the next actor does not receive \\
\midrule
R1 Design organization and data custodian & S1 & Architecture, interface authentication, secret handling, released-data integrity, what leaves the organization & Signed and hashed design releases, access logs, architecture and threat-model review records & The rationale for architecture decisions, and any statement of which exposures were accepted \\
R2 EDA tool, library, and third-party block vendors & S1 & Tool and library correctness, build reproducibility, provenance of supplied blocks & Tool and library version manifests, build provenance attestations, defect disclosures & Assurance that the delivered artifact was built from the disclosed source \\
R3 Material and component suppliers & S2, S3 & Conformity of what is shipped to what was qualified & Certificates of conformance with lot traceability, qualification and coupon test results & Process detail behind the certificate, and visibility of the supplier's own suppliers \\
R4 Procurement and supplier management & S3 & Which sources may be used, flow-down of requirements, supplier qualification & Authorized-source records, purchase-order flow-down, supplier audit reports & Physical verification that the qualified source shipped the received object \\
R5 Fabricator, assembler, and contract manufacturer & S2, S4, S5 & Fabrication and assembly process, rework authorization, incoming inspection & Process records, reflow profiles, inspection images and reports, rework authorizations & Protection of process records against later falsification \\
R6 Provisioning organization and integrator & S4 & Keys, identities, images, configuration, final lifecycle and lock state & Per-unit lock-state readback, key-injection and programming logs, image hashes & Evidence about the provisioning station itself \\
R7 Logistics, distribution, and receiving inspection & S6 & Custody, packaging integrity, storage conditions, acceptance at receipt & Chain-of-custody and serialization records, tamper-evident packaging checks, receiving inspection reports & Any record of handling by upstream intermediaries \\
R8 Asset owner, operator, and service organization & S7, S8 & Field access, maintenance, updates, configuration, decommissioning decision & Attestation results, integrity and tamper logs, update and maintenance records & Identity of the part that a repair installed, and its origin \\
R9 Asset disposition provider and recycler & S8 & Sanitization, destruction, and whether material leaves controlled channels & Sanitization certificates, destruction records, recycler audit reports & Nothing. The boards leave the accountable chain entirely \\
\bottomrule
\end{tabularx}
\end{table*}

\subsection{Control Categories}\label{sec:controlcats}
Table~\ref{tab:controls} defines nine control categories with their function, the stages at which they act, representative mechanisms, and the objective evidence each produces. The evidence column is the point of the table. A control that produces no artifact tied to a specific design revision, lot, or unit cannot support an assurance claim, however sound its mechanism, because nothing distinguishes an organization that operates it from one that states a policy about it.

\begin{table*}[!tb]
\centering
\caption{Control Categories, Functions, Mechanisms, and the Objective Evidence They Produce}
\label{tab:controls}
\footnotesize
\setlength{\tabcolsep}{3.5pt}
\renewcommand{\arraystretch}{1.12}
\begin{tabularx}{\textwidth}{@{}L{2.55cm}L{1.35cm}L{1.35cm}L{1.0cm}YL{4.4cm}@{}}
\toprule
Category & Function & Stages & Corpus works & Representative mechanisms & Typical objective evidence \\
\midrule
C1 Security architecture & Prevent & S1 & 11 & Least privilege, authenticated and encrypted buses, secure-boot design, no secrets in recoverable form, layout that limits emission and coupling & Architecture and threat-model reviews, traces from security requirements to design, accepted-risk register \\
C2 Secure debug and lifecycle states & Prevent & S1, S4, S7 & 5 & Authenticated debug~\cite{Arm2022ADAC}, protected test access ports, one-time-programmable locks, enforced device lifecycle states~\cite{OpenTitan2026Lifecycle} & Per-unit lock-state readback, provisioning logs, debug-unlock audit records \\
C3 Roots of trust, secure elements, and attestation & Prevent, detect & S1, S4, S5, S7 & 8 & Trusted platform modules~\cite{ISO11889}, layered device identity~\cite{TCG2018DICE}, open root-of-trust blocks~\cite{CHIPS2026Caliptra}, measured boot, SPDM~\cite{DMTF2024SPDM}, remote attestation~\cite{Birkholz2023RFC9334} & Device and platform certificates, boot measurement logs, attestation verification results \\
C4 Anti-tamper and tamper sensing & Detect, respond & S5, S6, S7 & 8 & Tamper-respondent meshes and envelopes, switches, impedance and capacitance sensing, radio-based sensing, zeroization & Tamper event logs, sensor enrollment data, penetration test reports \\
C5 Reverse-engineering resistance & Deter, prevent & S1, S5, S7 & 7 & Interconnect obfuscation, embedded and buried components, potting and coatings, decoy structures & Attack-potential ratings, obfuscation key-management records, imaging trials \\
C6 Provenance, traceability, and authentication & Prevent, detect & S2--S6, S8 & 19 & Authorized sourcing, hardware bills of materials~\cite{CISA2023HBOM}, traceability levels~\cite{IPC_1782}, physical and electrical fingerprints, tags, ledgers, verifiable credentials & Certificates of conformance with lot traceability, HBOM records, fingerprint enrollment and verification records \\
C7 Inspection and test & Detect & S3, S5, S6, S7 & 43 & Optical, X-ray, acoustic, terahertz, and thermal inspection, electrical and power-delivery measurement, boundary scan, side-channel screening & Inspection images and reports against acceptance criteria, test logs, reference comparisons \\
C8 Runtime monitoring and field service & Detect, respond, recover & S7 & 4 & Integrity monitoring, authenticated updates with rollback protection, firmware recovery~\cite{Regenscheid2018SP800193}, controlled maintenance & Integrity and tamper logs, update records, maintenance and repair records \\
C9 End-of-life sanitization and disposal & Prevent & S8 & 3 & Cryptographic erase, clear, purge, or destroy~\cite{Chandramouli2025SP80088}, controlled destruction of scrap, recycler qualification & Sanitization certificates, destruction records, recycler audit reports \\
\bottomrule
\end{tabularx}
\vspace{2em}
\end{table*}

\subsection{Evidence Grades and Assessment Dispositions}\label{sec:evidencescale}
Assurance arguments fail most often not because a control is absent but because a conceptual match between a control and a requirement is read as a demonstrated one. Table~\ref{tab:evidence} defines three scales that keep those readings apart. The strength of the evidence that a control class works at all (E0 to E4), the strength of the relationship between a control and a standards clause (D, P, S), and the disposition of an assessed claim against evidence (conforming to not assessed).

The evidence grade is a property of the control class as the literature and the standards leave it, not of any particular implementation. It is assigned in this survey by the criteria stated in Table~\ref{tab:evidence} and applied to each control category in Table~\ref{tab:controlmap}. The most consequential distinction on the scale is between E3 and E4. An E3 control has been evaluated against a baseline and reported with its false-positive and false-negative behavior, but only an E4 control has a published test method with acceptance criteria that an accredited party can execute and that yields a per-lot or per-unit record. Across the nine control categories, E4 is reached only in parts of C4, C6, C7, and C9, through cryptographic-module certification, AS6171A test methods, IPC acceptance standards, and SP~800-88 sanitization, none of which was written for deliberate board modification.


\begin{figure*}[!htb] 
\centering 
\includegraphics[ width=0.85\textwidth, keepaspectratio ]{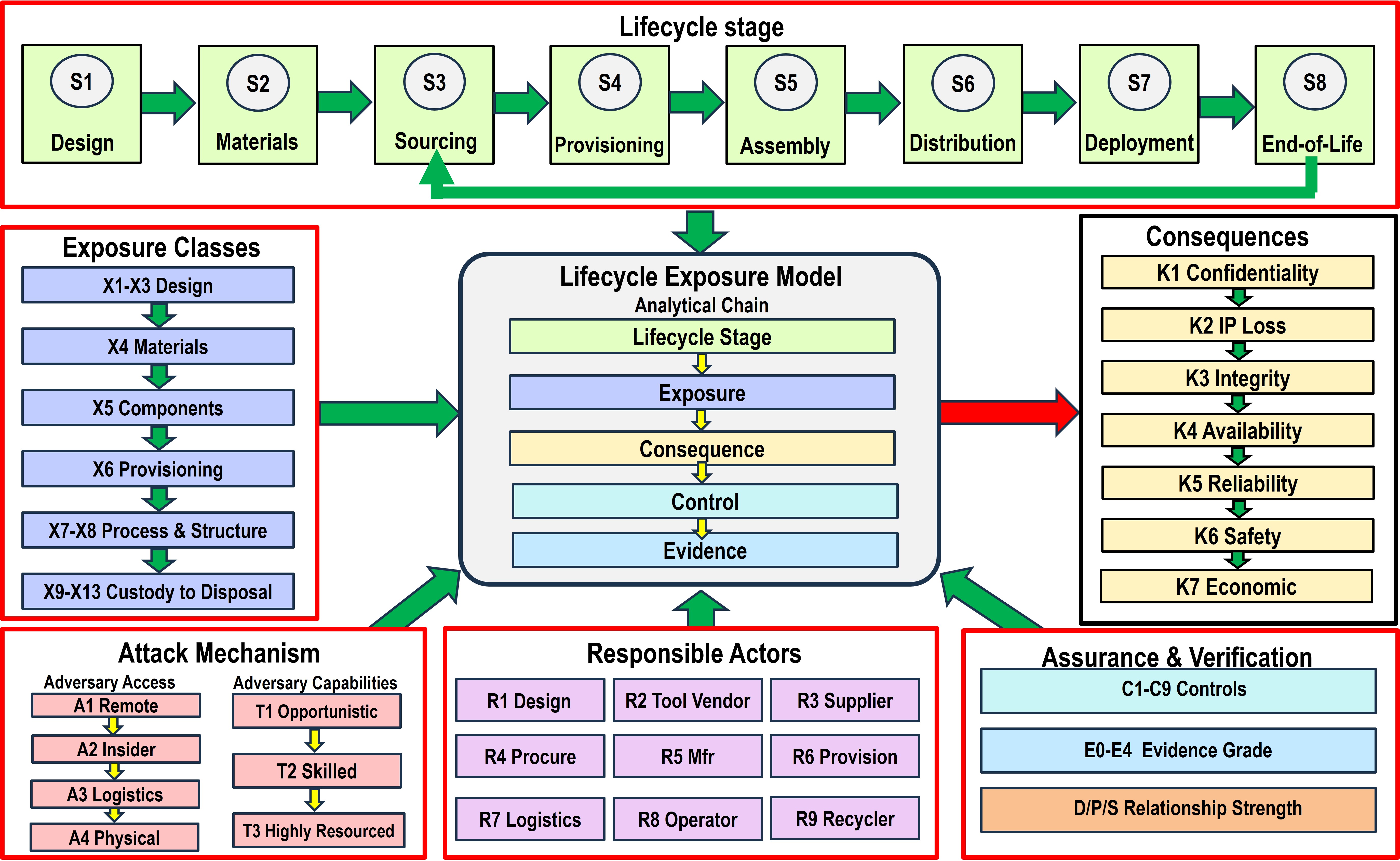} 
\vspace{-0.5em}
\caption{Elements of the lifecycle exposure model. Lifecycle stages, exposure classes, adversary access and capability, responsible actors, and assurance and verification dimensions feed the analytical chain, which links each exposure to its consequences.}
\label{fig:toolchain_exposure} 
\vspace{-1.2em}
\end{figure*}

\begin{table}[!htb]
\centering
\caption{Evidence Grades, Relationship Strengths, and Assessment Dispositions}
\label{tab:evidence}
\scriptsize
\setlength{\tabcolsep}{3pt}
\renewcommand{\arraystretch}{1.13}
\begin{tabularx}{\columnwidth}{@{}L{1.95cm}Y@{}}
\toprule
Term & Definition \\
\midrule
\multicolumn{2}{@{}l}{\textit{Evidence grade of a control class}} \\
E0 Asserted & A policy or process statement exists, but no artifact ties the control to a design revision, lot, or unit \\
E1 Demonstrated & One study or vendor demonstration on its own samples, without independent replication \\
E2 Replicated & Two or more independent studies on different samples report consistent capability \\
E3 Comparatively evaluated & Evaluation against a stated baseline with reported false-positive and false-negative behavior, on a shared or released dataset \\
E4 Standardized & A published test method with defined procedure and acceptance criteria, executable by an accredited party, producing a per-lot or per-unit record \\
\midrule
\multicolumn{2}{@{}l}{\textit{Relationship strength of a control to a standards clause}} \\
Direct (D) & The control implements the clause and produces the evidence the clause requires \\
Partial (P) & The control implements part of the clause, but additional controls are required for full implementation \\
Supporting (S) & The control supplies capability or evidence the clause relies on but does not satisfy it alone \\
\midrule
\multicolumn{2}{@{}l}{\textit{Disposition of an assessed claim}} \\
Conforming & Evidence shows the implementation meets the clause for the assessed scope \\
Partially conforming & Evidence shows the implementation meets part of the clause, or meets it for part of the scope \\
Nonconforming & Evidence shows the implementation does not meet the clause, or contradicts the claim \\
Not assessed & Evidence is unavailable or out of scope, and the missing evidence is explicitly identified \\
\bottomrule
\end{tabularx}
\tabnote{The evidence grade describes a control class as the literature and the standards leave it. It is not a statement about any particular product, and a high grade does not imply that a given organization operates the control.}
\end{table}

\subsection{Recording One Instance of the Chain}\label{sec:record}
An instance of the chain in Fig.~\ref{fig:chain} is recorded as a single row with nine fields: the governing requirement, the assurance claim made in response to it, the exposure with its class and its stage of introduction, the stage of discovery, the access class and capability tier needed, the consequence class, the responsible actor with any supporting actors, the control category and its concrete implementation, the objective evidence with its grade, and the disposition with its rationale and any missing evidence, Fig.~\ref{fig:toolchain_exposure}. Four recording rules follow, and Section~\ref{sec:cases} applies them to three documented incidents.

\textit{Record the control as an implementation, not as a category.} A policy stating that debug ports are locked is not evidence that a given production lot was locked.

\textit{Separate documentary from technical evidence.} A certificate of conformance shows that a document was issued, not that a part is genuine. Test results obtained under AS6171A methods~\cite{SAE_AS6171A} or fingerprint verification provide technical evidence, and a claim of authenticity needs both kinds when the source is not authorized.

\textit{Record evidence reuse explicitly.} One tomography record can support a counterfeit-avoidance claim and a routing-integrity claim, but each link is assessed separately, and reuse does not show that every linked claim is satisfied.

\textit{Version and revalidate.} A record is revalidated when a referenced clause is revised or withdrawn, when a supplier, process, or design changes, and when the assurance level of the product changes. Section~\ref{sec:crosswalkval} states the maintenance protocol this implies for the standards crosswalk.
\section{Security Exposures Across the PCBA Lifecycle}\label{sec:exposures}
This is the core section of the survey. It takes each lifecycle stage in turn and follows the first half of the chain. Then it explores which exposures the stage introduces, which attack mechanisms those exposures enable, which consequences follow, and which actor was in a position to prevent the exposure. Controls and their evidence are deferred to Sections~\ref{sec:mitigation} and~\ref{sec:inspection}, and the corpus counts behind the coverage claims to Section~\ref{sec:findings}. Table~\ref{tab:stagemap} is the consolidated mapping, while the prose explains the entries that require additional context.

\begin{table*}[!tb]
\centering
\caption{Consolidated Mapping From Lifecycle Stage to Exposure, Attack Mechanism, Consequence, and Responsible Actor}
\label{tab:stagemap}
\scriptsize
\setlength{\tabcolsep}{2.8pt}
\renewcommand{\arraystretch}{1.15}
\begin{tabularx}{\textwidth}{@{}L{0.8cm}L{1.9cm}YL{1.15cm}L{0.95cm}L{1.6cm}L{2.15cm}L{2.15cm}@{}}
\toprule
Stage & Exposure & Attack mechanism enabled & Access & Tier & Consequence & Responsible actor & Key sources \\
\midrule
S1 & X1 design data & Added parts, antennas, or rerouting inserted into released files, together with copying and overproduction of the design & A1, A2 & T2 & K1, K3, K2 & R1 design org., R4 for subcontractor flow-down & \cite{Russ2021MCU,Russ2022WLAN,Zhu2021PCBench} \\
S1 & X2 toolchain and libraries & Defective or subverted EDA tools, altered symbol and footprint libraries, poisoned generative assistants, unverifiable CAM output & A1, A2 & T2--T3 & K3, K5, K4 & R2 tool and library vendors, R1 as integrator & \cite{Thompson1984Trust,Zhao2025PCBFen,Mankali2025RTLBreaker} \\
S1 & X3 architecture & Cleartext or unauthenticated buses, absent root of trust, recoverable secrets, and unbounded update paths that remain exploitable throughout the life of the product & A4, A1 & T1 & K1, K3, K4 & R1 design org. & \cite{Harrison2025SoK,Mell2024IR8517,CISA2021Rockwell} \\
S1, S3 & X1 malicious logic in components & Dormant logic or analog cells in a purchased device, including undocumented debug access & A2 & T3 & K1, K4 & R1 at selection, R3 supplier & \cite{King2008Malicious,Yang2016A2,Skorobogatov2012Backdoor,Adee2008KillSwitch} \\
S2 & X4 materials & Laminate, finish, or solder substituted for cost savings or with degradative intent, causing failures to appear months into service & A2, A3 & T2 & K5, K6 & R3 material supplier, R5 incoming quality & \cite{Lando1979CAF,Goyal2002ENIG} \\
S2, S3 & X12 records & Falsified certificates of conformance and traceability data presented in place of technical evidence & A2 & T2 & K3, K7 & R3 supplier, R4 procurement & \cite{Guin2014ProcIEEE,SASC2012Counterfeit} \\
S3 & X5 components & Recycled, remarked, overproduced, cloned, out-of-specification, or tampered parts bought through brokers and the open market & A2, A3, A4 & T1 & K5, K7, K1 & R4 procurement, R3 sub-tier suppliers & \cite{Guin2014ProcIEEE,Pecht2006Bogus,Obermaier2020DropIn} \\
S3 & X1 data at subcontractors & Design data held by sub-tier fabricators enables unauthorized fabrication and cloning & A2 & T2 & K2, K7 & R4 procurement, R1 for what is released & \cite{Guin2014JETTA,Tehranipoor2015Book} \\
S4 & X6 provisioning state & Product shipped in a non-release configuration with debug left unlocked or unlock credentials shared across devices & A4 & T1 & K1, K2 & R6 provisioning org., R5 contract mfr. & \cite{Shwartz2018IoTRE,Obermaier2017Shedding,MITRE2026CWE} \\
S4 & X6 keys and images & Key or bitstream protection broken after the fact, so provisioning cannot be repaired in the field & A4 & T2 & K1, K2, K3 & R6 provisioning org., R1 for the mechanism chosen & \cite{Ender2020Starbleed,Kataria2019Thangrycat} \\
S5 & X8 structure & Implants and add-on circuits, dies concealed under packages or inside the stack-up, rerouted conductors & A2 & T2--T3 & K1, K3 & R5 fabricator and assembler & \cite{Kabin2024Stealth,Kinugawa2019Interceptor,Janushkevich2020FakeCisco} \\
S5 & X7 process & Reflow profile, paste volume, or thermal handling altered to produce joints that pass test and fail under service cycling & A2 & T2 & K5, K6 & R5 process and quality engineering & \cite{Yunus2003Voids,Bernasko2009Reflow} \\
S5, S6 & X7 moisture and ESD & Dry packs opened, floor life exceeded, moisture level relabeled, baking skipped, electrostatic handling lapsed & A2, A3 & T1 & K5 & R5 assembler, R7 logistics & \cite{Kitano1988Cracking,JEDEC_JSTD033D,Guitard2004ESD} \\
S6 & X9 custody & Substitution, relabeling, diversion, interdiction, and resale through non-authorized channels & A3 & T1--T3 & K7, K1, K5 & R7 logistics and receiving, R4 procurement & \cite{DOJ2024Aksoy,Appelbaum2013ANT,SAE_AS6081A} \\
S7 & X10 interfaces & Debug and test port access, external bus probing and interception, firmware extraction & A4 & T1--T2 & K1, K2 & R8 owner and service org., R1 for the design choice & \cite{Rosenfeld2010JTAG,Ning2019ARMDebug,Vasile2018Firmware,Winter2013TPM} \\
S7 & X11 observability & Power, timing, and electromagnetic side channels, together with fault injection through supply, clock, and regulator interfaces & A4 & T2 & K1, K3 & R1 for architecture and layout, R8 for physical access & \cite{vanEck1985,Kocher1999DPA,Genkin2015Radio,Boneh1997Faults,Chen2021VoltPillager} \\
S7 & X11 reconstructability & Tomographic and optical reconstruction of connectivity, netlists, and design files from a purchased board & A4 & T2 & K2 & R1 for anti-RE measures, R8 for disposal of spares & \cite{Asadizanjani2017PCBRE,Koblah2023Via} \\
S7 & X3 analog paths & Out-of-band signal injection and intentional electromagnetic interference into sensor and control paths & A4 & T2 & K3, K6, K4 & R1 for layout and plausibility checks, R8 for siting & \cite{Kune2013GhostTalk,Yan2020SoK,Mohammed2024IEMI} \\
S7 & X10 update path & Attacker-supplied firmware delivered through the legitimate management or update path, leaving devices unrecoverable & A1 & T2--T3 & K4, K6 & R8 operator for access, R1 for update authentication and recovery & \cite{Lee2016Ukraine,Viasat2022KASAT,GuerreroSaade2022AcidRain} \\
S8 & X13 residual data & Recovery of keys, firmware, and data from decommissioned boards and memory devices & A3, A4 & T1--T2 & K1, K2 & R8 owner, R9 disposition provider & \cite{Skorobogatov2005Remanence,Garfinkel2003Remembrance,Wei2011SSD} \\
S8 & X13 harvesting & Components removed from discarded boards, remarked, and resold, re-entering the chain at S3 & A3, A4 & T1 & K7, K5 & R9 recycler, R8 owner at decommissioning & \cite{SASC2012Counterfeit,Guin2014ProcIEEE,Balde2024Ewaste} \\
\bottomrule
\end{tabularx}
\tabnote{Access classes and capability tiers are defined in Table~\ref{tab:adversary}, exposure classes in Table~\ref{tab:exposures}, consequence classes in Table~\ref{tab:consequences}, and actor groups in Table~\ref{tab:actors}. Tier entries give the capability needed for the mechanism in the row, which for architecture and field exposures is the exploitation tier.}
\end{table*}

\subsection{Design and EDA Handoff (S1)}\label{sec:s1}
S1 is the only stage whose output is copied onto every unit ever built. An exposure introduced here is not a defect in one board but a property of the product line, and no downstream inspection that uses the released data as its reference can detect it.

\subsubsection{Integrity and Confidentiality of Released Design Data (X1)}
Design data leaves the design organization in files that fabricators and assemblers are expected to edit for panelization and manufacturability, so a changed file is not suspicious in itself. Russ demonstrated how readily such files can be altered by adding a fully functional microcontroller to an embedded system's control bus~\cite{Russ2021MCU}, and Russ et al. added a wireless LAN patch antenna that would be difficult to detect by eye~\cite{Russ2022WLAN}. Ghosh et al. showed that outsourced design and fabrication make board-level Trojans feasible, and that field-programmability features such as test ports, probe pins, and unused sockets extend the attack surface~\cite{Ghosh2015PCBTrojan}. PCBench defined board-level attack vectors with construction rules and a toolflow that inserts Trojans into open-source board designs~\cite{Zhu2021PCBench}. The consequences are K1 and K3 when the addition observes or alters function, and K2 when the same access is used to copy rather than modify. The responsible actor is R1, and R4 where design data flows to subcontractors under a purchase order.

\subsubsection{Security of the Design Toolchain (X2)}\label{sec:toolchain}
Among the exposures that the PCBA literature treats least, and the most recent to receive attention, is the toolchain itself. A board design is not written by hand but produced by a chain of programs and data files, each of which can alter the artifact without altering the designer's intent. Thompson's argument that a compiler can subvert every program built with it, while remaining invisible in the source~\cite{Thompson1984Trust}, transfers without modification to a board flow in which schematic capture, simulation, autorouting, design-rule checking, panelization, and photoplotter generation each rewrite the design. Only 6 of the 107 coded works address this class, and the exposure has five distinguishable parts.

\textit{Tool defects that silently alter the artifact.} PCBFen mutated netlists into functionally equivalent forms and found 12 bugs in PCB design toolchains, including simulation inconsistencies in which the tool's own model of the board disagreed with the board~\cite{Zhao2025PCBFen}. A tool that silently alters connectivity is indistinguishable, at the output, from an adversary that does the same, because both produce a board that differs from the designer's intent while every review of the intent passes. NIST IR~8517 enumerates hardware security failure scenarios derived from hardware weakness types and provides a vocabulary for seeding claims about this class~\cite{Mell2024IR8517}, and PCBSecure evaluates the exposure of a layout before fabrication~\cite{ElMiligi2013PCBSecure}.

\textit{Library and third-party block integrity.} Symbol libraries, footprint libraries, simulation models, and purchased blocks are data the designer did not author and rarely verifies. A footprint with a transposed pin assignment, a model whose behavior differs from the part, or a block containing dormant logic enters the design through the same path as legitimate content and is reproduced on every board. The corresponding class in software supply chains is well documented: a taxonomy of 107 attack vectors linked to 94 incidents shows how broadly this channel has been exploited when the artifacts are packages rather than footprints~\cite{Ladisa2023SoK}. No comparable empirical study exists for board design libraries, which is a gap this survey records rather than fills.

\textit{Generative assistance as a new entry point.} LLM-based design assistance is now part of the toolchain. It introduces a model-mediated toolchain dependency whose outputs require independent verification. The GHOST framework generated functional and synthesizable Trojans in 88.88\% of attempts with GPT-4, and every synthesizable Trojan it produced evaded a machine-learning Trojan detector~\cite{Faruque2025GHOST}. LATENT inserted analog Trojans that remain inactive over most of the input range, with an average activation range of 15.74\%, causing 11.3\% performance degradation when triggered~\cite{Chaudhuri2025LATENT}. RTL-Breaker showed that poisoned training data can plant backdoors in model-generated hardware description code~\cite{Mankali2025RTLBreaker}. These works target register-transfer-level code, which is the form of the programmable logic mounted on many boards, and they lower the capability tier needed to introduce an S1 exposure from T3 toward T2. At board level the assistive capability is still weak, which is its own kind of exposure. On 300 board-level schematic design tasks, the best model reached an overall pass rate of 8.15\%~\cite{Qiu2026HWEBench}, so output accepted without electrical review is a defect source in its own right.

\textit{Unverifiable transformation between release and fabrication.} The design package that the designer approves and the photoplotter data that the fabricator executes are different artifacts connected by CAM transformations. A defect or subversion in that chain can therefore change the fabricated artifact without changing the design intent reviewed upstream. Software supply-chain mechanisms demonstrate that transformation provenance is technically feasible: in-toto binds process steps to their actors and input and output artifacts~\cite{TorresArias2019InToto}, reproducible builds test whether identical inputs reproduce identical outputs~\cite{Lamb2022Reproducible}, and SLSA~\cite{OpenSSF2023SLSA} and NIST SP~800-218~\cite{Souppaya2022SP800218} define corresponding build-provenance practices. IPC-2581C provides a product model capable of carrying design and assembly data end to end~\cite{IPC_2581C}. Section~\ref{sec:attest} examines how such evidence could bind the approved release to fabrication data, and Section~\ref{sec:stdgaps} evaluates whether the examined standards require that binding.

\textit{Toolchain confidentiality.} Cloud-hosted EDA, shared libraries, and model-based assistance all move design data outside the design organization's boundary, which converts an X2 exposure into an X1 one. Trusted board suppliers are already obliged to restrict export-controlled design data and to approve publication~\cite{IPC_1791E}. Those clauses were not written with hosted tools or model context windows in mind.

The responsible actor for X2 is R2 for what it ships and R1 as the integrator that accepts it. The consequences are K3 and K5 when the alteration is functional, and K4 where it is triggerable.

\subsubsection{Architecture Decisions That Become Permanent Exposures (X3)}
Harrison et al. traced the attacks most often cited as motivation for board-level research to missing security architecture and to implementation errors~\cite{Harrison2025SoK}. The weaknesses are catalogued. Cleartext transmission of sensitive information, components that cannot be updated, and the absence of an immutable root of trust are all design-stage entries in CWE~\cite{MITRE2026CWE}. What distinguishes X3 from other exposures is its persistence. The Rockwell controller key held in recoverable form by engineering software was disclosed in 2021~\cite{CISA2021Rockwell} and exploited in 2026 against more than 30 water and wastewater systems~\cite{Belmonte2026Water}, five years in which every downstream actor held a board they could not fix. Layout is part of architecture for physical attacks, because grounding, return paths, filtering, and power-delivery design govern both emission and susceptibility ~\cite{Ott2009}, and these too are fixed at S1.

\subsection{Raw Materials (S2)}\label{sec:s2}
Laminates, prepreg, copper foil, solder mask, and surface finishes determine insulation, impedance, and joint reliability. Conductive anodic filaments grow along glass fibers under humidity and voltage bias and create shorts between conductors~\cite{Lando1979CAF}. Defective electroless nickel immersion gold finishes produce brittle solder-joint fractures~\cite{Goyal2002ENIG}. A laminate or finish substituted for cost or with degradative intent therefore produces failures months into service that are indistinguishable from reliability escapes, which makes K5 the characteristic consequence and K6 the one that matters in safety-relevant products.

The available controls are qualification testing under IPC-6012F~\cite{IPC_6012F} and material traceability under IPC-1782B~\cite{IPC_1782}, and the available evidence is the certificate of conformance, which is an X12 exposure in its own right. \emph{No work in the coded corpus treats material substitution as an adversarial exposure} (Section~\ref{sec:findings}). The failure-mechanism literature cited above describes precisely what a degradative adversary would aim to cause, but models it as a process escape rather than as an act, and therefore never asks whether the two can be distinguished after the fact. This is an absence of evidence rather than evidence of absence, and Section~\ref{sec:validity} explains why it should not be read as an absence of risk.

\begin{figure*}[!htb] 
\centering 
\includegraphics[ width=.85\textwidth, keepaspectratio ]{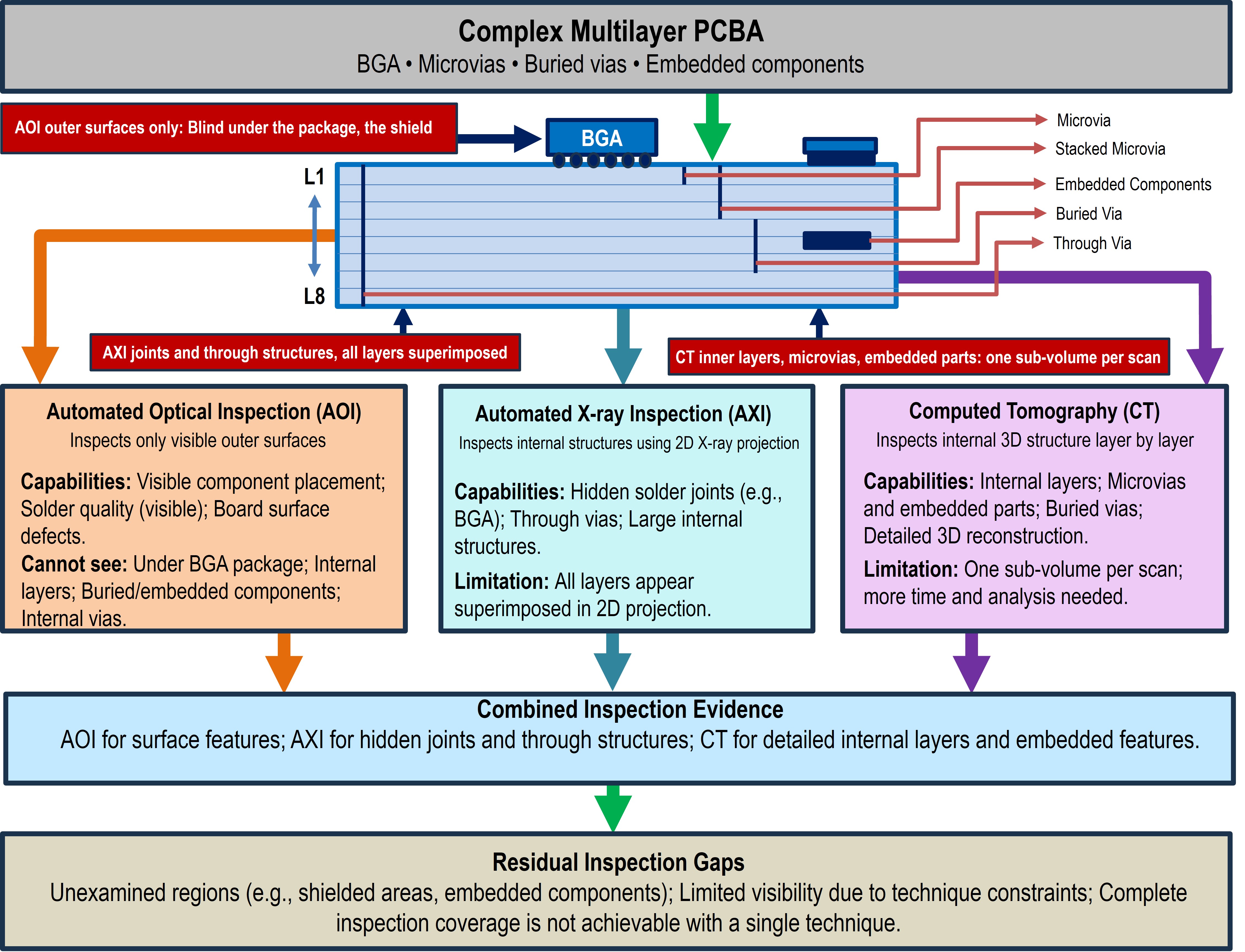} 
\vspace{-0.5em}
\caption{Complementary inspection coverage for a complex multilayer PCBA. Automated optical inspection (AOI) examines visible surface features, automated X-ray inspection (AXI) reveals hidden joints and through-structure features in a superimposed projection, and computed tomography (CT) resolves internal layers and embedded features using three-dimensional reconstruction. Combining these modalities broadens inspection evidence, although technique-specific limitations leave residual regions that may remain unexamined.}
\label{fig:provenance_exposure} 
\vspace{-1.2em}
\end{figure*}

\subsection{Sub-Tier Sourcing (S3)}\label{sec:s3}
Counterfeit parts can enter through multi-tier supplier networks and open-market channels, making provenance and source authorization integral to counterfeit-risk control. Guin et al. classify counterfeits as recycled, remarked, overproduced, out-of-specification or defective, cloned, forged-documentation, and tampered parts.  They report that recycled and remarked parts together account for more than 80\% of counterfeit incidents, with recycled parts removed from used boards, repackaged, remarked with forged information, and sold as new~\cite{Guin2014ProcIEEE}. Counterfeit electronics constitute a supply-chain assurance problem that cannot be addressed by inspection alone and instead requires a combination of trusted or authorized sourcing, supplier qualification, lifecycle traceability, risk-appropriate authentication and testing, incident reporting, and coordinated action across the supply chain~\cite{Pecht2006Bogus,Guin2014JETTA,Tehranipoor2015Book,BIS2010Counterfeit,SASC2012Counterfeit}. A systems-engineering treatment relates these risks to system resilience~\cite{DiMase2015Framework}.

Two aspects deserve emphasis because they are usually treated as reliability rather than security problems. First, \emph{substitution changes security properties, not only reliability}. Drop-in replacement and counterfeit microcontrollers that are functionally compatible with an original can lack the firmware read-out protection that the design relies on~\cite{Obermaier2020DropIn}, so a board that passes functional test may expose its firmware, a K1 and K2 consequence from a part chosen for cost. Second, \emph{sub-tier sourcing is also a design-data exposure}. Sub-tier fabricators and subcontractors receive the design package, which extends X1 beyond the tier-1 supplier and beyond the visibility of the buyer's procurement function. Section~\ref{sec:ntier} treats the scalability of provenance past the immediate supplier as a control problem in its own right.

\subsection{Tier-1 Provisioning (S4)}\label{sec:s4}
Provisioning turns an assembled board into a device with identity, firmware, configuration, and a lock state. Its characteristic weaknesses are catalogued in CWE as products released in a non-release configuration, debug interfaces without access control or with internal assets exposed at an unsafe debug level, and unlock credentials shared across devices~\cite{MITRE2026CWE}. Security analyses of consumer and industrial devices have recovered firmware and credentials from production units with low-cost hardware techniques~\cite{Shwartz2018IoTRE}, and read-out protection of a widely used microcontroller family was downgraded and bypassed with optical and debug-interface techniques~\cite{Obermaier2017Shedding}, which shows that a lock set at provisioning is only as strong as the silicon that enforces it.

Provisioning can also be defeated after the fact in ways that cannot be repaired. The bitstream encryption of an FPGA family was broken in a manner that cannot be patched in deployed devices~\cite{Ender2020Starbleed}, and a hardware trust anchor implemented in reprogrammable logic was bypassed by direct bitstream manipulation~\cite{Kataria2019Thangrycat}. The structural point is that S4 creates the identities and lock states on which every later control depends. A compromised provisioning station undermines every attestation the device will ever produce (Section~\ref{sec:attest}), and it is held by R6, frequently a contract manufacturer, rather than by the organization that will rely on the result. With 8 coded works, S4 is the second least studied stage in the corpus and the one whose failure propagates furthest.

\subsection{Manufacturing and Assembly (S5)}\label{sec:s5}
\subsubsection{Structural Modification (X8)}
Kabin et al. hid dies inside parts of a board and under a ball-grid-array package, and found such manipulations feasible and extremely hard to detect by optical and X-ray inspection when done thoroughly~\cite{Kabin2024Stealth}. Mehta et al. analyzed how PCB-level implants of the kind described in the disputed 2018 report could be implemented and detected~\cite{Mehta2020BigHack}. This work establishes technical feasibility and detection approaches rather than independently confirming the reported incident~\cite{Robertson2018BigHack}. A leaked catalog separately listed hardware implants for commercial computing and network equipment~\cite{Appelbaum2013ANT}. Kinugawa et al. showed that a small circuit powered by externally irradiated electromagnetic waves can be mounted on a device to force information leakage from equipment that does not otherwise leak~\cite{Kinugawa2019Interceptor}, which is an implant with no power budget of its own and therefore no quiescent-current signature. The counterfeit switches of Section~\ref{sec:case1} carried add-on circuitry and evidence of rework~\cite{Janushkevich2020FakeCisco}. A physical testbed with Trojan-free and Trojan-inserted boards supports evaluation of detection methods~\cite{Krishnamurthy2023Testbed}. Section~\ref{sec:hdi} examines why this exposure is getting harder to inspect as boards get denser.

\subsubsection{Process Integrity (X7)}
Solder joints can be made to fail early without any visible defect. Voids reduce the fatigue life of BGA and chip-scale package joints~\cite{Yunus2003Voids}, and the reflow profile and subsequent thermal aging control intermetallic growth~\cite{Bernasko2009Reflow}. An insider who changes peak temperature, time above liquidus, or paste volume produces joints that pass optical inspection and functional test and fail under field thermal cycling. Plastic packages absorb moisture, and during reflow the vapor pressure causes delamination and package cracking~\cite{Kitano1988Cracking}. J-STD-033D defines dry packing, floor life, and baking, with floor life ranging from unlimited at moisture sensitivity level~1, 168~h at level~3, and 24~h at level~5a~\cite{JEDEC_JSTD033D}. An adversary with custody of parts can open dry packs, exceed floor life, relabel the level, or skip baking, and the resulting internal delamination is invisible externally. Electrostatic discharge can likewise leave latent damage that passes test and later reduces reliability~\cite{Guitard2004ESD}. Components embedded in the substrate protect against probing and imaging but complicate inspection and extend the supply chain for the embedded parts~\cite{Bauer2013Embedded}.

What unites these vectors is that their evidence is documentary rather than physical: the reflow profile record, the floor-life log, the handling record. They are the clearest case in the survey where detection depends on X12 record integrity rather than on inspection, and where a control that protects records is worth more than a control that images boards.

\subsection{Warehousing and Distribution (S6)}\label{sec:s6}
Boards and parts in storage, transit, customs, resale, and return channels can be substituted, relabeled, diverted, or opened. CAPEC lists manipulation during distribution and malicious gray-market hardware as attack patterns~\cite{MITRE2023CAPEC}, and interdiction, the interception of shipments to install implants, is among the attacks most often cited as motivation for board-level defenses~\cite{Harrison2025SoK,Appelbaum2013ANT}. Counterfeit networking equipment has been imported in small parcels to evade customs and sold through online storefronts, with customs seizing about 180 shipments between 2014 and 2022 and the equipment reaching U.S. military platforms~\cite{DOJ2024Aksoy}. Storage is also where moisture-sensitive parts lose dry-pack protection and where electrostatic handling controls lapse~\cite{JEDEC_JSTD033D,Guitard2004ESD}, so S6 inherits X7 from S5 without inheriting the process records that would evidence it. AS6081A applies to independent distributors and brokers, the channel through which most counterfeit parts reach defense suppliers~\cite{SAE_AS6081A,SASC2012Counterfeit}.

\subsection{Deployment, Field Access, and Maintenance (S7)}\label{sec:s7}
S7 accounts for 37 of the 107 coded works, second only to S5, and it is the stage at which the exposures created at S1 and S4 are finally exploited.

\subsubsection{Interfaces, Buses, and Firmware (X10)}
The IEEE~1149.1 test access port and related test infrastructure give privileged access to memory, registers, and scan chains~\cite{IEEE1149_1}. Rosenfeld and Karri described attacks that sniff, modify, or inject test data on shared test chains~\cite{Rosenfeld2010JTAG}, and Valea et al. surveyed threats and countermeasures across IEEE test standards~\cite{Valea2019Survey}. On ARM platforms, the debug architecture allowed a less privileged processor to debug a more privileged one and extract protected secrets~\cite{Ning2019ARMDebug}. Firmware can be read through debug ports, through external memory buses, by desoldering and reading memory devices, or by bypassing read-out protection. Vasile et al. systematized these techniques for embedded devices~\cite{Vasile2018Firmware}. Buses between components are observable. The low-pin-count interface of a trusted platform module can be intercepted and manipulated~\cite{Winter2013TPM}, and trusted platform modules have been attacked through timing leakage combined with lattice techniques~\cite{Moghimi2020TPMFAIL}. The consequences are K1 and K2, and the responsible actor is split, R8 controls physical access, but R1 chose whether the interface authenticates.

\subsubsection{Observability and Reconstructability (X11)}
Side-channel analysis recovers secrets from physical observables. Van Eck showed in 1985 that electromagnetic emanations from video displays can be reconstructed at a distance~\cite{vanEck1985}, and Kocher, Jaffe, and Jun introduced differential power analysis~\cite{Kocher1999DPA}. Board and system scale changes the attack distance rather than the principle. RSA keys have been extracted from laptops through cheap radio receivers observing windowed exponentiation~\cite{Genkin2015Radio}. Fault attacks induce computational errors and exploit them, from the demonstration that a single faulty signature can reveal an RSA key~\cite{Boneh1997Faults} to board-level paths such as VoltPillager, which injected commands on the serial voltage-identification bus between a processor and its voltage regulator to fault enclave code~\cite{Chen2021VoltPillager}. The board-level character of the last example is the point. The exploited object was a trace between two packages, which is an S1 layout decision.

Reverse engineering recovers components, connectivity, and function, and it is dual-use because the same methods verify boards (Section~\ref{sec:inspection}). Asadizanjani et al. reconstructed boards nondestructively from X-ray tomography~\cite{Asadizanjani2017PCBRE}. Later work automated via detection~\cite{Botero2020Via}, made it 4.5 times faster for discrete images and 24.1 times faster for volumetric images than an iterative Hough-based method~\cite{Koblah2023Via}, corrected distortions in tomography scans with an 18.55\% improvement in design visibility over nine scans~\cite{Fafard2023Rectification}, and brought the reconstruction of design files from tomography within reach of a skilled adversary. Angled tomography reaches sub-micron resolution on large boards in minutes per scan~\cite{True2022AngledCT}, which reduces the elapsed-time factor in the JIL rating for reconstruction and therefore lowers the tier at which K2 becomes achievable.

\subsubsection{Analog Paths and Signal Injection (X3 at S7)}
Analog sensor paths cannot be authenticated. Electromagnetic interference injected into analog sensors manipulates measured values~\cite{Kune2013GhostTalk}, and these attacks have been organized into a taxonomy and a sensor security model~\cite{Giechaskiel2020Taxonomy,Yan2020SoK}. Mohammed et al. attacked the sensing boards of electric-vehicle charging equipment, evaluated differential signaling, via fencing, optical interconnects, and route-hopping multiplexers as countermeasures, and showed adaptive strategies that circumvent the effective ones~\cite{Mohammed2024IEMI}. The consequence class is K3 in the first instance and K6 wherever the manipulated value drives a physical process.

\subsubsection{Remote Firmware Sabotage Through the Update Path (X10)}
Disruptive sabotage through firmware has been documented twice at scale. In the 2015 attack on Ukrainian distribution utilities, custom malicious firmware rendered serial-to-Ethernet converters inoperable and unrecoverable, preventing operators from sending remote commands to re-close breakers~\cite{Lee2016Ukraine}. On 24 February 2022, attackers who had entered the management segment of the KA-SAT satellite network through a misconfigured VPN appliance disabled tens of thousands of user modems, which also cut remote access to about 5,800 wind turbines in Germany~\cite{Viasat2022KASAT}. A wiper for MIPS-based modems consistent with the attack was later identified~\cite{GuerreroSaade2022AcidRain}. Both used the legitimate management path and left devices unusable until they were physically serviced or replaced. Stuxnet illustrates the degradative counterpart at controller level, altering equipment operation while reporting normal values~\cite{Langner2011Stuxnet}. ATT\&CK records these behaviors as firmware corruption, system firmware, and, for industrial systems, device restart or shutdown and loss of availability~\cite{MITRE2026ATTACK}. The exposure is an S1 one in both cases, because accepting unauthenticated firmware and lacking a protected recovery path are architecture decisions.

\subsection{End of Life and Recycling (S8)}\label{sec:s8}
The world generated a record 62 million tonnes of electronic waste in 2022, and only 22.3\% of it was documented as formally collected and recycled~\cite{Balde2024Ewaste}. Boards leaving documented end-of-life channels can become sources of harvested components. For example, the Senate investigation recorded testimony describing components recovered from discarded electronics and subsequently entering counterfeit supply chains~\cite{SASC2012Counterfeit}. Decommissioned boards also retain data. Flash memory keeps recoverable charge after erasure~\cite{Skorobogatov2005Remanence}, used drives sold without sanitization contained recoverable personal and corporate data~\cite{Garfinkel2003Remembrance}, and built-in sanitization commands of solid-state drives were not always implemented correctly~\cite{Wei2011SSD}. Image datasets from recycling facilities support automated component recovery~\cite{Pramerdorfer2015DSLR,Junior2022WPCB}, which illustrates how quickly harvested boards can be inventoried.

S8 is where the lifecycle closes into a loop. The consequence of a failure here is borne at S3 by a different organization, usually in a different country, several years later. That structural feature, rather than any technical difficulty, helps explain why only 3 coded works address end-of-life sanitization and disposal controls (C9).

\subsection{Cross-Stage Propagation}\label{sec:propagation}
Two patterns cut across the stages and are needed for the findings in Section~\ref{sec:findings}.

\textit{Introduction and discovery separate systematically.} In every incident analyzed in Section~\ref{sec:cases}, the stage of introduction differed from the stage of discovery, and in two of the three the discovery came from a failure rather than from any planned inspection. The design-stage exposures of Section~\ref{sec:s1} are the extreme case, since they are introduced once and discovered, if at all, across the entire installed base.

\textit{Degradative vectors are designed to be indistinguishable from reliability escapes.} Table~\ref{tab:degradative} consolidates the vectors whose failures resemble wear-out. They share a property that makes them attractive to an adversary and awkward for a defender. Their detection depends largely on process, handling, and material records rather than on inspection of the finished board, which moves the burden from C7 to C6 and X12, and therefore from a laboratory to a records-management function. Reliability-based Trojans are the deliberate form of the same idea, using accelerated aging mechanisms so that behavior is within specification at test time~\cite{Shiyanovskii2010Reliability,Cook2019ReliabilityTrojan}.

\begin{figure*}[!htb] 
\centering 
\includegraphics[ width=.9\textwidth, keepaspectratio ]{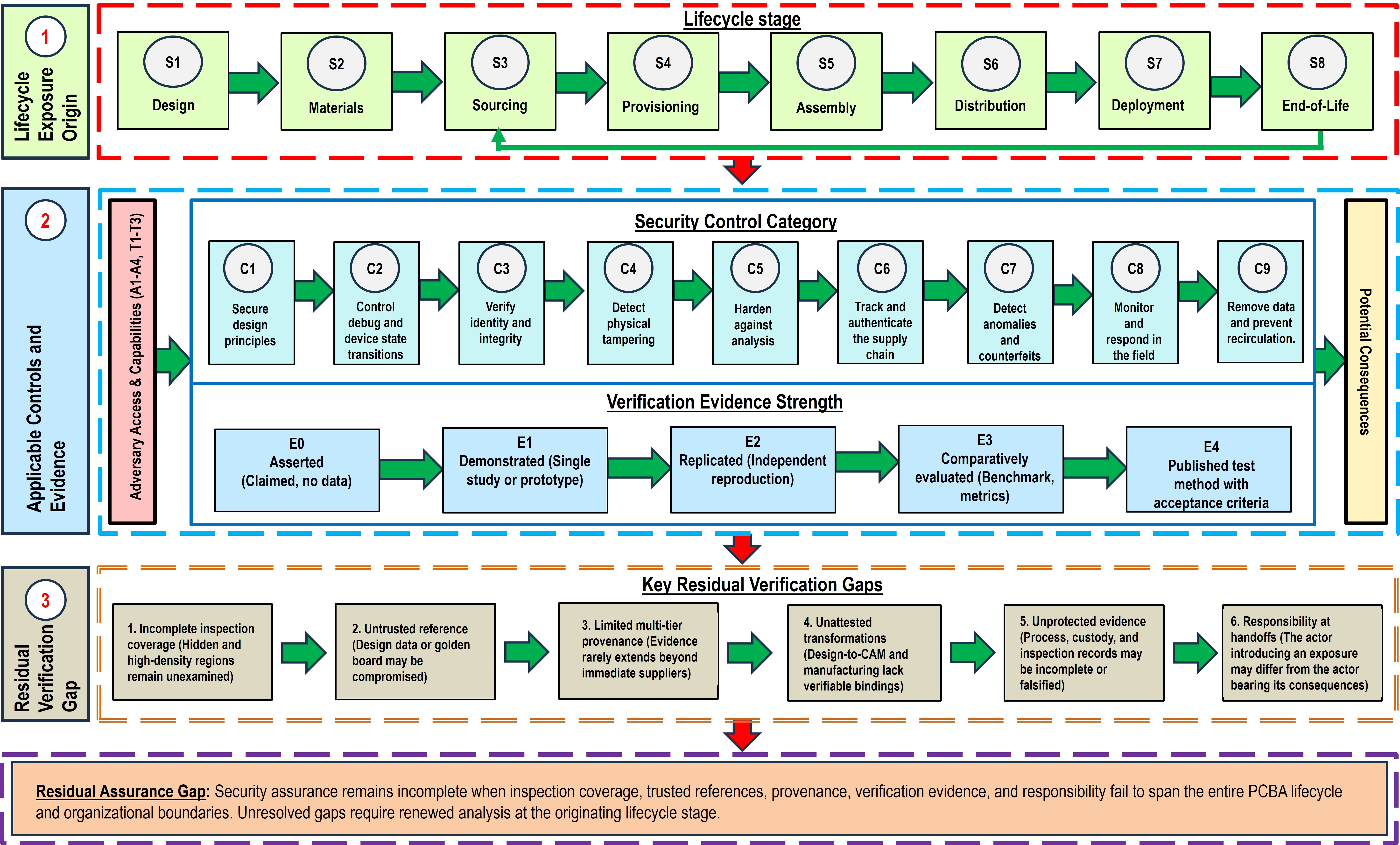}
\vspace{-0.5em}
\caption{Relationship between lifecycle exposures, applicable controls, and assurance evidence. Controls prevent, detect, respond to, or recover from an exposure, but an assurance claim is supportable only when the control produces objective evidence tied to the relevant design revision, production lot, unit, or lifecycle event. Residual exposure remains where control coverage or evidence strength is incomplete.}
\label{fig:control_evidence_relationship} 
\vspace{-1.0em}
\end{figure*}

\begin{table*}[!tb]
\centering
\caption{Vectors Whose Consequences Resemble Reliability Escapes, and the Evidence That Would Distinguish Them}
\label{tab:degradative}
\footnotesize
\setlength{\tabcolsep}{3pt}
\renewcommand{\arraystretch}{1.12}
\begin{tabularx}{\textwidth}{@{}L{2.9cm}L{1.1cm}L{1.35cm}L{2.6cm}YL{2.85cm}L{1.95cm}@{}}
\toprule
Vector & Stage & Exposure & Trigger or activation & Why detection at the board is difficult & Evidence that would distinguish it & Sources \\
\midrule
Substituted laminate or surface finish & S2, S5 & X4 & Humidity, bias, and temperature over time & Failures resemble wear-out and appear months into service & Lot traceability with coupon tests tied to the shipped lot & \cite{Lando1979CAF,Goyal2002ENIG,IPC_6012F} \\
Latent solder defects from reflow manipulation & S5 & X7 & Thermal cycling in service & Joints pass optical inspection and functional test & Integrity-protected reflow profile logs plus X-ray void measurement & \cite{Yunus2003Voids,Bernasko2009Reflow,IPC_JSTD001H} \\
Moisture-sensitivity-level abuse & S5, S6 & X7 & Reflow after floor life is exceeded & Internal delamination is not externally visible & Dry-pack and floor-life records plus acoustic microscopy & \cite{Kitano1988Cracking,JEDEC_JSTD033D,Shook1992SAM} \\
Electrostatic discharge latent damage & S5, S6 & X7 & Continued operation after the event & Damaged devices pass test & Handling records and screening at the handling boundary & \cite{Guitard2004ESD} \\
Recycled or out-of-specification parts & S3, S8 & X5 & Accumulated prior aging & Parts pass basic functional test & AS6171A test reports and on-chip aging signatures & \cite{Guin2014ProcIEEE,Zhang2014Recycled,SAE_AS6171A} \\
Reliability-based Trojans & S1, S3 & X1 & Accelerated aging mechanisms & Behavior is within specification at test time & Design review and trusted sourcing records & \cite{Shiyanovskii2010Reliability,Cook2019ReliabilityTrojan} \\
Controller logic manipulation & S7 & X10 & Process condition in service & Operators are shown falsified normal values & Code integrity attestation and independent measurement & \cite{Langner2011Stuxnet} \\
\bottomrule
\end{tabularx}
\tabnote{Every row has K5 as its primary consequence and K6 wherever the product is safety-relevant. In most rows the distinguishing evidence depends on a record produced upstream, which is why record integrity (X12) matters for this family of vectors.}
\end{table*}
\section{Mitigation and Assurance Across the Lifecycle}\label{sec:mitigation} 
This section completes the chain (Fig.~\ref{fig:control_evidence_relationship}). For each exposure class, it identifies the controls that can realistically be applied by the actor who holds the stage, the objective evidence those controls produce, the grade of that evidence on the scale of Table~\ref{tab:evidence}, and the residual exposure that remains. Table~\ref{tab:controlmap} consolidates the answer to RQ4 and should be read as the counterpart of Table~\ref{tab:stagemap}. 

Inspection and test (C7), the largest control category, is treated separately in Section~\ref{sec:inspection}. Three cautions apply throughout. First, controls are compared only where the literature supplies comparable evidence. Otherwise, we characterize applicability, coverage, reference requirements, and residual exposure rather than declaring a winner. Second, a control is credited only with the exposure it actually addresses. Attestation reports firmware and configured components but does not observe an unmonitored added circuit, which is precisely why the counterfeit switches of Section~\ref{sec:case1} could defeat an authentication check implemented in software. Third, E4 evidence in this section is confined to standardized test, certification, or sanitization methods developed for counterfeit parts, workmanship, cryptographic modules, or media sanitization rather than for deliberate board modification.

\begin{table*}[!tb] \centering \caption{Exposure Class to Control Mapping With Responsible Actor, Objective Evidence, Evidence Grade, and Residual Exposure} 
\label{tab:controlmap} \scriptsize \setlength{\tabcolsep}{2.8pt} 
\renewcommand{\arraystretch}{1.15} \begin{tabularx}{\textwidth}{@{}L{1.85cm}L{1.15cm}L{0.9cm}L{3.5cm}L{0.75cm}YL{1.6cm}@{}} 
\toprule Exposure & Controls & Actor & Objective evidence produced & Grade & Residual exposure after the control & Sources \\ 
\midrule X1 Design data & C1, C6 & R1, R4 & Signed and hashed design releases, access and release logs, subcontractor flow-down records & E1 & Downstream verification requires an integrity-protected design release, because otherwise the verification reference can itself be altered & \cite{IPC_1791E,TorresArias2019InToto} \\ 
X2 Toolchain and libraries & C1, C6 & R2, R1 & Tool and library version manifests, build provenance attestations, reproducible-build comparisons & E0 & The transformation from approved design release to fabrication data is not reproducibly bound to the resulting artifact & \cite{Thompson1984Trust,Lamb2022Reproducible,OpenSSF2023SLSA} \\ 
X3 Architecture & C1, C2, C3 & R1 & Architecture and threat-model reviews, requirement-to-design traces, accepted-risk register & E2 & Review evidence is qualitative, and no method rates the residual attack potential of a board architecture & \cite{Harrison2025SoK,Maene2018Trusted,Ray2018SoCAssurance} \\ 
X4 Materials & C6, C7 & R3, R5 & Material certificates with lot traceability, qualification and coupon test results & E0 & No published method distinguishes intentional substitution from a process escape after the fact & \cite{IPC_6012F,IPC_1782} \\ 
X5 Components & C6, C7 & R4, R3, R7 & Authorized-source records, AS6171A test reports, fingerprint enrollment and verification, aging signatures & E4 & Test methods are per-part and sampled, so a board is not certified by the parts that were sampled & \cite{SAE_AS6171A,Guin2014ProcIEEE,Zhang2014Recycled} \\ 
X6 Provisioning & C2, C3 & R6, R5 & Per-unit lock-state readback, key-injection and programming logs, image hashes & E1 & Device evidence does not establish the integrity of the station that provisioned its identities, secrets, and lifecycle state & \cite{Arm2022ADAC,OpenTitan2026Lifecycle,Obermaier2017Shedding} \\ 
X7 Process & C6, C7 & R5, R7 & Reflow profiles, floor-life and dry-pack logs, handling records, void measurements, acoustic scans & E2 & Process records remain vulnerable to falsification by the party that produces them unless independently integrity-protected & \cite{JEDEC_JSTD033D,IPC_JSTD001H,Shook1992SAM} \\ 
X8 Structure & C4, C7, C6 & R5, R7, R8 & Inspection images and tomography compared with design data, impedance signatures, tamper-sensor logs & E3 & Verification depends on a trustworthy reference, while geometric and electrical coverage fall on multilayer and high-density assemblies (Section~\ref{sec:hdi}) & \cite{Cheng2023DELVer,Mosavirik2022ScatterVerif,Kabin2024Stealth} \\ 
X9 Custody & C6, C4 & R7, R4 & Chain-of-custody and serialization records, tamper-evident packaging checks, receiving inspection reports & E1 & Evidence is typically local to adjacent parties, so an event recorded at tier~$n$ is not transitively bound to the object received at tier~0 (Section~\ref{sec:ntier}) & \cite{SAE_AS6081A,SASC2012Counterfeit} \\ 
X10 Interfaces and update & C2, C3, C8 & R1, R6, R8 & Debug-unlock audit records, boot measurement logs, update and recovery records & E2 & Recovery capability may be required or implemented without producing per-unit evidence that it remains available & \cite{Regenscheid2018SP800193,IEC62443_4_2,Birkholz2023RFC9334} \\ 
X11 Observability & C1, C5, C4 & R1, R8 & Leakage-assessment results, attack-potential ratings, imaging trials, enclosure penetration tests & E2 & No published rating states how much attack potential board-level obfuscation or potting adds against current tomography & \cite{Guo2017Obfuscation,Himuro2024SCA,Schaffer2020SP800140} \\ 
X12 Records & C6, C3 & every actor & Integrity-protected records, signed measurements, verifiable credentials, ledger entries & E1 & Documentary integrity does not establish that a recorded claim was true unless the claim is anchored to the physical object or process & \cite{Xu2019Blockchain,W3C2025VCDM,Xia2023SBOM} \\ 
X13 Disposal & C9, C6 & R8, R9 & Sanitization certificates, destruction records, recycler audit reports & E4 & Sanitization can be evidenced, but preventing usable harvested parts from re-entering supply remains uncontrolled & \cite{Chandramouli2025SP80088,IPC_1791E,Balde2024Ewaste} \\ 
\bottomrule 
\end{tabularx} 
\tabnote{Evidence grades follow Table~\ref{tab:evidence} and describe the control class as the literature and available test methods leave it, not any particular implementation. The grade describes the class as a whole, and narrower claims can sit higher, for example cryptographic-module certification of physical protections (Section~\ref{sec:c4c5}). X5 and X13 reach E4 only through AS6171A test methods and SP~800-88 sanitization respectively, and the remainder of each class sits lower. Section~\ref{sec:standards} examines which standards clauses bind these controls to specific actors and evidence.} 
\end{table*} 

\subsection{Architecture and Secure Debug (C1, C2)}
\label{sec:c1c2} Architecture removes exposures before an adversary reaches the board and is the only control in the set that can retire an exposure rather than detect it. Hardware-based trusted computing architectures provide isolation and attestation~\cite{Maene2018Trusted}, and platform security for Systems-On-Chip combines architecture with validation~\cite{Ray2018SoCAssurance}. Layout is part of architecture for physical attacks since 1) grounding, return paths, filtering, and shielding govern emission and susceptibility~\cite{Ott2009}, 2) board design can shape the switching-current transfer function to reduce leakage~\cite{Himuro2024SCA}, and 3) differential signaling, via fencing, and optical interconnects reduce electromagnetic coupling, although adaptive attackers can circumvent some of these measures~\cite{Mohammed2024IEMI}. Because the PDN governs how switching currents and voltage disturbances propagate through a system, it also affects power-analysis leakage, electromagnetic observability, and the effectiveness of voltage-fault and glitch attacks~\cite{Himuro2024SCA}. The evidence grade is E2: these mechanisms are replicated, but architecture review produces qualitative evidence, and no method rates the residual attack potential of a board architecture as the JIL tables rate an attack path. 

Debug access cannot simply be removed because manufacturing test, failure analysis, and return-merchandise authorization require it. Defenses therefore authenticate or constrain debug access and bind it to a device lifecycle state, replacing an open test port with an access-controlled one. The Arm Authenticated Debug Access Control specification unlocks debug only after certificate-based challenge and response~\cite{Arm2022ADAC}, and the OpenTitan device lifecycle defines manufacturing-test, development, production, return-merchandise-authorization, and scrap states with controlled transitions~\cite{OpenTitan2026Lifecycle}. IEC~62443-4-2 requires control of physical diagnostic and test interfaces for embedded devices~\cite{IEC62443_4_2}. Because silicon-enforced locks have been defeated by optical and debug-interface techniques~\cite{Obermaier2017Shedding}, useful C2 evidence is a per-unit readback of the final lifecycle state rather than a process statement, and this distinction defines the E0-to-E1 boundary in Table~\ref{tab:evidence}. With 5 coded works, C2 is among the least studied categories despite governing the exposure that Section~\ref{sec:s4} identifies as the most propagating. 

\subsection{Lifecycle-Wide Attestation (C3)}\label{sec:attest} 

\begin{figure*}[!hb] 
\centering 
\includegraphics[ width=.7\textwidth, keepaspectratio ]{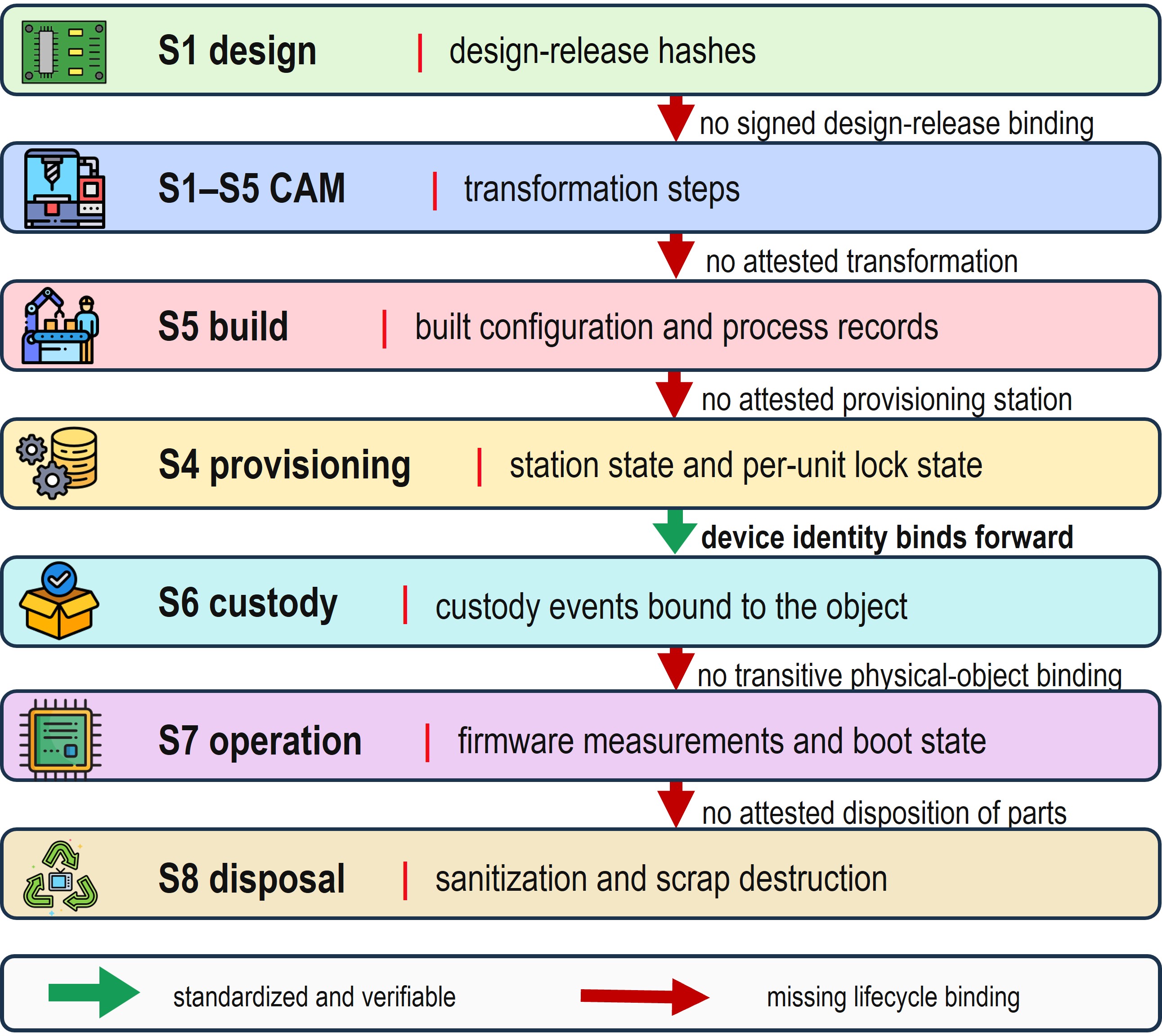}
\vspace{-0.5em}
\caption{Attestation across the PCBA lifecycle. Each box is an artifact whose integrity a later party may need to verify, and each arrow is the binding that would carry that evidence forward. The device-identity binding established at provisioning is standardized, while the other bindings shown are missing.}
\label{fig:attest} 
\vspace{-1.2em}
\end{figure*}

Attestation is the control family best suited to carrying verifiable evidence across organizational boundaries because it lets a later party verify a statement without relying solely on the party that issued it. Current mechanisms, however, cover only portions of the lifecycle. Measured boot, platform certificates, and remote attestation report firmware, configured components, and operational state at S7 using identities created at S4. They do not by themselves bind that runtime identity to the approved design release, the transformations that generated fabrication data, the build process, prior custody, or final disposition. Table~\ref{tab:attest} identifies these lifecycle links, and Fig.~\ref{fig:attest} shows where standardized bindings exist and where the chain remains incomplete. 

\subsubsection{What Exists} The building blocks at S4 and S7 are mature. Trusted platform modules are specified in ISO/IEC~11889~\cite{ISO11889}. The Device Identifier Composition Engine derives layered device identities from a unique device secret and measured code, binding identity to the software state~\cite{TCG2018DICE}. Caliptra specifies an open root-of-trust block for data-center systems on chip~\cite{CHIPS2026Caliptra}. The IETF Remote Attestation Procedures architecture defines the roles of attester, verifier, and relying party~\cite{Birkholz2023RFC9334}. The Security Protocol and Data Model authenticates devices and retrieves firmware measurements over a board-level interface~\cite{DMTF2024SPDM}, while NIST SP~800-193 defines protection, detection, and recovery objectives for platform firmware~\cite{Regenscheid2018SP800193}. 

Two mechanisms extend assurance before boot. TCG platform certificates bind delivered platform components to a manufacturer
statement~\cite{TCG2024PlatformCert}. NIST SP~1800-34 demonstrates how an acquirer can verify that devices match such a statement and remain unchanged in operation~\cite{Boyens2022SP180034}. Together, they offer the closest existing analogue to manufacturing attestation and support earlier lifecycle evidence.

\subsubsection{Missing Lifecycle Bindings} 

Four bindings remain technically incomplete, each corresponding to exposure classes in Table~\ref{tab:exposures}. 

\textit{Design-release binding (S1, X1).} Downstream verification needs a verifiable statement binding a release identifier to the schematic, netlist, layout, BOM, and firmware image that constitute the approved design. Without that binding, physical verification can still be performed, but the integrity of the reference against which it is performed remains a separate assumption. Section~\ref{sec:reference} develops that trusted-reference problem in detail. 

\textit{Transformation binding (S1 to S5, X2).} The approved design and the photoplotter data executed by the fabricator are different artifacts connected by CAM transformations. Software supply-chain mechanisms provide a useful analogue: in-toto binds each process step to the party that performed it and to its input and output artifacts~\cite{TorresArias2019InToto}, while SLSA grades build-provenance assurance~\cite{OpenSSF2023SLSA}. A board-level equivalent would bind panelization, netlist extraction, and photoplotter generation to the approved release and to the fabrication data actually executed. 

\textit{Provisioning-station binding (S4, X6).} Device attestation establishes properties of the device, but those properties depend on the station that injected keys and identities and set the final lifecycle state. A compromised provisioning station can therefore produce devices whose subsequent attestations verify correctly while secrets or identities were compromised at creation. Evidence about the device must consequently be distinguishable from evidence about the provisioning process that established its trust state. 

\textit{Custody binding (S6, S8, X9, X13).} Custody records describe transfers, but a useful lifecycle claim must also establish that each event refers to the physical object ultimately received or disposed of. The difficulty grows with the number of organizations involved and therefore connects directly to the multi-tier provenance problem developed in Section~\ref{sec:ntier}. The clause-level question of which of these bindings is required by existing standards is deferred to Section~\ref{sec:standards}. 

\subsubsection{Why Chaining Is the Hard Part} 

Individually attesting each stage is insufficient because a lifecycle claim concerns an object that no single actor holds throughout. Evidence must remain linked as the assured artifact changes form from design release to fabrication data, bare board, assembled board, and provisioned device. Cryptographic continuity alone cannot preserve that identity across every physical transformation, so when the artifact changes form, the successor must be explicitly bound to the evidence for its predecessor. Section~\ref{sec:ntier} develops the corresponding physical re-anchoring problem and the limitations of existing fingerprinting and provenance mechanisms. Lifecycle attestation therefore requires a verifiable relationship across each transformation rather than a collection of independently valid stage-level statements. 

\begin{table*}[!tb] 
\centering 
\caption{Attestation Across the Lifecycle: What Is Attested Today, by Whom, and What Is Missing} 
\label{tab:attest} 
\footnotesize 
\setlength{\tabcolsep}{3.2pt} 
\renewcommand{\arraystretch}{1.12} 
\begin{tabularx}{\textwidth}{@{}L{1.15cm}L{1.3cm}L{2.75cm}L{2.05cm}L{1.75cm}YL{2.0cm}@{}} 
\toprule Stage & Exposure & Artifact that would be attested & Attester and verifier & Status & Missing binding and consequence & Nearest existing mechanism \\ 
\midrule S1 & X1 & Design release: hashes of schematic, netlist, layout, BOM, firmware image, bound to a release identifier & R1 attests, R5 and R8 verify & Absent & Downstream verification otherwise depends on a reference whose integrity is not independently bound to the approved release & IPC-1791E data controls~\cite{IPC_1791E} \\ 
S1--S5 & X2 & Transformation steps from design release to photoplotter data, including panelization and netlist extraction & R2 and R5 attest, R1 verifies & Absent & A defective or subverted transformation can produce fabrication data that differs from approved intent & in-toto, SLSA~\cite{TorresArias2019InToto,OpenSSF2023SLSA} \\ 
S5 & X8, X7 & Built configuration and the process records that produced it: placement, reflow profile, rework authorizations & R5 attests, R4 and R8 verify & Partial & Platform statements can describe delivered components, but process evidence remains separate from the physical configuration & TCG platform certificate~\cite{TCG2024PlatformCert} \\ 
S4 & X6 & Provisioning station identity and state, key-injection log, final lifecycle and lock state per unit & R6 attests, R8 verifies & Absent & Device attestation does not establish that the station that created its identity and secrets was trustworthy & Device lifecycle states~\cite{OpenTitan2026Lifecycle} \\ 
S6 & X9 & Custody events with the identity of the physical object they refer to & R7 attests, R4 and R8 verify & Partial & Custody evidence is not transitively bound from upstream events to the object ultimately received (Section~\ref{sec:ntier}) & EPCIS events, verifiable credentials~\cite{GS1_EPCIS20,W3C2025VCDM} \\ 
S7 & X10, X3 & Firmware measurements, configured components, boot state, and recovery capability & Device attests, R8 and relying parties verify & Standardized & Firmware and configured-component measurements do not observe unmonitored hardware additions & RATS, SPDM, SP~800-193~\cite{Birkholz2023RFC9334,DMTF2024SPDM,Regenscheid2018SP800193} \\ 
S8 & X13 & Sanitization performed and destruction of parts removed from service & R9 attests, R8 and regulators verify & Partial & Sanitization can be evidenced, but evidence that reusable parts remained within controlled disposition is incomplete & SP~800-88, scrap destruction~\cite{Chandramouli2025SP80088,IPC_1791E} \\ 
\bottomrule 
\end{tabularx} 
\tabnote{\emph{Standardized} means that a published specification defines the statement, its verification, and the roles involved. \emph{Partial} means that a mechanism exists for part of the artifact or without a verifiable binding to the physical object. \emph{Absent} means that the lifecycle binding is not presently established by the mechanisms examined here. Section~\ref{sec:standards} separately evaluates standards obligations.} 
\end{table*} 

\subsection{Anti-Tamper and Reverse-Engineering Resistance (C4, C5)}
\label{sec:c4c5}

Weingart surveyed attacks on and defenses for physical security devices~\cite{Weingart2000Physical}, and Anderson and Kuhn showed that devices marketed as tamper resistant were defeated with modest resources~\cite{Anderson1996Tamper}, which remains the reason this category is graded on demonstrated attack potential rather than on construction. Obermaier and Immler traced the evolution of tamper-respondent enclosures from battery-backed monitoring to inherent security based on physical unclonable properties of the envelope itself~\cite{Obermaier2018Enclosures}. Board-level sensing provides a lower-cost alternative for equipment that cannot justify a full envelope, as evidenced by three quantitative demonstrations. Anti-Tamper Radio detected 0.1-mm needles inserted 16~mm under ideal conditions and 1-mm needles inserted 40~mm in a running server over 10 days by monitoring radio propagation inside a metal enclosure~\cite{Staat2022ATR}. ImpedanceVerif detected package and board tampering, including the proximity of a contactless electromagnetic probe, using on-board power-delivery impedance measurements~\cite{Mosavirik2023ImpedanceVerif}. One-class classification of capacitance data reached 99.67\% detection accuracy on boards using Trojan-free training data~\cite{Haga2025SVM}. IEC~62443-4-2 requires physical tamper resistance and detection with notification for embedded devices~\cite{IEC62443_4_2}, and ISO/IEC~19790 with the derived test requirements of SP~800-140 makes the hardness of enclosures, coatings, and potting over temperature a tested assertion~\cite{ISO19790,Schaffer2020SP800140}. These mechanisms provide an E4 path for specific physical-protection claims through cryptographic-module certification, while Section~\ref{sec:standards} distinguishes that path from PCBA-specific assurance requirements. 

Reverse-engineering resistance raises the elapsed time, expertise, and equipment an adversary needs. Quadir et al. surveyed techniques at chip, board, and system level~\cite{Quadir2016Survey}. For boards, Guo et al. inserted a key-controlled permutation network, implemented in a programmable device, that hides the connections between chips so that a board without the correct key does not operate. Their analysis on five industrial reference designs found brute-force attacks impractical, and boards containing a programmable component with 64 or more pins were well protected~\cite{Guo2017Obfuscation}. Embedding components in the substrate removes them from optical view and complicates probing, at the cost of complicating legitimate inspection as well~\cite{Bauer2013Embedded}. VE-FIDES combines system fingerprints with methods that impede reverse engineering~\cite{Lippmann2023VEFIDES}. The remaining gap is measurement rather than mechanism: no work in the corpus states how much attack potential board-level obfuscation, embedding, or potting adds against current tomography, and CWE records the equivalent missing protection for integrated-circuit imaging~\cite{MITRE2026CWE}. Applying the JIL factor tables~\cite{JIL2023AttackPotential} to board-level measures would turn an E2 control into a quantitatively ratable one. 

\subsection{Provenance That Scales Beyond the Immediate Supplier (C6)}\label{sec:ntier} Provenance establishes that a part, board, or record came from an authorized source and was not altered in custody. The mechanisms in Table~\ref{tab:provenance} establish different parts of that claim, but most operate between adjacent parties, within one organization's reach, or between an enrollment point and a later verifier. The unresolved technical problem is making evidence verifiable across an arbitrary number of supplier tiers while retaining a binding to the physical object. 

\subsubsection{Three Scaling Obstacles} 

Field evidence shows why adjacent-party provenance is insufficient. The Senate investigation found parts that changed hands five times before a subcontractor bought them, with neither the prime contractor nor the Department of Defense able to establish their origin, and more than 70\% of traced suspect parts sourced to a single country through such chains~\cite{SASC2012Counterfeit}. Existing procurement and traceability practices create obligations and records at individual hops, while Section~\ref{sec:standards} analyzes those obligations. The technical evidence problem has three parts. 

\textit{Visibility decays with tier depth.} A tier-1 supplier with ten sub-suppliers, each with ten of their own, reaches one thousand parties at tier~3. Consequently, evidence based on bilateral supplier relationships becomes progressively harder for a tier-0 acquirer to inspect directly. The five-hop chain documented in the Senate investigation is the field instance of this structural problem. 

\textit{Records are not necessarily bound to objects.} IPC-1782B defines levels of material and process traceability~\cite{IPC_1782}, the CISA hardware bill of materials framework defines use cases, formats, and attributes for hardware components~\cite{CISA2023HBOM}, and the software analogue defines minimum SBOM elements~\cite{NTIA2021SBOM}. These mechanisms describe composition and history, but documentary correctness and physical authenticity are different claims. Empirical studies of bill-of-materials practice report persistent problems in tooling, data quality, and adoption even for software artifacts~\cite{Xia2023SBOM}. At hardware level, a record naming a part number does not by itself distinguish an authentic part from a remarked one carrying the same identifier. 

\textit{Physical anchors do not compose across transformations.} Physical fingerprinting can provide strong object-level discrimination. Trace-impedance signatures reached an inter-board Hamming distance of at least 47.94\%~\cite{Zhang2015CounterfeitPCB}. Test-port-derived 128-bit signatures showed 48.34\% inter-board and 1.22\% intra-board distance over 30 boards~\cite{Hennessy2016JTAG}. Board identifiers have been derived from capacitors embedded in inner layers~\cite{Wei2015BoardPUF}. Silicon physical unclonable functions provide component identities that system fingerprints can aggregate~\cite{Herder2014PUF,Lippmann2023VEFIDES}. Power-delivery characterization extends the same idea. ScatterVerif distinguishes genuine, tampered, and counterfeit boards from the reflection response of the power-delivery network and reuses the measurement for fingerprinting~\cite{Mosavirik2022ScatterVerif}. Simulated signatures derived from design files can replace a physical golden sample~\cite{Safa2024Circus}. Explainable classification of impedance signatures reached 96.7\% accuracy while identifying the tampered component~\cite{Safa2025Waldo}. And ring-oscillator attestation through the test port achieved more than 99.7\% detection with temperature compensation~\cite{Guo2017MPA}. 

These methods nevertheless bind an object at enrollment to the same object at verification. A component fingerprint does not survive the transformation of many components into an assembly, and a board fingerprint does not identify which supplier records describe its inputs. The missing capability is therefore not another fingerprint alone, but a way to carry verified evidence across each transformation and re-anchor it to the resulting object. 

\subsubsection{Properties of a Scalable Scheme} 

Three properties follow directly from the three obstacles. 

\emph{Transitive, verifiable claims rather than only bilateral records.} A tier-$n$ supplier should be able to issue a statement that a tier-0 acquirer can verify without maintaining a direct trust relationship or contract with every intermediate supplier. Verifiable credentials provide an issuer-subject-proof model for such claims~\cite{W3C2025VCDM}, while in-toto provides the process-step analogue by binding actors to input and output artifacts~\cite{TorresArias2019InToto}. 

\emph{A shared event vocabulary with persistent object identity.} Custody events must be expressible in a form that different organizations can emit and consume while referring to the same identified object. GS1 EPCIS records what happened, when, where, and why for an identified object and is deployed across multi-party supply chains~\cite{GS1_EPCIS20}. It therefore supplies an existing data model for the custody-event portion of the problem, although it does not itself establish physical authenticity. 

\emph{Re-anchoring at transformations.} Since a physical fingerprint generally does not survive assembly or other transformations, the resulting object must be re-enrolled and cryptographically associated with the verified evidence for its inputs. Ledger-based schemes can preserve ownership transfers~\cite{Xu2019Blockchain}, authenticable tags such as the SHIELD dielet can provide component identifiers~\cite{Chorosinski2017SHIELD}, and on-chip structures can record usage relevant to detecting recycled parts~\cite{Zhang2014Recycled}. None alone proves the recorded event was physically true, so the value of the record therefore depends on the measurement or physical anchor used when the transformation occurs. 

No published system in the surveyed literature combines transitive claims, interoperable custody events, and physical re-anchoring across transformations. Their combination defines the technical target for multi-tier PCBA provenance, while Section~\ref{sec:standards} separately examines which existing requirements would govern its participants. 

\begin{table*}[!tb] 
\centering 
\caption{Provenance Technologies, What They Bind, and How Far They Scale Past the Immediate Supplier} 
\label{tab:provenance} 
\footnotesize 
\setlength{\tabcolsep}{3pt} 
\renewcommand{\arraystretch}{1.12} 
\begin{tabularx}{\textwidth}{@{}L{2.5cm}L{1.85cm}L{1.15cm}L{1.15cm}L{1.8cm}YL{2.1cm}@{}} 
\toprule Technology & Binds identity to & Enrolled at & Verified at & Tier reach & Principal limitation & Sources \\ 
\midrule Authorized sourcing and certificates of conformance & Supplier and lot & S3 & S3, S6 & Tier~1 only & Documentary evidence is not inherently bound to the received physical object & \cite{SAE_AS5553E,SAE_AS6081A,DFARS2023_7008} \\ 
Traceability records and product data models & Lot, board, and process step & S2--S5 & S5--S8 & Within one organization & Trust depends on the recording organization and the integrity of its records & \cite{IPC_1782,IPC_2581C} \\ 
Hardware and software bills of materials & Declared product composition & S1, S5 & S6--S8 & Declared to any depth & Declares composition without physically verifying it, so a remarked part can satisfy the identifier & \cite{CISA2023HBOM,NTIA2021SBOM,Xia2023SBOM} \\ 
Silicon and board physical unclonable functions & Individual chip or board & S4, S5 & S6, S7 & Enroller to verifier & Enrollment must be trusted and identity does not survive transformation from part to assembly & \cite{Herder2014PUF,Wei2015BoardPUF,Lippmann2023VEFIDES} \\ 
Electrical fingerprints: trace impedance, test-port delay, scattering parameters & Individual board & S5 & S6, S7 & Enroller to verifier & Requires a trustworthy reference and can be sensitive to temperature and fixtures & \cite{Zhang2015CounterfeitPCB,Hennessy2016JTAG,Mosavirik2022ScatterVerif,Safa2024Circus} \\ 
Recycled-part sensors and usage signatures & Usage history of a chip & S1 by design & S3, S6 & Any holder with a reader & Must be designed into the part or interpreted against a reference population & \cite{Zhang2014Recycled,Guo2017MPA} \\ 
Tags and authenticable dielets & Component or system & S3, S5 & Any stage with a reader & Any holder with a reader & Tag transplantation and protocol-state desynchronization remain possible & \cite{Chorosinski2017SHIELD} \\ 
Ledgers of ownership and custody & Ownership and custody events & Each transfer & Any stage & All participating parties & Preserves recorded events but does not independently establish their physical truth & \cite{Xu2019Blockchain} \\ 
Verifiable credentials and standardized custody events & Issuer statements about an identified object & Any stage & Any stage & Any tier, without a contract & Provides transitive statements but still requires a physical anchor to the referred object & \cite{W3C2025VCDM,GS1_EPCIS20} \\ 
Platform certificates and attestation & Firmware and configured components & S4, S5 & S7 & Manufacturer to relying party & Does not observe unmonitored hardware additions & \cite{TCG2024PlatformCert,Boyens2022SP180034,Birkholz2023RFC9334} \\ 
\bottomrule \end{tabularx} 
\tabnote{\emph{Tier reach} states how far from the verifying party a claim can be checked. Most mechanisms provide bilateral, organizational, or enrollment-to-verification assurance. Verifiable credentials and standardized custody events can carry claims across arbitrary tiers, but still require a trustworthy binding to the physical object.} 
\end{table*} 

\subsection{Runtime Monitoring, Field Service, and End of Life (C8, C9)}\label{sec:c8c9} 

Runtime controls detect compromise after deployment and restore service. Authenticated updates with integrity verification and recovery to a known-good image address firmware bricking and corruption~\cite{Regenscheid2018SP800193}, and IEC~62443-4-2 requires update authenticity and integrity for embedded devices~\cite{IEC62443_4_2}. Sensor plausibility checks and redundancy mitigate out-of-band signal injection~\cite{Yan2020SoK}, and test platforms that combine Trojan detection with fuzzing support validation of such monitoring~\cite{Krishnamurthy2023Testbed}. Maintenance is itself an exposure, and SP~800-53 Rev.~5 supplies organizational controls for configuration management, component service and repair, controlled maintenance, tools, and personnel~\cite{NIST80053r5}. With 4 coded works, runtime monitoring is the least developed control category applied to deployed equipment despite S7 being the second most studied lifecycle stage. The literature therefore studies attacks on fielded boards substantially more often than mechanisms for detecting those attacks during operation. 

End-of-life controls address two different objectives: preventing recovery of residual information and preventing boards or components from re-entering supply in reusable form. NIST SP~800-88 defines sanitization methods including clear, purge, and destroy~\cite{Chandramouli2025SP80088}, while SP~800-53 addresses media sanitization and component disposal~\cite{NIST80053r5}. Because flash erasure can leave recoverable charge~\cite{Skorobogatov2005Remanence}, built-in sanitization commands have been unreliable on some drives~\cite{Wei2011SSD}, and disposal without verification has exposed recoverable data~\cite{Garfinkel2003Remembrance}, sanitization evidence must establish that the operation succeeded. Cryptographic erase through destruction of a device key and lifecycle scrap states that permanently disable a device~\cite{OpenTitan2026Lifecycle} reduce dependence on physical erasure. 

The corresponding material-control problem is less mature. IPC-1791E addresses destruction of scrap, including design data, layers, panels, and assemblies~\cite{IPC_1791E}, but recycled and remarked parts remain a major source of counterfeit components~\cite{Guin2014ProcIEEE}. The 22.3\% documented collection rate for electronic waste further shows how much material leaves formally tracked channels~\cite{Balde2024Ewaste}. Thus, information sanitization has standardized, auditable verification paths, whereas assuring that reusable hardware does not re-enter uncontrolled supply remains a separate residual exposure.

\section{Inspection, Verification, and Evidence Mechanisms}\label{sec:inspection}
Inspection and test (C7) is the largest control category in the corpus, with 43 of the 107 coded works, and it is the one most often assumed to be the answer to board-level modification. This section compares the available mechanisms by what they can verify rather than by headline accuracy, then examines the constraint that governs all of them in current products and how much of a modern assembly any of them actually reaches.

\subsection{Comparison of Mechanisms}\label{sec:methods}
Table~\ref{tab:inspection} compares twelve inspection and sensing mechanisms by the exposure class each verifies, the stages at which it is usable, resolution, throughput, relative cost, the reference it requires, and its characteristic false-positive and false-negative behavior. The reference column deserves emphasis because it is the column most often omitted when inspection is proposed as a control. A method that needs a golden board needs an authentic one, and a method that compares against design data inherits every exposure in class X1.

\begin{table*}[!tb]
\centering
\caption{Comparison of Inspection and Sensing Mechanisms by What They Verify, Their Coverage, and the Reference They Require}
\label{tab:inspection}
\scriptsize
\setlength{\tabcolsep}{2.6pt}
\renewcommand{\arraystretch}{1.15}
\begin{tabularx}{\textwidth}{@{}L{2.0cm}L{1.0cm}L{2.05cm}L{1.8cm}L{1.5cm}L{0.55cm}L{1.5cm}YL{1.55cm}@{}}
\toprule
Mechanism & Verifies & Reveals & Resolution & Throughput & Cost & Reference needed & Characteristic limitation & Standard \\
\midrule
External visual and marking inspection & X5 & Remarking, blacktopping, lead damage, marking inconsistency & Micrometers under a stereo microscope & At-line, minutes per sample & \$ & Authentic marking exemplar & Finds cosmetic evidence only, allowing a well-executed remark to pass & AS6171/2 \\
Automated optical inspection & X8, X7 & Missing, misplaced, or wrong parts, polarity, fillets, surface rework & Tens of micrometers per pixel & Inline, seconds per board & \$--\$\$ & Design data or golden board & Limited to outer surfaces and blind to features under packages, shields, and coating & IPC-A-610J \\
X-ray fluorescence & X5 & Elemental composition of leads, finishes, and solder & Spot of tens of micrometers to millimeters & At-line, minutes per sample & \$\$ & Qualified material specification & Confirms composition, not function or origin & AS6171/3 \\
Automated X-ray inspection (2D and 2.5D) & X8, X7 & Hidden joints, voids, bridging, parts under packages & Micrometers to tens of micrometers & Inline or at-line, tens of seconds per board & \$\$ & Design data or golden board & Projects the whole stack-up into one image, so inner-layer features superimpose & IPC-A-610J, AS6171/5 \\
X-ray computed tomography & X8, X11 & Inner layers, microvias, buried structures, embedded parts, implants & Sub-micrometer to micrometers~\cite{True2022AngledCT} & Laboratory, minutes to hours per board & \$\$\$ & Design data or golden board & Resolution trades against field of view, so only a sub-volume is ever examined at full resolution & AS6171/5 \\
Terahertz imaging~\cite{Ahi2018THz} & X5, X7 & Package layers, blacktop coating, delamination, material differences & Sub-millimeter & Laboratory, minutes per part & \$\$\$ & Authentic part exemplar & Sub-millimeter resolution is far coarser than board feature sizes & -- \\
Scanning acoustic microscopy & X7 & Delamination, voids, cracks, moisture damage & Tens of micrometers, set by transducer frequency & At-line, minutes per tray & \$\$ & Qualified part population & Requires a coupling medium and works per part, not per assembly & AS6171/6 \\
Lock-in thermography & X8, X7 & Thermally active defects, shorts, leakage paths, powered implants & Micrometers with microscope optics, depth from phase & Laboratory, minutes per region & \$\$--\$\$\$ & Expected thermal behavior & Sees only what dissipates power while stimulated & -- \\
Electromagnetic near-field scanning & X8, X11 & Unexpected emission sources and switching activity & Sub-millimeter to millimeters, set by probe & Laboratory, minutes to hours per board & \$\$ & Golden board or design-derived model~\cite{He2017EMTrojan} & Sensitive to environment and to operating state & -- \\
Power-delivery impedance and scattering parameters & X8, X5 & Added or removed parts, rework, aged devices, probe proximity & Board-level signature over a frequency band & At-line, seconds to minutes per board & \$\$ & Golden board or simulated reference~\cite{Safa2024Circus} & Provides an aggregate signature with limited localization that is also temperature dependent & -- \\
Boundary scan and electrical structural test & X8 & Opens, shorts, wrong parts, unexpected connectivity & Net level & Inline, seconds per board & \$ & Netlist & Covers only nets reachable through scan-capable devices & IEEE~1149.1 \\
On-board and enclosure sensing & X8, X9 & Probe insertion, board modification, enclosure opening during service & Monitored nets, or 0.1-mm needle insertion~\cite{Staat2022ATR} & Continuous in operation & \$--\$\$ & Enrollment of the unmodified unit & Covers monitored nets or the enclosed volume only, and must be designed in & EDR~3.11 \\
\bottomrule
\end{tabularx}
\tabnote{Resolution and throughput are indicative ranges for current practice and depend on sample size, configuration, and required confidence. Throughput classes are inline (every board, seconds), at-line (sampled, minutes), laboratory (forensic, minutes to hours), and continuous (in operation). Cost classes are \$ where the method reuses test or on-board infrastructure, \$\$ for dedicated instruments, and \$\$\$ for laboratory systems needing a specialist operator. The \emph{Verifies} column gives the exposure classes of Table~\ref{tab:exposures}.}
\end{table*}

\subsection{Inspection Coverage on Multilayer and High-Density Assemblies}\label{sec:hdi}
Every reported detection result in Section~\ref{sec:performance} was obtained on the features the method examined. What that leaves unstated is the fraction of the assembly those features represent, and on contemporary boards that fraction is small and shrinking. This is, in our reading of the corpus, the single largest unquantified assumption in the PCBA inspection literature.

\subsubsection{What Changed in the Boards}
IPC-2226A defines high-density interconnect construction with microvias, and the build types it enumerates range from a single microvia layer on a conventional core to any-layer constructions in which every dielectric is microvia-connected~\cite{IPC_2226A}. Three changes follow for a verifier. Layer counts rise, so the number of conductors superimposed in any projection through the board rises with them. Feature sizes fall below the resolution at which a whole board can be imaged in one field of view. And components are embedded within the substrate, which removes them from optical view entirely and was adopted partly for that reason~\cite{Bauer2013Embedded}. The same construction that improves density and signal integrity removes the assumptions on which inline inspection was built.

\subsubsection{Three Coverage Fractions}
We find it useful to separate three quantities that the literature reports as one. For a given assembly and a given method:

\emph{Geometric coverage} is the fraction of the structure that is imaged at a resolution sufficient to resolve the smallest feature an adversary would add. For optical inspection this is bounded by the outer surfaces and excludes everything under a package, shield, connector, or conformal coating. For projection radiography it includes the whole stack-up but superimposes it, so discrimination, not visibility, is the binding constraint. For tomography it is bounded by the trade between resolution and field of view. Sub-micron resolution is achieved on a sub-volume~\cite{True2022AngledCT}, and a large board is covered at that resolution only by scanning many sub-volumes and registering them, which is why work on correcting scan distortions reports gains measured over nine scans of one board~\cite{Fafard2023Rectification} and why automating via detection to 4.5 times faster on discrete images and 24.1 times faster on volumetric images is a coverage result and not only a speed result~\cite{Koblah2023Via,Botero2020Via}.

\emph{Electrical coverage} is the fraction of nets whose connectivity is actually exercised. Boundary scan reaches nets that terminate on scan-capable devices~\cite{IEEE1149_1}, while analog nets, power distribution, single-ended nets between non-scan devices, and unpopulated test points are outside it. Signature methods such as test-port-derived identifiers~\cite{Hennessy2016JTAG} and ring-oscillator attestation~\cite{Guo2017MPA} cover the paths they are built on, by construction.

\emph{Reference coverage} is the fraction of examined features for which a trustworthy expected value exists. This is usually the smallest of the three and is the subject of Section~\ref{sec:reference}.

A method's effective coverage against a structural modification is the intersection of the three, not any one of them. Table~\ref{tab:hdicoverage} states how each fraction behaves as a board moves from a two-layer assembly to an any-layer high-density assembly with embedded components, and Fig.~\ref{fig:provenance_exposure} shows the same argument on a cross-section.

\subsubsection{What the Evidence Shows}
The empirical result that bears most directly on this is Kabin et al., who hid dies inside parts of a board and under a ball-grid-array package and found that thoroughly executed manipulations remained extremely hard to detect by optical and X-ray inspection~\cite{Kabin2024Stealth}. That is a coverage finding rather than an algorithm finding: the modification was placed where the method does not look. Consistent with it, fusing optical and X-ray evidence raised chip-level sensitivity from 89.4\% optical and 85.8\% X-ray alone to 94\% fused~\cite{Starodubov2022FOXi}, which is what one expects when two methods have complementary blind regions rather than a shared detector weakness. Layout verification against design data has been demonstrated on unseen multilayer boards~\cite{Cheng2023DELVer}, and component recognition for automated bill-of-materials extraction still struggles with dense boards, small parts, and marking recognition~\cite{Mallaiyan2021Challenging}, which limits how far optical evidence alone can support a claim that a board contains exactly its approved parts. Foundation models that performed well on public inspection benchmarks failed on real industrial data~\cite{Baeuerle2025Foundation}, and model-generated board test procedures were accurate for simple designs but lost accuracy sharply as design complexity grew~\cite{Lidback2025PCBTest}. Together, these results indicate that performance measured on simple or curated boards does not transfer to the boards that matter in practice.

\subsubsection{The Practical Consequence}
No acceptance standard requires an inspection report to state its coverage. IPC-A-610J and J-STD-001J define what a conforming joint and assembly look like~\cite{IPC_A610J,IPC_JSTD001H}, IPC-6012F defines bare-board performance~\cite{IPC_6012F}, and AS6171A defines test methods for parts~\cite{SAE_AS6171A}, but none asks what fraction of the assembly the report covers or what an adversary could place in the remainder. Consequently a board can be fully conforming, fully inspected, and carry an implant in a region no method examined. Requiring a declared coverage fraction, method by method and exposure class by exposure class, is a low-cost change that would make inspection evidence composable with the rest of an assurance argument, and it is the recommendation of this section.

\begin{table*}[!tb]
\centering
\caption{How Inspection Coverage Degrades From Conventional to High-Density Assemblies}
\label{tab:hdicoverage}
\footnotesize
\setlength{\tabcolsep}{3.2pt}
\renewcommand{\arraystretch}{1.13}
\begin{tabularx}{\textwidth}{@{}L{2.25cm}L{3.15cm}L{3.15cm}YL{2.4cm}@{}}
\toprule
Method & Two to four layers, leaded and larger surface-mount parts & Eight to sixteen layers, fine-pitch BGA, shields & Any-layer HDI with stacked microvias and embedded components & Dominant coverage limit \\
\midrule
Automated optical inspection & Most joints and all component bodies are directly visible, providing high geometric coverage & Joints under BGAs and parts under shields and coating are not visible, limiting coverage to exposed surface & Embedded components are invisible in principle, not merely occluded & Line of sight \\
Automated X-ray (2D, 2.5D) & Few superimposed conductors, so joints and hidden parts discriminate well & Superposition of many copper layers reduces contrast for small added features & Microvia structures and embedded parts are within the projection but not separable from it & Superposition, not visibility \\
X-ray computed tomography & A whole small board can be scanned in one volume at useful resolution & Resolution sufficient for fine-pitch features requires scanning sub-volumes and registering them & Feature sizes demand the highest resolution exactly where the volume to cover is largest & Resolution against field of view \\
Boundary scan and structural test & Most nets terminate on scan-capable devices, providing high electrical coverage & Analog, power, and non-scan nets grow as a share of the design & High net count with many internal-layer-only nets further reduces the reachable share & Reachability of nets \\
Impedance and scattering signatures & A few components dominate the response, so a change is detectable & More components dilute the contribution of any one change to the aggregate signature & Dense stack-ups couple, and localization becomes the limiting problem rather than detection & Signal-to-change ratio \\
On-board and enclosure sensing & Monitored nets can cover a large share of critical routing & Monitoring must be designed in for each critical net, at area cost & Embedded and internal-layer routing is not reachable by an added sensor & Design-time coverage decision \\
\bottomrule
\end{tabularx}
\tabnote{The table states the direction and the mechanism of degradation, not measured coverage fractions, because no published study reports coverage as a fraction of the assembly. Establishing those fractions for a defined board class is the measurement this section argues is missing.}
\end{table*}

\subsection{The Reference Problem}\label{sec:reference}
Almost every mechanism in Table~\ref{tab:inspection} is comparative. It decides whether a board differs from an expectation. The expectation comes from one of two places, and both have an exposure class attached.

A \emph{golden board} must itself be authentic, which is the claim the inspection was supposed to establish. Enrollment therefore has to happen at a point in the lifecycle where authenticity is independently known, and Table~\ref{tab:provenance} shows that such a point exists only inside one organization's reach.

\emph{Design data} avoids the golden-board problem and inherits X1 instead. A modification introduced into the released files is reproduced on every board and is invisible to any comparison that uses those files as its reference. Simulated golden signatures derived from design files~\cite{Safa2024Circus}, capacitance references generated from simulated golden data~\cite{Kaji2023Golden}, and design-derived electromagnetic references~\cite{He2017EMTrojan} all solve the first problem and none solves the second.

The two problems close only together through an integrity-protected design release (Section~\ref{sec:attest}) combined with design-referenced physical verification. Section~\ref{sec:stdgaps} examines the corresponding standards coverage.

\subsection{Reported Detection Performance}\label{sec:performance}
Table~\ref{tab:detection} lists measured results from board-level detection and verification studies. They are reported by the original authors on their own boards and datasets, under different threat models.  Because they are not directly comparable, they are reproduced to show what has been demonstrated and under what conditions. Read against the evidence scale of Table~\ref{tab:evidence}, the pattern is consistent. Several methods reach E2 or E3 within a defined condition, and none reaches E4, because none has a published test method with acceptance criteria that an accredited party could execute on a delivered board.

Two further observations follow from the table. The high-accuracy results are concentrated on \emph{monitored} or \emph{enrolled} structures, where the verifier chose in advance what to watch. The results on \emph{arbitrary} modification, where the verifier did not, are the ones that degrade, which is the same coverage argument as Section~\ref{sec:hdi} seen from the detector side. And the image-based detectors in the corpus were developed for manufacturing defects rather than for deliberate modification: none reports an evaluation against changes designed to resemble acceptable variation, which is the threat model that matters for X8.

\begin{table*}[!tb]
\centering
\caption{Reported Performance of Board-Level Detection and Verification Methods}
\label{tab:detection}
\footnotesize
\setlength{\tabcolsep}{3.2pt}
\renewcommand{\arraystretch}{1.1}
\begin{tabularx}{\textwidth}{@{}L{2.75cm}L{3.0cm}L{2.25cm}L{1.25cm}YL{0.9cm}@{}}
\toprule
Work & Method & Target and sample & Exposure & Reported result & Grade \\
\midrule
MPA~\cite{Guo2017MPA} & Board-level ring oscillators through the test port, with temperature compensation & Tampering with critical traces on commercial SoCs and custom boards & X8 & Detection accuracy above 99.7\% on monitored traces & E2 \\
Hennessy et al.~\cite{Hennessy2016JTAG} & Test-port-derived 128-bit signature & 30 fabricated boards & X5, X8 & 48.34\% inter-board and 1.22\% intra-board Hamming distance & E2 \\
Zhang et al.~\cite{Zhang2015CounterfeitPCB} & Trace-impedance variation & Two commercial board sets and custom boards & X5 & Inter-board Hamming distance of at least 47.94\% & E2 \\
Haga et al.~\cite{Haga2025SVM} & Capacitance sensing with one-class classification & Actual boards, Trojan-free training data only & X8 & 99.67\% detection accuracy on monitored nets & E1 \\
There's Waldo~\cite{Safa2025Waldo} & Power-delivery impedance with a random forest and Shapley attribution & Replicated tamper events & X8 & 96.7\% classification accuracy with identification of the tampered component & E3 \\
ScatterVerif~\cite{Mosavirik2022ScatterVerif} & Scattering response of the power-delivery network & Genuine, tampered, and counterfeit boards & X5, X8 & Separation of genuine from tampered and counterfeit boards, and reuse of the same measurement for fingerprinting & E2 \\
Anti-Tamper Radio~\cite{Staat2022ATR} & Radio propagation inside a metal enclosure & 19-inch servers & X8, X9 & 0.1-mm needle at 16~mm under ideal conditions, and 1-mm needle at 40~mm over 10 days in an operating server & E2 \\
ImpedanceVerif~\cite{Mosavirik2023ImpedanceVerif} & On-board power-delivery impedance measurement & Package and board tampering & X8, X11 & Detected contactless probe proximity and slight package polishing & E1 \\
FOXi~\cite{Starodubov2022FOXi} & Fusion of optical and X-ray images & Component classification on board images & X5, X8 & Chip sensitivity 89.4\% optical, 85.8\% X-ray, 94\% fused & E3 \\
Parlecha et al.~\cite{Parlecha2025AOI} & Deep-learning optical inspection & Production boards & X7, X8 & 90.9\% mAP50, report within 15~s of scan completion & E3 \\
ECLAD-Net~\cite{Mallaiyan2021Challenging} & Component detection network & Board images & X5, X8 & 87.2\% precision, 98.9\% recall for component detection & E3 \\
Botero et al.~\cite{Botero2020Via} & Via detection in X-ray tomography & In-house and commercial boards & X11 & Intersection over union 0.886 for via localization & E3 \\
DELVer~\cite{Cheng2023DELVer} & Layout verification against design data & Unseen multilayer boards & X8 & Verification generalized to boards not used in training & E2 \\
PCBClip~\cite{Chen2026PCBClip} & Vision-language defect detection & Public defect data & X7 & 94.1\% AP50 using 10\% of the training data & E3 \\
UniPCB~\cite{Sun2026UniPCB} & Instruction-tuned multimodal inspection model & Curated board benchmark & X8 & More than twice the fine-grained defect-localization performance of the strongest competitor & E3 \\
Baeuerle et al.~\cite{Baeuerle2025Foundation} & Zero-shot foundation models & Real industrial inspection data & X7 & Failure on industrial data despite strong public-benchmark results & E3 \\
\bottomrule
\end{tabularx}
\tabnote{Results are reported by the original authors on their own data and are not directly comparable. Grades follow Table~\ref{tab:evidence} and describe the evidence available for the method as published, not the method's potential.}
\end{table*}

\subsection{Datasets as Evidence Infrastructure}\label{sec:datasets}
Comparable evidence requires shared data, and Table~\ref{tab:datasets} catalogs what is publicly available. The catalog is included here, rather than as a section of its own, because its significance in a lifecycle survey is what it prevents: four gaps in the available data directly explain four of the evidence grades in Table~\ref{tab:controlmap}.

First, \emph{no public dataset pairs design files, bills of materials, images, and tomography of the same boards}, so methods that compare physical evidence against design intent cannot be benchmarked across modalities, and the coverage fractions of Section~\ref{sec:hdi} cannot be measured. Second, \emph{no public dataset contains tomography volumes with ground truth} for deliberate modification. Third, apart from PCBench~\cite{Zhu2021PCBench} and a single physical testbed~\cite{Krishnamurthy2023Testbed}, \emph{no other board-level dataset labels deliberate modifications}. Instead, the defect datasets label workmanship escapes, which differ statistically from adversarial changes designed to resemble acceptable variation. Fourth, \emph{no public dataset covers provisioning records, custody records, or supplier documents}, which are among the heterogeneous artifacts behind the controls in Table~\ref{tab:controls} and among the inputs that the bounded evidence-integration mechanisms examined in OP6 and Section~\ref{sec:llm} would have to process.

\begin{table}[!htb]
\centering
\caption{Public Datasets and Benchmarks Relevant to Lifecycle Assurance}
\label{tab:datasets}
\scriptsize
\setlength{\tabcolsep}{2.8pt}
\renewcommand{\arraystretch}{1.12}
\begin{tabularx}{\columnwidth}{@{}L{1.95cm}L{0.65cm}L{1.7cm}YL{0.75cm}@{}}
\toprule
Dataset & Year & Size & Content and assurance use & Stage \\
\midrule
FPIC~\cite{Jessurun2023FPIC} & 2023 & 261 images, 93 boards, $>$71,000 instances & Component regions and classes, text, and designator-to-component links for BOM extraction and assembly verification & S5, S6 \\
FICS-PCB~\cite{Lu2020FICSPCB} & 2020 & 9,912 images, 31 boards, 77,347 components & Component boxes and classes under varied illumination, scale, and sensor & S5, S6 \\
PCB DSLR~\cite{Pramerdorfer2015DSLR} & 2015 & 748 images & Board segmentation and IC recognition on discarded boards & S8 \\
WPCB~\cite{Junior2022WPCB} & 2022 & Partially labeled waste boards & Self-training for component recovery from discarded boards & S8 \\
DeepPCB~\cite{Tang2019DeepPCB} & 2019 & 1,500 image pairs & Template-referenced bare-board defect locations representing workmanship defects rather than deliberate modification & S5 \\
Trust-Hub~\cite{Salmani2013TrustHub} & 2013 & Benchmark suites & Trojan-free and Trojan-inserted designs at component level & S1 \\
PCBench~\cite{Zhu2021PCBench} & 2021 & Two boards, 141 and 370 components & Board-level Trojan taxonomy and insertion toolflow with design files & S1, S5 \\
Trojan testbed~\cite{Krishnamurthy2023Testbed} & 2023 & One Trojan-free and one Trojan-inserted board & Physical controller boards with side-channel capture and Trojan ground truth & S5, S7 \\
UniPCB~\cite{Sun2026UniPCB} & 2026 & Three annotated scenarios & Vision-language inspection questions for multimodal evaluation & S5 \\
HWE-Bench~\cite{Qiu2026HWEBench} & 2026 & 300 tasks, 2,914 datasheets & Board-level schematic design tasks with electrical-rule and simulation checks & S1 \\
\bottomrule
\end{tabularx}
\tabnote{No entry in this catalog pairs design files, bills of materials, images, and tomography of the same boards, and none contains supplier, provisioning, or custody records.}
\end{table}

\section{Quantitative Literature Findings and Lifecycle Gaps} 
\label{sec:findings} 

This section reports what the coded corpus shows and separates three kinds of statement throughout. A \emph{corpus result} is a count. A \emph{synthesis} is an inference about the literature. An \emph{interpretation} is a claim about the world that requires evidence beyond publication counts. The validity limits of Section~\ref{sec:validity} apply to every number here. 

\begin{figure}[t]
    \centering

    \includegraphics[width=\columnwidth]{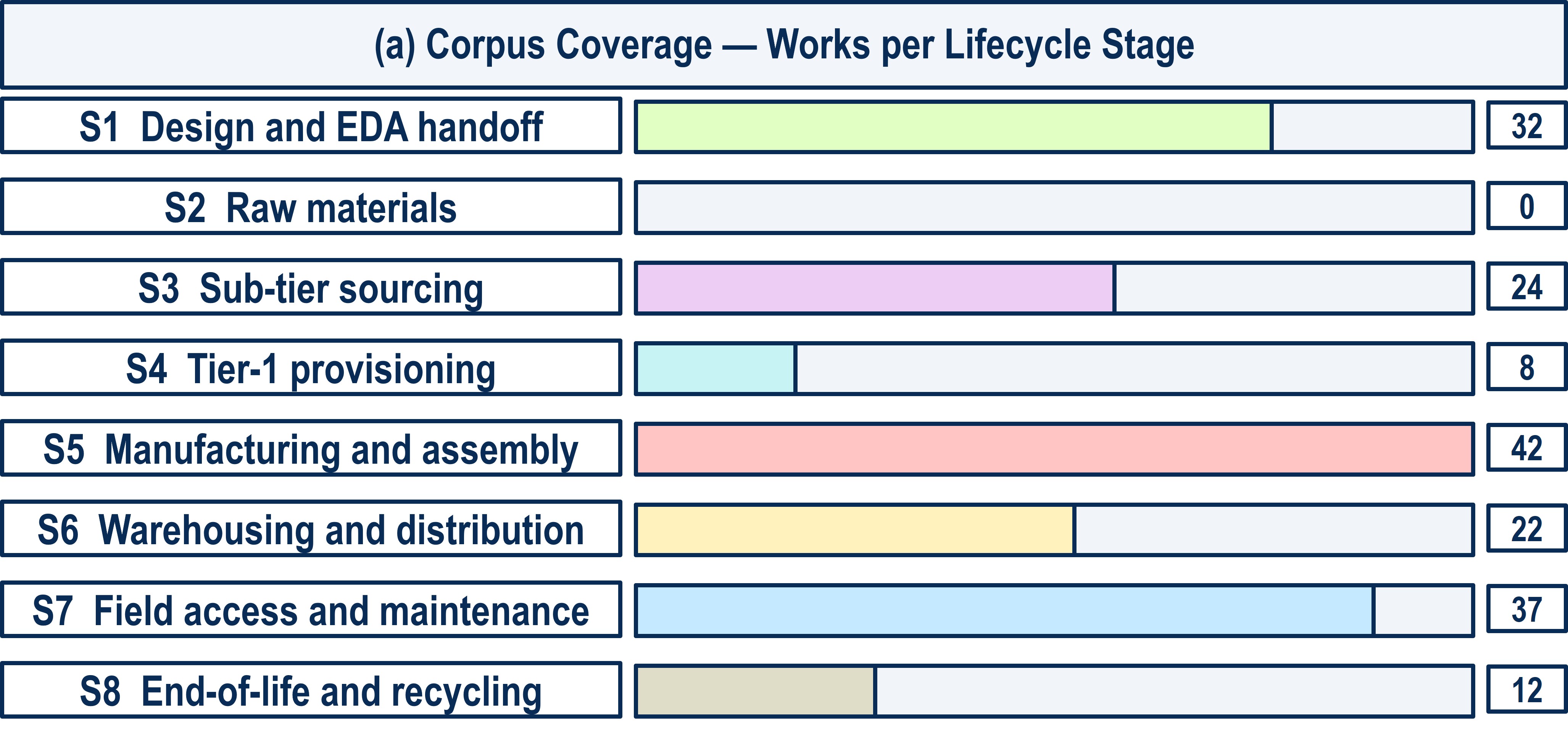}

    \vspace{0.1em}

    \includegraphics[width=\columnwidth]{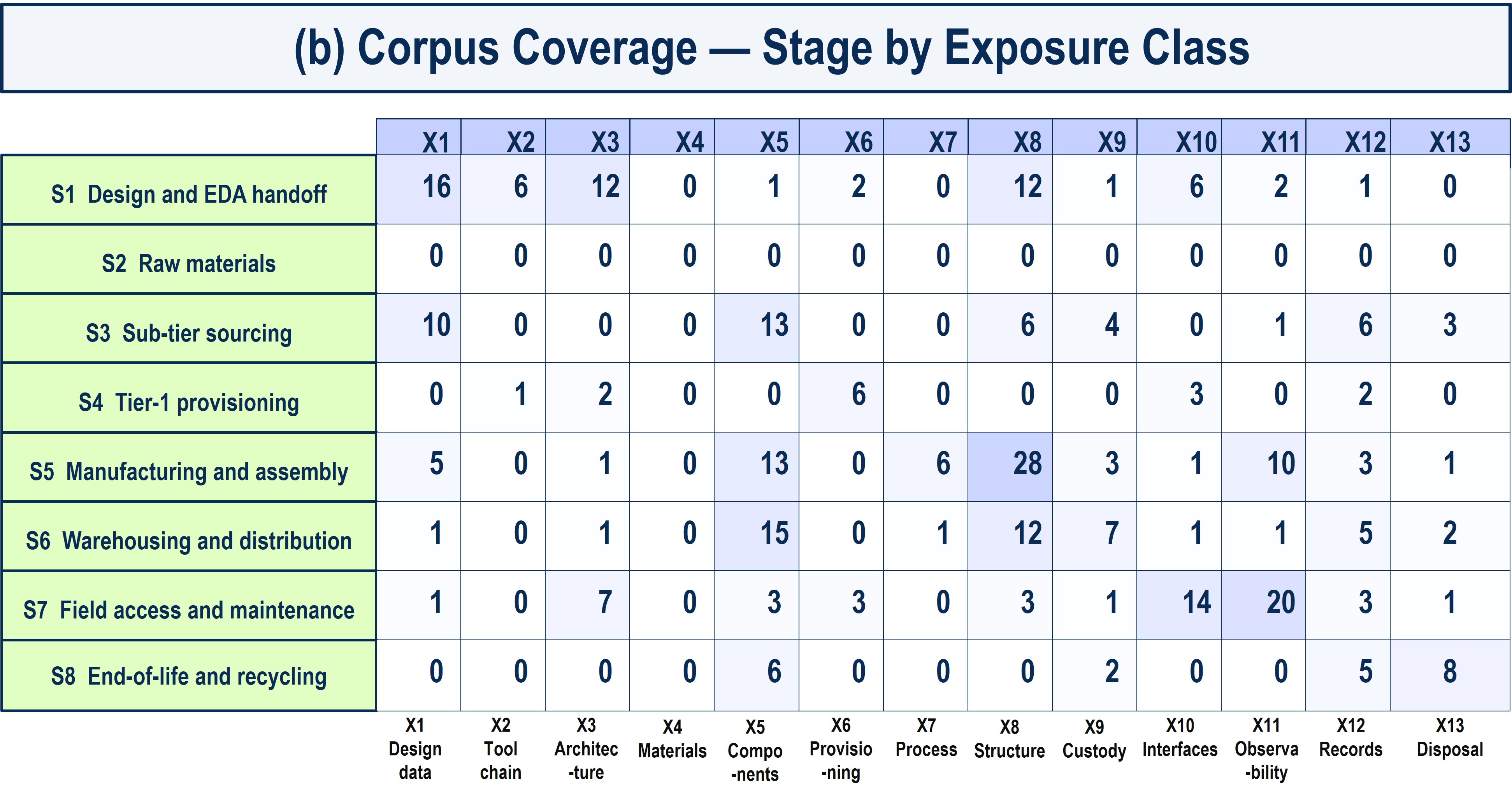}

    \vspace{0.1em}

    \includegraphics[width=\columnwidth]{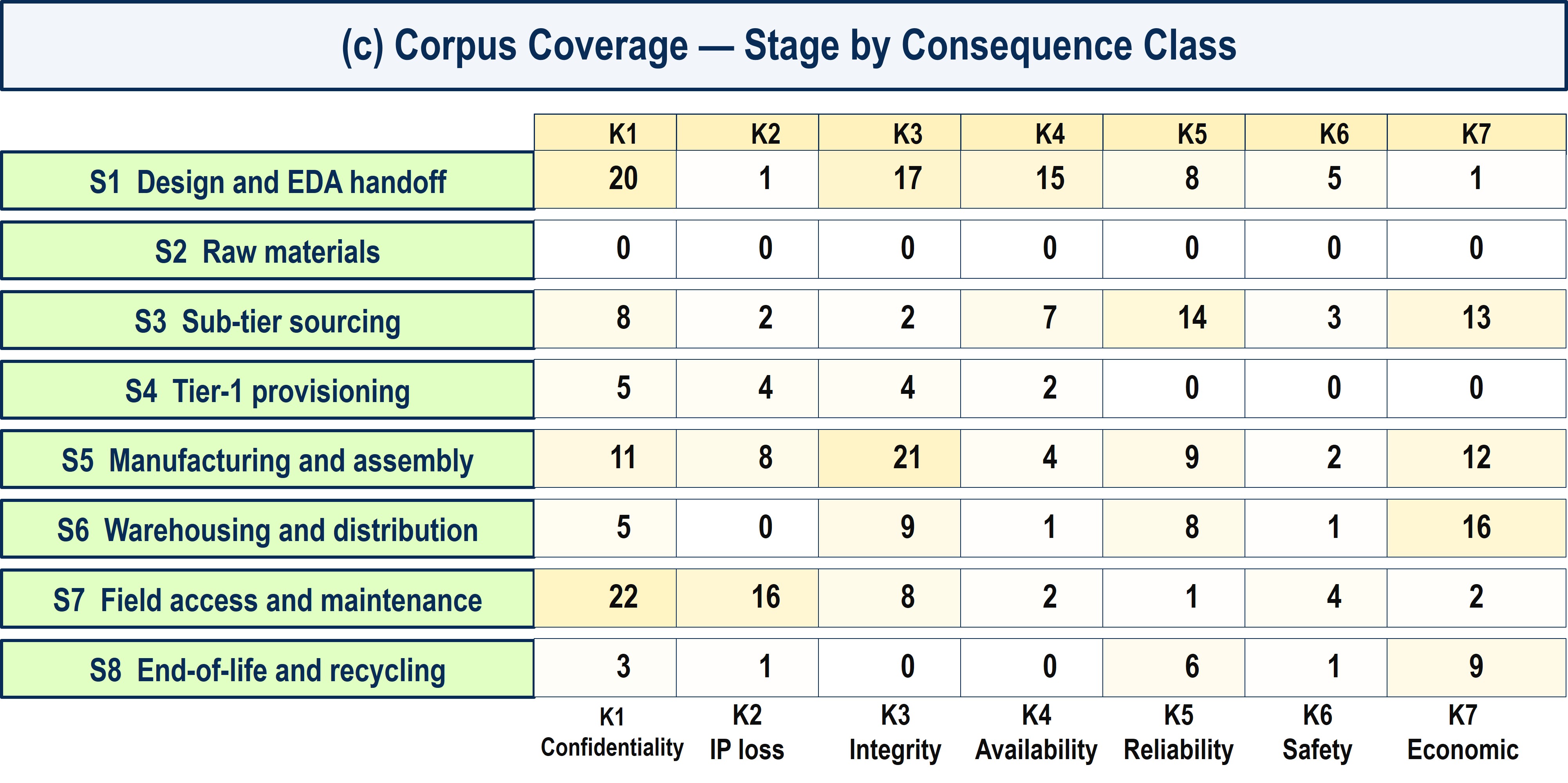}

    \caption{Exposure-origin coverage of the coded corpus of 107 works. (a) Works by exposure-introduction stage. (b) Exposure-introduction stage by exposure class. (c) Exposure-introduction stage by consequence class. Codes are multi-label, so totals may exceed 107, and a matrix cell counts the works that carry both codes. Zero cells are printed as zero.}
    \vspace{-1em}
    \label{fig:coverage}
\end{figure}

\begin{figure}[t]
    \centering

    \includegraphics[width=\columnwidth]{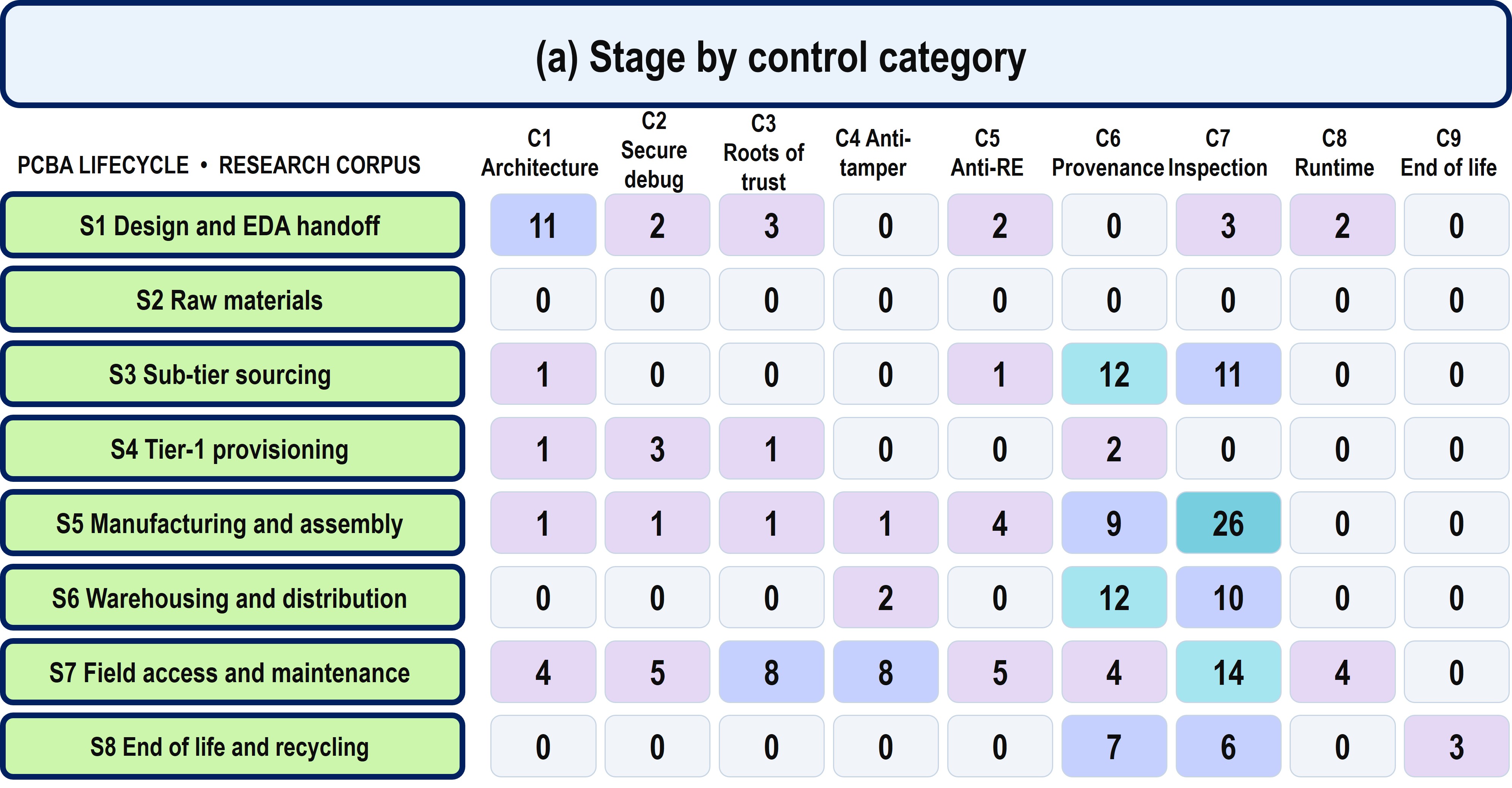}

    \vspace{0.4em}

    \includegraphics[width=\columnwidth]{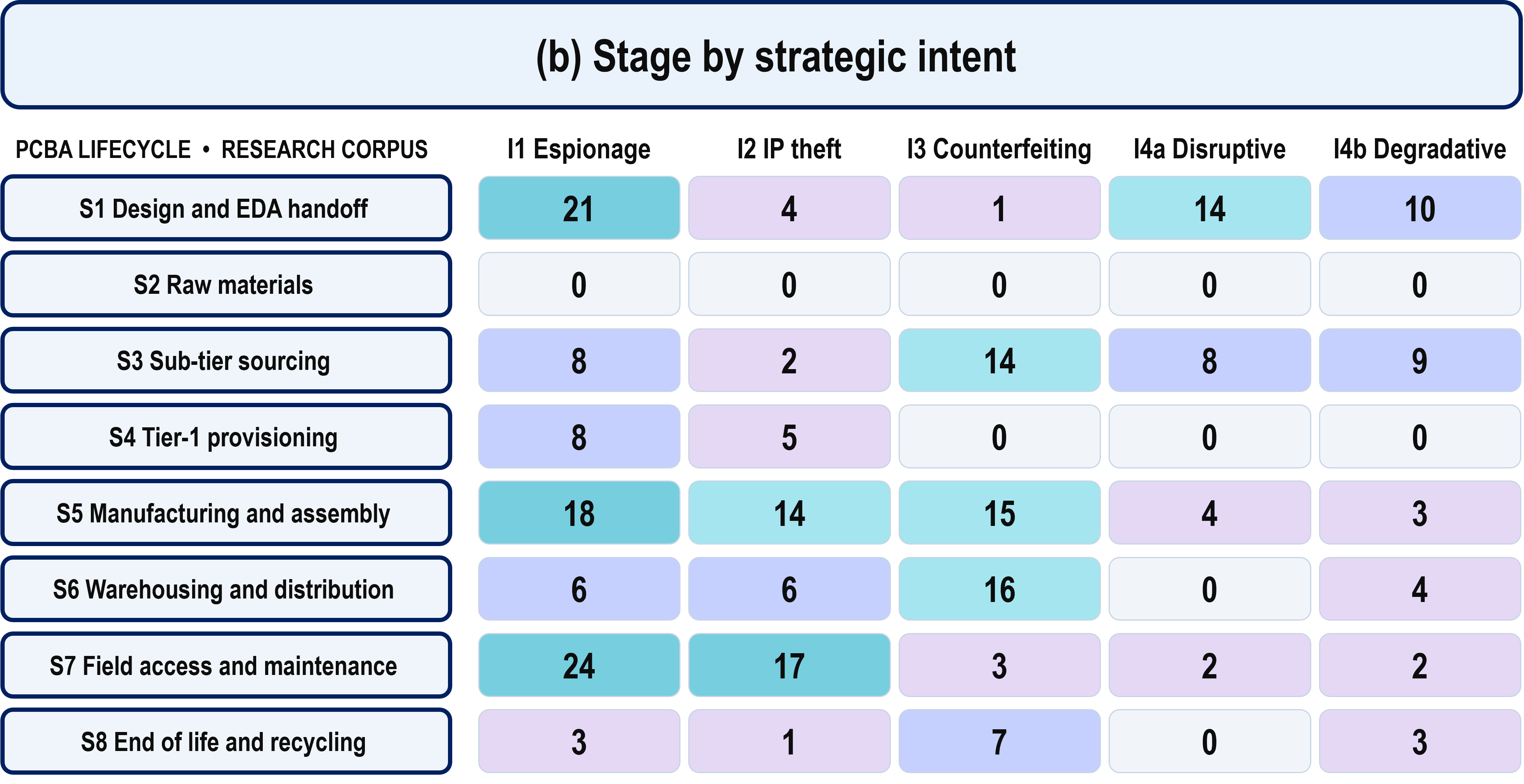}

    \vspace{0.4em}

    \includegraphics[width=\columnwidth]{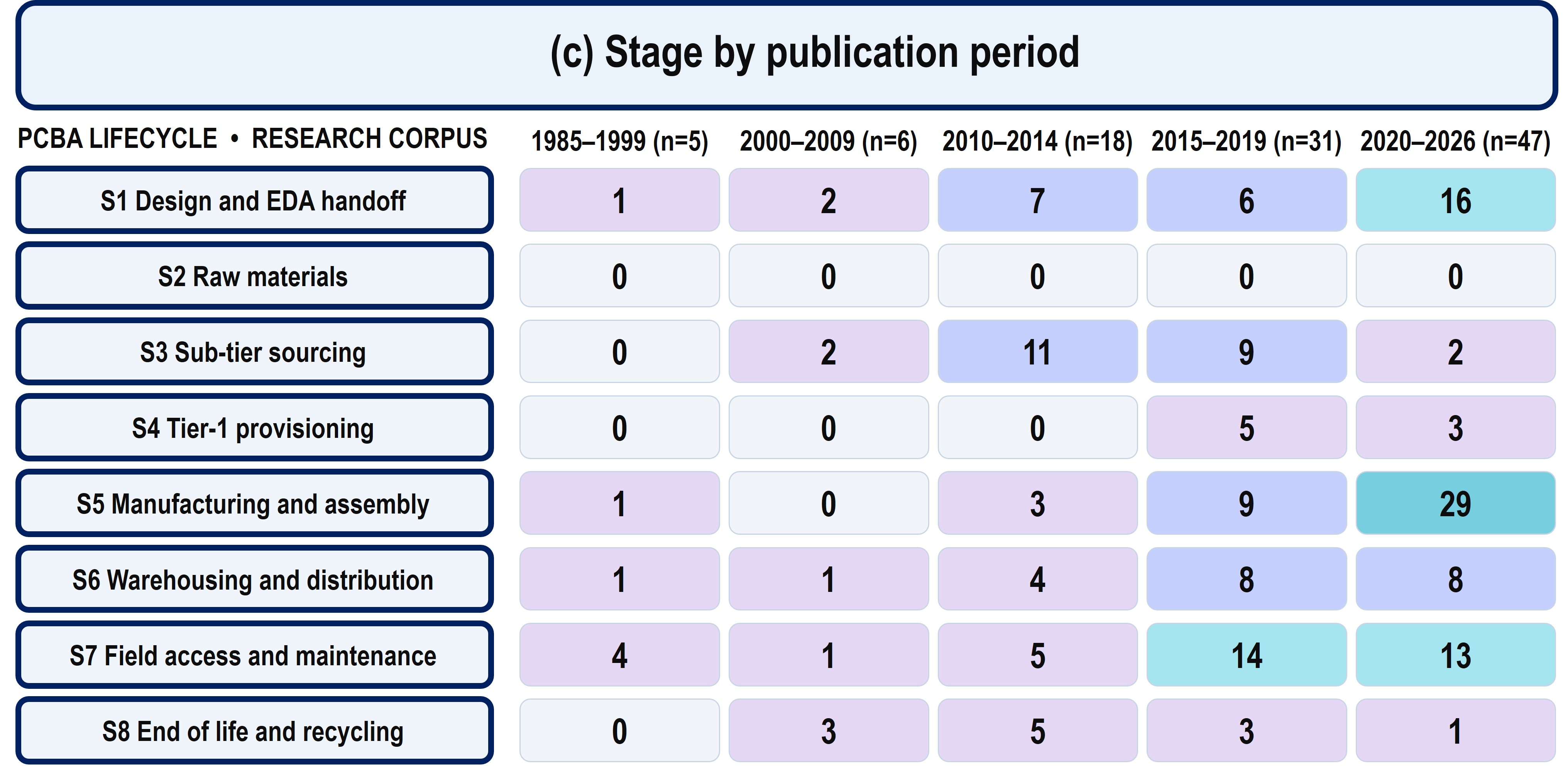}

    \caption{Control, intent, and temporal distributions of the coded corpus. (a) Control-application stage by control category. (b) Exposure-introduction stage by strategic intent. (c) Exposure-introduction stage by publication period, with the number of works in each period given in the column label. A cell counts the works that carry both labels, so a cell in (a) does not by itself show that the control operates at that stage.}
    \label{fig:controls}
\end{figure}

Stage-based results use three distinct variables from Table~\ref{tab:coding}. The \emph{exposure-introduction stage} records where a studied exposure originates and is the primary lifecycle axis for exposure-stage corpus results. The \emph{control-application stage} records where a proposed, evaluated, or studied control acts. The \emph{discovery/detection stage} records where an exposure is observed or detected when the source provides that information. Counts from these three variables are not combined. Stage and class codes are assigned per work, so a cell in a stage-by-class matrix counts the works that carry both codes and does not by itself assert that the class originates at that stage. Figs.~\ref{fig:coverage} and~\ref{fig:controls} present the corresponding distributions, and Fig.~\ref{fig:salience} presents the index of Section~\ref{sec:salience}.


\subsection{Corpus Composition} 

The corpus contains 107 works: 30 attacks, 20 defenses, 16 surveys, 15 inspection methods, 9 security analyses, 5 datasets, 4 benchmarks, 4 incident analyses, 3 systematizations, and 1 evaluation. Growth is steady and recent, with 5 works appearing in 1985--1999, 6 in 2000--2009, 18 in 2010--2014, 31 in 2015--2019, and 47 in 2020--2026. Seventeen works analyze an attack without proposing or evaluating any control. 

\subsection{Concentration by Exposure-Introduction Stage} 

\textit{Corpus result.} 
Works by exposure-introduction stage are S1 design and EDA handoff 32, S2 raw materials 0, S3 sub-tier sourcing 24, S4 tier-1 provisioning 8, S5 manufacturing and assembly 42, S6 warehousing and distribution 22, S7 field access and maintenance 37, and S8 end of life and recycling 12 (Fig.~\ref{fig:coverage}(a)). These values use only the exposure-introduction-stage field, derived as described in Section~\ref{sec:validity}. 

\textit{Synthesis.} 
The resulting distribution identifies where the literature locates the origin of the exposures it studies. It does not identify where researchers obtained a board, where an experiment was conducted, where a control was applied, or where an exposure was ultimately detected. On this basis the literature concentrates on exposures introduced at manufacturing and assembly (S5, 42 works), field access and maintenance (S7, 37 works), and design and EDA handoff (S1, 32 works), while raw materials (S2) have no coded works. 

\textit{Interpretation, with its limit stated.} 
A high exposure-introduction count means that many works study conditions attributed to that lifecycle stage. It does not establish that the stage is attacked most frequently, has the greatest field loss, or presents the highest product-specific risk. Conversely, a low count may reflect limited access to supplier or provisioning processes rather than an absence of exposure. 

\textit{Introduction versus control application.} 
The coding additionally permits a separate comparison between where exposures originate and where controls are applied. The control-application-stage distribution is S1 16, S2 0, S3 19, S4 5, S5 36, S6 19, S7 38, and S8 12 (Fig.~\ref{fig:controls}(a)). The purpose of the comparison is to identify cases in which assurance activity occurs downstream from the stage that created the condition being controlled. Among stages with coded works, control works at least equal introduction works only at S7 (38 against 37) and S8 (12 against 12), whereas at S1 they are half as many (16 against 32). 

\textit{Discovery/detection stage.} 
Discovery/detection stages are not included in either of the preceding distributions. A corpus-wide discovery-stage distribution is not reported, because discovery information is available for only 3 of the 107 works (the incident analyses underlying Cases~1--3). The introduction-to-discovery distinction therefore remains an incident-supported result, as in Sections~\ref{sec:propagation} and~\ref{sec:cases}.

\subsection{Concentration by Exposure Class} 

\textit{Corpus result.} 
Works per exposure class are X8 structural modification 36, X5 component authenticity 22, X11 observability and reconstructability 21, X1 design data 19, X10 field interfaces 14, X3 architecture 12, X12 record integrity 9, X13 disposal 8, X9 custody 7, X2 toolchain 6, X6 provisioning 6, X7 process 6, and X4 materials 0. 

\textit{Synthesis.} 
About two thirds of the corpus (73 of 107 works) addresses four classes: adding or altering physical structure, substituting components, observing or reconstructing the board, and altering design data. The four classes that describe how assurance information itself is created and carried, namely toolchain integrity (6), custody integrity (7), record integrity (9), and provisioning state (6), together account for 25 distinct works, fewer than structural modification alone (36). The field studies the object well and the evidence about the object poorly. 

\textit{A second corpus result worth stating on its own.} 
The 22 works on component authenticity map predominantly to economic consequence, with 21 of 22 carrying K7, while the 21 works on observability map predominantly to confidentiality and intellectual-property loss, with 10 carrying K1 and 12 carrying K2. Structural modification and design data are the only exposure classes whose works span all seven consequence classes, and structural modification is the larger of the two. Of its 36 works, 22 carry K3, 17 carry K1, 10 carry K4, 9 carry K7, and 8 carry K5. This breadth and volume are the corpus-level reason to treat X8 as the exposure class whose control deserves the most attention, and Section~\ref{sec:hdi} shows that it is also the class whose control is degrading fastest.

\subsection{Concentration by Consequence Class} 

\textit{Corpus result.} 
Works per consequence class are K1 confidentiality 46, K3 integrity 39, K5 reliability 24, K7 economic 24, K2 intellectual property 20, K4 availability 17, and K6 safety 8. The distribution of each consequence across exposure-introduction stages is shown in Fig.~\ref{fig:coverage}(c). K1 confidentiality is concentrated at S7 (22 works) and S1 (20), K3 integrity at S5 (21) and S1 (17), K5 reliability at S3 (14), S5 (9), and S1 and S6 (8 each), K7 economic loss at S6 (16), S3 (13), and S5 (12), and K6 safety at S1 (5), S7 (4), and S3 (3).

\textit{Synthesis.} 
Confidentiality is the most frequently coded consequence, while safety or mission impact is the least frequently coded. The stage-by-consequence matrix of Fig.~\ref{fig:coverage}(c) shows where the literature attributes the exposures producing those consequences. A work is assigned to a stage in this matrix only through its exposure-introduction stage, never because the consequence was demonstrated or detected there. 

\textit{Interpretation, with its limit stated.} 
The corpus is weighted toward consequences that are comparatively easy to demonstrate on a bench. A confidentiality loss can be demonstrated by extracting a key in a laboratory. Reliability degradation generally requires a population, service time, and a comparison. Safety impact usually requires an incident or a safety-relevant system analysis. The relative counts therefore measure demonstrability at least as much as importance. This is the clearest case in the survey where publication count and consequence severity point in opposite directions.

\subsection{Control Coverage and Evidence Maturity} 

\textit{Corpus result.} Works per control category are C7 inspection and test 43, C6 provenance 19, C1 architecture 11, C3 roots of trust and attestation 8, C4 anti-tamper 8, C5 reverse-engineering resistance 7, C2 secure debug 5, C8 runtime monitoring 4, and C9 end-of-life sanitization 3. The stage-by-control matrix in Fig.~\ref{fig:controls}(a) uses \emph{control-application stage}, not exposure-introduction stage. The number of inspection works applying C7 at manufacturing and the number of non-zero control cells at raw materials are 26 and 0, respectively. 

\textit{Synthesis.} 
Control research should be compared with exposure research only after keeping their stage variables separate. The exposure-introduction distribution shows where studied conditions originate, while the control-application distribution shows where proposed or evaluated controls act. A downstream concentration of inspection at S5, for example, would not establish that the corresponding exposure originated at S5. 

Runtime monitoring remains the smallest deployed-operation control category, with 4 works in C8. This contrasts with the 37 works whose studied exposures are introduced at S7. Read against Table~\ref{tab:controlmap}, the categories with the most works are not necessarily those with the highest evidence grades: C7 has 43 works and no standardized test method for deliberate board modification, whereas C9 has 3 works and reaches E4 for sanitization because SP~800-88 defines a method and requires verification. 

\subsection{Temporal Shift} 

\textit{Corpus result.} 
The distribution of publication periods by exposure-introduction stage (1985--1999, 2000--2009, 2010--2014, 2015--2019, and 2020--2026) is S1 1, 2, 7, 6, and 16 works; S2 0, 0, 0, 0, and 0; S3 0, 2, 11, 9, and 2; S4 0, 0, 0, 5, and 3; S5 1, 0, 3, 9, and 29; S6 1, 1, 4, 8, and 8; S7 4, 1, 5, 14, and 13; and S8 0, 3, 5, 3, and 1 (Fig.~\ref{fig:controls}(c)). Four of the 5 works from 1985--1999 were at S7, S3 peaked at 11 works in 2010--2014, S5 rose to 29 works in 2020--2026, S1 rose from 7 and 6 works in the two preceding periods to 16 works in 2020--2026, and S8 had only 1 work since 2020. 

\textit{Synthesis.} 
These counts describe changes over time in the lifecycle stages where studied exposures originate. Because they use the exposure-introduction field and not the control-application field, the rise at S5 counts works whose coded exposures are introduced at manufacturing. A temporal analysis of control-application stage is not reported.

\subsection{An Exposure-Salience Index} 
\label{sec:salience} 

\begin{figure*}[!t]
\centering

\includegraphics[width=0.51\textwidth]%
{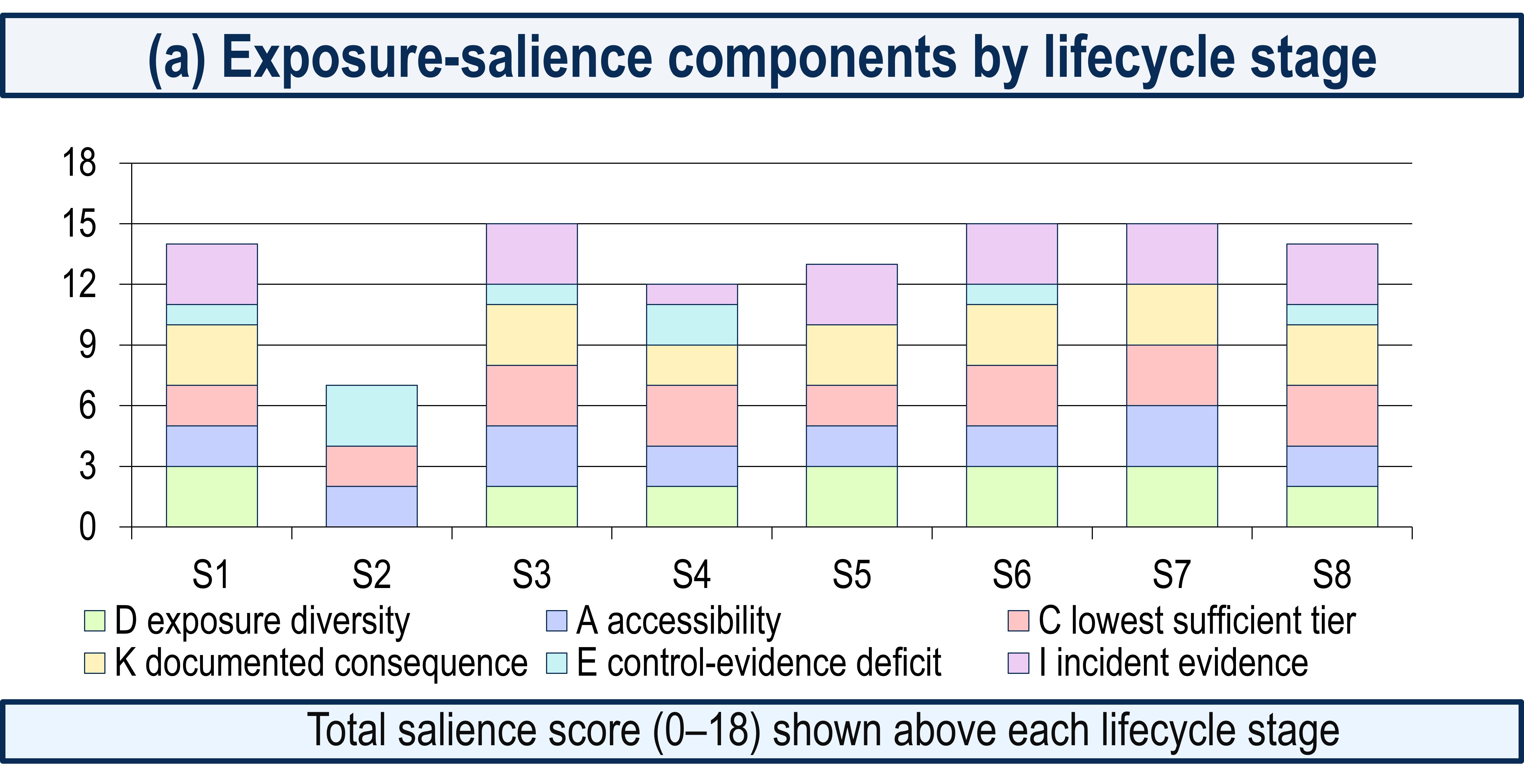}%
\hfill
\includegraphics[width=0.45\textwidth]%
{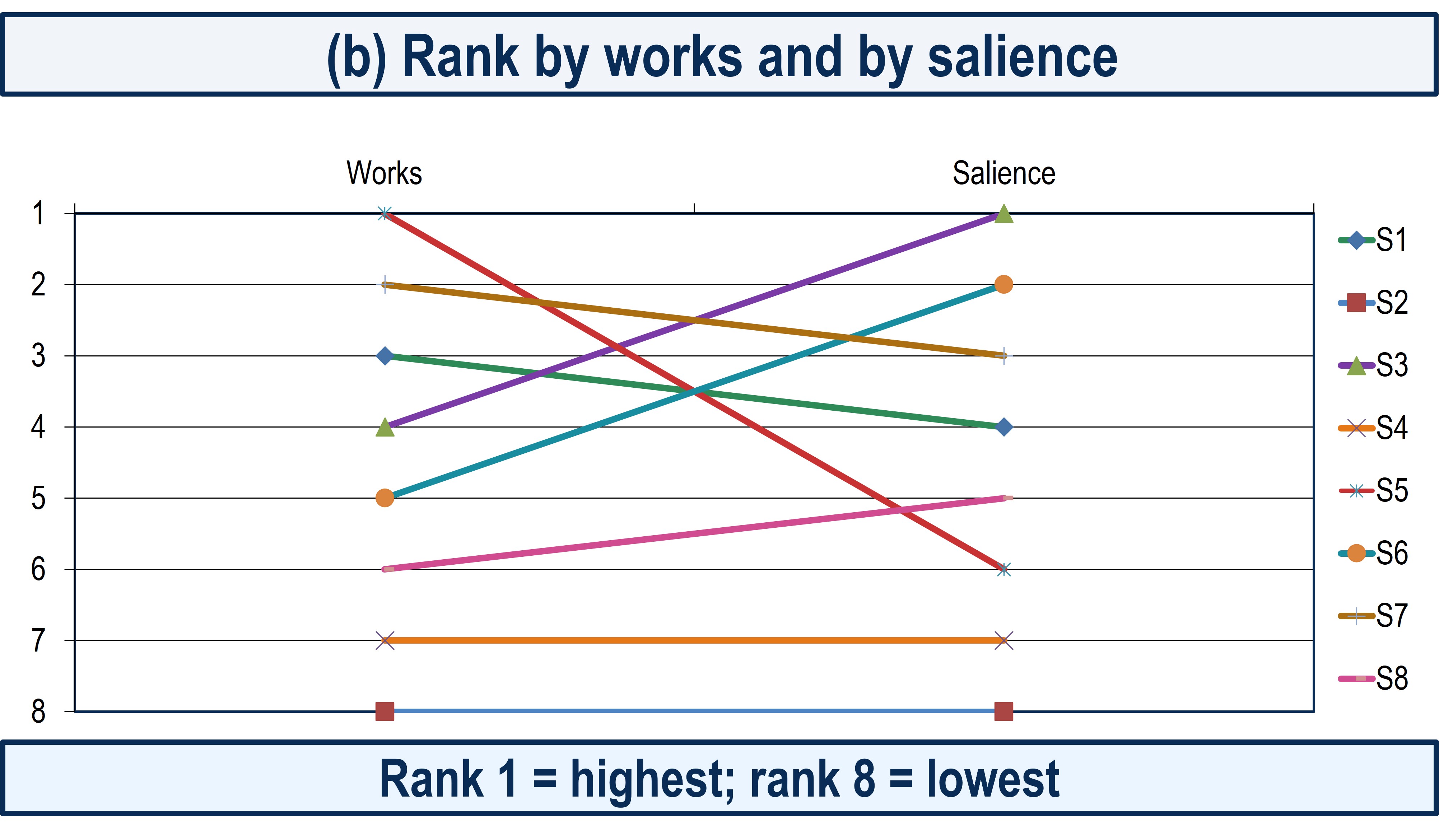}%

\caption{Lifecycle exposure-salience index by exposure-introduction stage. (a) Salience components. (b) Stage rank by works and by salience. S3, S6, and S7 tie at 15, and S1 and S8 tie at 14. Ties are resolved by stage number.}
\label{fig:salience}
\vspace{-1.0em}
\end{figure*}

Claiming that one lifecycle stage is ``most vulnerable'' requires a metric. Without such a metric, the claim reduces to a publication count. We define an ordinal index over six components, each scored from 0 to 3 and summed to a maximum of 18. Three components are computed from the released coding sheet and three are stated assessments justified below. All six are reported separately in Fig.~\ref{fig:salience}(a) and Table~\ref{tab:salience}, so that a reader who rejects one can recompute the result without it. 

Every component is associated with the lifecycle stage at which the exposure originates. A control may operate at a different stage, but its evidence is credited to the originating stage when the same work carries both a control code and that introduction stage. 

\textit{D, exposure diversity (computed).} 
The number of distinct exposure classes coded for the works whose exposures are introduced at the stage. Zero classes scores 0, 1--3 scores 1, 4--7 scores 2, and 8 or more scores 3. Values by Lifecycle stages: S1 3, S2 0, S3 2, S4 2, S5 3, S6 3, S7 3, and S8 2. 

\textit{A, accessibility (stated).} 
The number of access classes from Table~\ref{tab:adversary} that can reach the stage, capped at 3. A stage reachable through remote infrastructure, insiders or suppliers, and physical or custody access offers more independent entry paths than one reachable through only one access class. 

\textit{C, lowest sufficient capability (stated).} 
The lowest capability tier sufficient to introduce the stage's principal exposure or, where introduction requires no adversarial action, to exploit it, scored inversely. T1 scores 3, T2 scores 2, and T3 scores 1. This component does not concern detection. 

\textit{K, maximum documented consequence (computed).} 
A stage scores 3 if any corpus work with an exposure introduced there carries a safety or mission consequence, 2 if the maximum is availability or reliability, 1 if only confidentiality, intellectual property, integrity, or economic loss is documented, and 0 if none is documented. Values by Lifecycle stages: S1 3, S2 0, S3 3, S4 2, S5 3, S6 3, S7 3, and S8 3. 

\textit{E, control-evidence deficit (computed).} 
For every exposure-introduction stage, count the corpus works that both evaluate a control and explicitly address an exposure introduced at that stage. The physical stage where the control is applied does not, by itself, determine this component. Zero linked control-evaluation works scores 3, 1--9 scores 2, 10--29 scores 1, and 30 or more scores 0. Values by Lifecycle stages: S1 1, S2 3, S3 1, S4 2, S5 0, S6 1, S7 0, and S8 1. 

\textit{I, incident evidence (stated).} 
A stage scores 3 where it appears as an exposure-introduction stage in an independently confirmed public incident, 2 where reported but contested, 1 where only laboratory demonstrations exist, and 0 where neither exists. Incident discovery stage does not determine this score. 

\textit{Result.} 
The index scores and ranking are reported in Table~\ref{tab:salience} and Fig.~\ref{fig:salience}. The totals are S1 14, S2 7, S3 15, S4 12, S5 13, S6 15, S7 15, and S8 14. By salience the stages rank S3, S6, S7, S1, S8, S5, S4, S2, where S3, S6, and S7 tie at 15 and S1 and S8 tie at 14, with ties resolved by stage number. By number of works they rank S5, S7, S1, S3, S6, S8, S4, S2. Six of the eight stages change rank between the two orderings. D, K, and E use exposure-introduction stage as their only stage field. 

\textit{Limits of the index.} 
The index is ordinal, not cardinal. Its components are equally weighted by choice, and a defensible alternative weighting could change the order of stages separated by one or two points. It measures documented salience, so every corpus-derived component inherits the corpus's biases. It is not a probability, a risk score, or a substitute for a product-specific assessment. Its purpose is to make explicit what a phrase such as ``the most vulnerable stage'' would have to be computed from and to show whether the answer differs from the publication ranking. 


%
%

\subsection{Cross-Stage Evidence Integration} 

The separation of the three stage variables makes the final corpus-level gap more precise. A complete lifecycle evidence chain has the form 
\[
\begin{gathered}
\text{Exposure introduced at } S_i\\
\downarrow\\
\text{Control or evidence applied at } S_j\\
\downarrow\\
\text{Exposure discovered at } S_k.
\end{gathered}
\]

The three stages may be the same, but the lifecycle argument does not assume that they are. 

Of the 107 works, the number that explicitly composes evidence across this complete chain is 2, namely the counterfeit-switch analysis~\cite{Janushkevich2020FakeCisco} and the Senate investigation~\cite{SASC2012Counterfeit}. This value is derived from the coding sheet rather than inferred from the presence of several stage codes. A work that applies one method at several lifecycle stages does not necessarily integrate evidence generated by different actors or bind that evidence to the same physical object. 

The datasets of Section~\ref{sec:datasets} confirm the gap from the data side: none pairs design files, bills of materials, images, and tomography of the same boards, and none contains provisioning, supplier, and custody records sufficient to reconstruct a complete introduction--application--discovery chain. Table~\ref{tab:attest} likewise shows that several inter-stage lifecycle bindings remain absent or partial. The data, literature, and standards therefore expose the same lifecycle-integration problem from three directions. 

\subsection{Synthesis Findings} 
\label{sec:synthesis} 

Seven findings follow from the corpus and the preceding sections. Each is stated with the evidence that supports it and the claim it does not license. 

\textbf{F1. Research coverage by exposure origin must be distinguished from research conducted on accessible boards.} 
The exposure-introduction-stage distribution is S5 42 works, S7 37, S1 32, S3 24, S6 22, S8 12, S4 8, and S2 0. The S5 and S7 counts are taken from the exposure-introduction field and measure where studied exposures originate, not where boards were obtained. This finding \emph{supports} the need to report exposure origin and experimental or control location separately and \emph{does not support} any claim about relative attack frequency. 

\textbf{F2. Exposure introduction and discovery are distinct lifecycle events.} 
Every incident in Section~\ref{sec:cases} was introduced at one stage and discovered at another, and in two of the three cases discovery followed a failure rather than a planned inspection. Corpus-wide discovery-stage coverage is 3 of the 107 works (2.8\%), so no corpus-wide discovery claim is made. The incident evidence \emph{supports} that classification by discovery point can misassign responsibility and \emph{does not support} that discovery-stage actors are necessarily blameless, since receiving or field inspection may also have been absent. 

\textbf{F3. The literature studies objects better than it studies evidence about objects.} 
Toolchain integrity, custody integrity, record integrity, and provisioning state together account for 25 distinct works (28 class labels), compared with 36 for structural modification alone. This finding \emph{supports} that the assurance-evidence layer is under-researched relative to the physical layer and \emph{does not support} that physical research is excessive. 

\textbf{F4. Detection evidence is strong within narrow conditions and does not generalize across them.} 
Methods monitoring or enrolling a structure selected in advance report detection above 99\% in some evaluations (Table~\ref{tab:detection}), while methods facing arbitrary modification on dense boards degrade, and thoroughly hidden dies resisted optical and X-ray inspection altogether \cite{Kabin2024Stealth}. This finding \emph{supports} that coverage, rather than headline accuracy alone, is the binding constraint for structural-modification detection and \emph{does not support} that any listed method is categorically better than another, since samples and threat models differ. 

\textbf{F5. Almost every verification method depends on a reference whose integrity must be established separately.} 
Golden boards must be authentic, design data can be altered at S1, and the standards analysis does not identify a required signed design-release binding (Section~\ref{sec:stdgaps}). This finding \emph{supports} treating design-release integrity as a precondition for inspection evidence and \emph{does not support} that design-referenced methods are unsound where release integrity is independently assured. 

\textbf{F6. Provenance mechanisms are strongest between adjacent parties and incomplete across multiple tiers.} 
The mechanisms in Table~\ref{tab:provenance} provide bilateral, organizational, or enrollment-to-verifier claims, while the incident record documents suspect parts entering through supply chains several hops from the acquirer \cite{SASC2012Counterfeit}. This finding \emph{supports} that multi-tier provenance is a distinct integration problem and \emph{does not support} that flow-down requirements are ineffective within their defined scope. 

\textbf{F7. Publication ranking and exposure salience order the lifecycle stages differently.} 
The publication ranking is S5, S7, S1, S3, S6, S8, S4, S2. The index totals are S1 14, S2 7, S3 15, S4 12, S5 13, S6 15, S7 15, and S8 14, and the salience ranking is S3, S6, S7, S1, S8, S5, S4, S2, with ties resolved by stage number, so that six of the eight stages change rank. This finding may support allocating research attention using stated exposure-origin criteria rather than the publication distribution, but it \emph{does not support} interpreting the index as risk. The index measures documented salience and retains components derived from the corpus it is used to critique.

\begin{table}[!htb] 
\centering 
\caption{Exposure-Salience Index by Exposure-Introduction Stage} 
\label{tab:salience} 
\scriptsize 
\setlength{\tabcolsep}{2.6pt} 
\renewcommand{\arraystretch}{1.14} 
\begin{tabularx}{\columnwidth} {@{}L{0.75cm}C{0.42cm}C{0.42cm}C{0.42cm}C{0.42cm} C{0.42cm}C{0.42cm}C{0.75cm}C{0.85cm}Y@{}} 
\toprule 
Stage & D & A & C & K & E & I & Total & Works & Basis of stated components \\ 
\midrule 
S1 & 3 & 2 & 2 & 3 & 1 & 3 & 14 & 32 & Remote and insider access; T2 to alter released data, with confirmed incident evidence at the introduction stage  \\ 
S2 & 0 & 2 & 2 & 0 & 3 & 0 & 7& 0 & Insider and custody access requiring T2 capability to substitute qualified material, with no public incident identified \\ 
S3 & 2 & 3 & 3 & 3 & 1 & 3 & 15 & 24 & Insider, custody, and physical/open-market access requiring only T1 capability to remark and resell, with official incident evidence \\ 
S4 & 2 & 2 & 3 & 2 & 2 & 1 & 12 & 8 & Remote and insider access requiring T1 capability to exploit an unlocked state, with laboratory evidence only \\ 
S5 & 3 & 2 & 2 & 3 & 0 & 3 & 13 & 42 & Design-infrastructure and insider access requiring T2 capability to alter the build or process, with confirmed build-stage incident evidence \\ 
S6 & 3 & 2 & 3 & 3 & 1 & 3 & 15 & 22 & Insider and custody access requiring T1 capability for relabeling or diversion, with customs and court evidence \\ 
S7 & 3 & 3 & 3 & 3 & 0 & 3 & 15 & 37 & Remote, insider, and physical access requiring T1 capability through enabled interfaces, with confirmed operational incidents \\ 
S8 & 2 & 2 & 3 & 3 & 1 & 3 & 14 & 12 & Custody and physical access requiring T1 capability for harvesting, with official evidence of harvesting \\ 
\bottomrule 
\end{tabularx} 
\tabnote{E is scored from the number of control-evaluation works linked to exposures introduced at the stage, not from all controls physically applied there. A, C, and I remain stated assessments and must be reviewed independently of the corpus computation.} 
\end{table}

\section{Standards and Responsibility Mapping}\label{sec:standards} 
Standards enter this survey to determine which actor is obliged to operate a control, what evidence that obligation requires, and where the obligation ends. This section therefore maps control categories to clauses, identifies the actor each clause binds, examines gaps at the boundaries between standards communities, and specifies how the resulting crosswalk should be independently validated and maintained. The technical effectiveness and residual limitations of the controls themselves are treated in Sections~\ref{sec:mitigation} and~\ref{sec:inspection}. 

Two qualifications govern the analysis. First, a mapping states that a clause \emph{governs} a control. Conformity of a particular implementation is determined separately against evidence using the dispositions in Table~\ref{tab:evidence}. Second, the crosswalk is a dated research artifact produced by one team without independent review. Section~\ref{sec:crosswalkval} therefore treats its validation and maintenance as part of the method rather than as a secondary limitation. 

\subsection{Clause-Level Crosswalk}\label{sec:crosswalk} 

Table~\ref{tab:crosswalk} maps each control category to clauses of the documents that govern PCBA assurance, using the relationship strengths defined in Table~\ref{tab:evidence}. It contains 100 clause mappings across the nine control categories: 48 Direct, 24 Partial, and 28 Supporting. The complete mapping is released as a machine-readable file alongside this article. Clause numbers refer to AS5553E~\cite{SAE_AS5553E}, AS6081A~\cite{SAE_AS6081A}, and AS6171A with its slash sheets~\cite{SAE_AS6171A}, IPC-1791E~\cite{IPC_1791E} and IPC-1782B~\cite{IPC_1782}, NIST SP~800-53 Rev.~5~\cite{NIST80053r5} with the supplier-inventory control added by SP~800-161r1~\cite{Boyens2024SP800161}, IEC~62443-4-2:2019~\cite{IEC62443_4_2}, and ISO/IEC~19790 with the derived test requirements of SP~800-140~\cite{ISO19790,Schaffer2020SP800140}. 

\begin{table*}[!tb]
\centering
\caption{Clause-Level Crosswalk From Control Categories to Standards, With the Actor Each Clause Binds}
\label{tab:crosswalk}
\scriptsize
\setlength{\tabcolsep}{2.7pt}
\renewcommand{\arraystretch}{1.16}
\begin{tabularx}{\textwidth}{@{}L{1.5cm}L{0.75cm}L{2.7cm}L{2.35cm}YL{2.4cm}L{2.2cm}@{}}
\toprule
Category & Binds & SAE AS5553E, AS6081A, AS6171A & IPC-1791E and IPC-1782B & NIST SP~800-53 Rev.~5 and SP~800-161r1 & IEC~62443-4-2 & Other normative sources \\
\midrule
C1 Security architecture & R1 & \multicolumn{1}{c}{\textbf{\textemdash}} & 1791E 3.3 Security (S) & SA-8 Security and Privacy Engineering Principles (P), SA-17 Developer Security Architecture and Design (P), SC-8 Transmission Confidentiality and Integrity (P), SC-51 Hardware-based Protection (P), RA-9 Criticality Analysis (S) & CR~3.1 Communication integrity (P) & DoDI 5200.44 protection of mission-critical functions (S)~\cite{DoD2018DoDI520044} \\
\midrule
C2 Secure debug and lifecycle states & R1, R6 & \multicolumn{1}{c}{\textbf{\textemdash}} & \multicolumn{1}{c}{\textbf{\textemdash}} & CM-7 Least Functionality (P), AC-6 Least Privilege (S), MA-3 Maintenance Tools (S) & EDR~2.13 Use of physical diagnostic and test interfaces (D) & Arm ADAC (S)~\cite{Arm2022ADAC}, OpenTitan device life cycle (S)~\cite{OpenTitan2026Lifecycle}, IEEE~1149.1 (S)~\cite{IEEE1149_1} \\
\midrule
C3 Roots of trust and attestation & R1, R6, R8 & \multicolumn{1}{c}{\textbf{\textemdash}} & \multicolumn{1}{c}{\textbf{\textemdash}} & SI-7 Software, Firmware, and Information Integrity (D), SI-7(9) Verify Boot Process (D), SI-7(10) Protection of Boot Firmware (D), SI-7(15) Code Authentication (D), CM-14 Signed Components (P), IA-3 Device Identification and Authentication (P) & CR~3.12 and CR~3.13 Provisioning product supplier and asset owner roots of trust (D), EDR~3.14 Integrity of the boot process (D) & SP~800-193 (D)~\cite{Regenscheid2018SP800193}, ISO/IEC~11889 (S)~\cite{ISO11889}, TCG DICE (S)~\cite{TCG2018DICE}, DMTF SPDM (S)~\cite{DMTF2024SPDM}, RFC~9334 (S)~\cite{Birkholz2023RFC9334} \\
\midrule
C4 Anti-tamper and tamper sensing & R1, R5, R7 & \multicolumn{1}{c}{\textbf{\textemdash}} & 1791E 3.3.4 Physical Protection (S) & SR-9 Tamper Resistance and Detection (D), SR-9(1) Multiple Stages of the System Development Life Cycle (P), PE-3(5) Tamper Protection (P) & EDR~3.11 Physical tamper resistance and detection (D), EDR~3.11 RE(1) Notification of a tampering attempt (D) & ISO/IEC~19790 physical security with SP~800-140 AS07.26 and AS07.77 (D)~\cite{ISO19790,Schaffer2020SP800140}, JIL attack paths (S)~\cite{JIL2023AttackPotential} \\
\midrule
C5 Reverse-engineering resistance & R1 & \multicolumn{1}{c}{\textbf{\textemdash}} & 1791E 3.3.3 Publication Approval (S), 3.3.4.9 Restricting Export-Controlled Data (S) & SR-9 Tamper Resistance and Detection (P), SC-51 Hardware-based Protection (S) & EDR~3.11 (P) & ISO/IEC~19790 enclosure, coating, and potting hardness with SP~800-140 AS07.26 (P) \\
\midrule
C6 Provenance, traceability, and authentication & R3, R4, R5, R7 & AS5553E 3.1.3 Procurement of EEE Parts (D), 3.1.4 Purchasing Information (P), 3.1.7 Material Traceability and Control (D), AS6081A 3.4.3 Supplier Approval and Source Selection (D), 3.4.5 Supply Chain Traceability (D), 3.4.7 Material Control (P) & 1782 5.1 Material and Process Traceability Levels (D), 1791E 3.2 SCRM Policy (P), 3.2.1 Supplier Assessment (P), 3.4 Chain of Custody (D), 3.4.1 Traceability Records (D), 3.4.2 Serialization and Identification (D) & SR-4 Provenance (D), SR-4(1) Identity (D), SR-4(2) Track and Trace (D), SR-4(3) Validate as Genuine and Not Altered (P), SR-4(4) Supply Chain Integrity, Pedigree (P), SR-6 Supplier Assessments (P), SR-11 Component Authenticity (D), SR-13 Supplier Inventory (S), SA-10 Developer Configuration Management (D) & \multicolumn{1}{c}{\textbf{\textemdash}} & DFARS 252.246-7008 Sources of Electronic Parts (D)~\cite{DFARS2023_7008}, CISA HBOM framework (S)~\cite{CISA2023HBOM}, SBOM minimum elements (S)~\cite{NTIA2021SBOM} \\
\midrule
C7 Inspection and test & R4, R5, R7 & AS5553E 3.1.5 Verification of Purchased EEE Parts (D), AS6081A 3.4.6 Verification of Purchased Product (D), AS6171/1 test evaluation (D), /2 visual and remarking (D), /3 X-ray fluorescence (D), /5 radiological (D), /6 acoustic microscopy (D), /7 electrical (D), /11 design recovery (D) & 1791E 3.1 Quality Requirements (S) & SR-10 Inspection of Systems or Components (D), SR-11(3) Anti-counterfeit Scanning (D), SR-4(3) Validate as Genuine and Not Altered (P), SA-11 Developer Testing and Evaluation (S) & CR~3.3 Security functionality verification (S) & IPC-A-610J, J-STD-001J, IPC-6012F, IPC-2226A (S)~\cite{IPC_A610J,IPC_JSTD001H,IPC_6012F,IPC_2226A}, J-STD-033D (S)~\cite{JEDEC_JSTD033D} \\
\midrule
C8 Runtime monitoring and field service & R8 & AS5553E 3.1.6 Investigation (S), 3.1.8 Reporting (S), AS6081A 3.4.8 Control of Suspect Counterfeit Parts (P) & \multicolumn{1}{c}{\textbf{\textemdash}} & SI-4 System Monitoring (D), MA-2 Controlled Maintenance (D), MA-5 Maintenance Personnel (P), SR-11(2) Configuration Control for Component Service and Repair (D), IR-4 Incident Handling (S) & EDR~3.10 Support for updates (D), EDR~3.10 RE(1) Update authenticity and integrity (D), CR~3.4 RE(2) Automated notification of integrity violations (P) & SP~800-193 recovery (D)~\cite{Regenscheid2018SP800193} \\
\midrule
C9 End-of-life sanitization and disposal & R8, R9 & \multicolumn{1}{c}{\textbf{\textemdash}} & 1791E 3.4.4 Destruction of Scrap (D) & SR-12 Component Disposal (D), MP-6 Media Sanitization (D), MP-6(1) Review, Approve, Track, Document, and Verify (D) & \multicolumn{1}{c}{\textbf{\textemdash}} & SP~800-88 (D)~\cite{Chandramouli2025SP80088} \\
\bottomrule
\end{tabularx}
\tabnote{D direct, P partial, S supporting (Table~\ref{tab:evidence}). The \emph{Binds} column gives the actor groups of Table~\ref{tab:actors} on which the cited clauses place the obligation, although the obligated actor is not always able to control the exposure. Section~\ref{sec:respalign} develops the consequences of this distinction. Crosswalk version 1.0, compiled against the clause revisions cited in Section~\ref{sec:crosswalk} as of September 2026.}
\vspace{2em}
\end{table*}

\subsection{Responsibility Alignment and Where It Breaks}
\label{sec:respalign} 
Reading the \emph{Binds} column of Table~\ref{tab:crosswalk} against the actor groups of Table~\ref{tab:actors} shows that the obligations are individually coherent but do not form a continuous responsibility chain. Four recurring forms of misalignment account for most of the breaks. 

\textit{The verifying actor does not control the upstream process.} AS5553E~3.1.5 and AS6081A~3.4.6 require procurement and receiving actors R4 and R7 to verify purchased product. These clauses bind the actors that receive the object, whereas the supplier and manufacturing histories relevant to that verification reside with R3 and R5. The verification obligation is therefore direct, but its evidentiary reach is downstream of the processes that produced the object. 

\textit{The actor able to prevent an exposure is not directly bound.} R2, the tool, library, and third-party block vendor, is not directly bound by any clause in Table~\ref{tab:crosswalk}. IPC-1791E places obligations on the design organization that consumes the tools, while SP~800-218 addresses software producers~\cite{Souppaya2022SP800218} but is not invoked by the PCBA standards examined here. The crosswalk consequently assigns no direct owner to the toolchain-transformation portion of X2. 

\textit{The actor bearing the consequence is not necessarily the actor bound at design time.} R8 bears operational consequences of weaknesses such as insecure update or diagnostic paths, while the preventive requirements map primarily to R1 and R6 through controls such as SI-7(15), CM-14, and EDR~2.13. IEC~62443-4-2 is important in this respect because its component requirements give the asset owner a basis for demanding specific design-time properties from the supplier. 

\textit{Responsibility terminates when hardware leaves the accountable chain.} R8 and R9 are bound by disposal and sanitization requirements such as SR-12, MP-6, IPC-1791E~3.4.4, and SP~800-88~\cite{Chandramouli2025SP80088,NIST80053r5,IPC_1791E}. These requirements govern material retained within the controlled disposition process. They do not create a continuing obligation for hardware after it is resold or otherwise leaves that process. The resulting end-of-life exposure is analyzed technically in Section~\ref{sec:c8c9}. 

\subsection{Cross-Community Integration}\label{sec:communities} 

The responsibility breaks above do not arise from a single defective standard. They occur at boundaries between standards communities that govern different objects, actors, and evidence artifacts. Table~\ref{tab:communities} identifies those communities and the seams between them. 

Three interoperability problems are visible from the standards themselves. 

\textit{Object identifiers do not compose across communities.} IPC traceability identifies lots and panels~\cite{IPC_1782}. SAE counterfeit-avoidance requirements identify parts and suppliers~\cite{SAE_AS5553E}. TCG and DMTF mechanisms identify devices and configured components~\cite{TCG2024PlatformCert,DMTF2024SPDM}. GS1 EPCIS identifies objects and custody events~\cite{GS1_EPCIS20}. The examined documents provide no common identifier that joins these records across the lifecycle. The technical consequence of that discontinuity for attestation and provenance is developed in Sections~\ref{sec:attest} and~\ref{sec:ntier}. 

\textit{Evidence formats differ across communities.} NIST OSCAL provides machine-readable representations for control and assessment information~\cite{NIST2026OSCAL}. IETF remote-attestation mechanisms exchange signed claims~\cite{Birkholz2023RFC9334}, and W3C Verifiable Credentials represent signed issuer statements~\cite{W3C2025VCDM}. In contrast, the IPC and SAE requirements examined here rely principally on records, certificates, and test reports rather than a common machine-readable assurance schema. Cross-community assessment must therefore translate evidence between formats. 

\textit{Assurance scales are not commensurable.} ISO/IEC~18045 and the JIL methodology rate attack potential~\cite{ISO18045,JIL2023AttackPotential}. ISO/IEC~19790 defines security levels for cryptographic modules~\cite{ISO19790}. IEC~62443 defines component security levels, and SLSA grades software build provenance~\cite{OpenSSF2023SLSA}. The Trusted and Assured Microelectronics programme pursues quantifiable assurance for microelectronics~\cite{OUSD2026TAM}. None of these scales provides an assurance level for the PCBA as a lifecycle object. Thus the standards can contribute evidence to a board-level assurance argument without supplying a common scale on which that argument can be rated. 

\subsection{Validating and Maintaining the Crosswalk}\label{sec:crosswalkval} 

A standards crosswalk is itself an assurance artifact: its mappings are interpretive, its source documents change, and conclusions drawn from it depend on both its correctness and its version. Table~\ref{tab:crosswalkval} therefore specifies how the crosswalk was constructed, how an independent party should validate it, and which events require revalidation. 

\subsubsection{Construction and Threats to Validity} 

Each mapping was produced by reading the clause text, identifying the control category governed by the clause, identifying the actor on which the clause places the obligation, and assigning a relationship strength according to Table~\ref{tab:evidence}. Four threats to validity follow. 

\textit{Single-team judgment.} All mappings reflect one team's interpretation. No second rater independently repeated the mapping, so there is currently no inter-rater agreement statistic. The Direct-to-Partial boundary is particularly judgment-dependent because it turns on whether a clause requires the complete control and its evidence or only part of them. 

\textit{Clause-version drift.} The crosswalk is pinned to the revisions cited in Section~\ref{sec:crosswalk} as of September 2026. A revision may renumber, split, merge, replace, or withdraw a clause, and a stable clause identifier does not guarantee stable normative content. 

\textit{Scope mismatch.} A clause governing one object can be over-credited to another. AS6171A test methods govern electronic parts, whereas IPC acceptance standards primarily govern workmanship and manufacturing acceptance. Treating either as direct evidence for security verification of an arbitrary assembled board would extend the clause beyond its stated object. 

\textit{Over-credit through Supporting relationships.} Supporting is the least restrictive relationship in Table~\ref{tab:evidence}, and 28 of the 100 mappings use it. Because a Supporting mapping asserts relevance without asserting satisfaction, it is also the category in which an unjustified association is most likely to survive review.

\begin{table*}[!tb]
\centering
\caption{Standards Communities, What Each Owns, and the Seams Between Them}
\label{tab:communities}
\footnotesize
\setlength{\tabcolsep}{3.2pt}
\renewcommand{\arraystretch}{1.13}
\begin{tabularx}{\textwidth}{@{}L{2.35cm}L{1.05cm}L{1.05cm}L{3.5cm}L{3.3cm}Y@{}}
\toprule
Community & Stages & Actors & Object of concern & Evidence artifact it defines & Seam with neighboring communities \\
\midrule
IPC & S1, S2, S5, S6 & R1, R5, R7 & The board as a manufactured article and the process that made it & Acceptance criteria, traceability records, chain-of-custody records, product data models & Lot and panel identifiers are not normatively related to device-attestation identifiers \\
SAE G-19 & S3, S6 & R3, R4, R7 & The purchased electronic part and its supplier & Authorized-source records, test reports under defined methods & Part-level and document-centric, with coverage that stops at the part and does not address the assembly \\
IPC and JEDEC joint & S5, S6 & R5, R7 & Moisture, handling, and process sensitivity of devices & Floor-life and dry-pack records, acoustic test methods & Written for process control, with records that are not required to resist falsification by their author \\
IEC TC65 & S4, S7 & R1, R6, R8 & The component as deployed in an industrial system & Component security requirements the asset owner can demand & The only community that binds design-time properties on the asset owner's behalf, while remaining silent on sourcing and disposal \\
ISO/IEC JTC1 SC27 & S1, S5, S7 & R1 & Cryptographic modules and evaluation methodology & Security levels, tested assertions, attack-potential ratings & Module-scoped and therefore not directly applicable to a board, for which no equivalent scale is defined \\
NIST & S1--S8 & R1, R4, R8 & Organizational and system-level risk management & Control catalogs, assessment results, sanitization and firmware-resiliency requirements, machine-readable catalogs~\cite{NIST2026OSCAL} & Supplies the container into which board-level evidence could be placed, but does not define board-level evidence \\
TCG, DMTF, and IETF & S4, S5, S7 & R5, R6, R8 & Device identity, measurement, and the attestation exchange & Platform certificates, device identities, measurement transports, attestation results & No normative linkage to design-release or build-record identifiers \\
W3C and GS1 & S3, S6, S8 & R3, R4, R7, R9 & Verifiable issuer statements and identified supply-chain events & Verifiable credentials, custody event data & No PCBA requirement invokes these formats or defines their binding to PCBA identity \\
OpenSSF and NIST SSDF & S1 & R1, R2 & Production of software artifacts and their provenance & Build provenance attestations, graded build requirements & No examined PCBA document normatively incorporates its build-provenance requirements \\
U.S. defense acquisition & S1--S8 & R1, R4, R8 & Trust in the supplier and criticality of the function & Contractual detection and avoidance systems, source restrictions, accredited suppliers & Makes obligations contractual rather than technical, while quantifiable assurance is pursued for microelectronics rather than assemblies~\cite{OUSD2026TAM} \\
\bottomrule
\end{tabularx}
\end{table*}


\subsubsection{Independent Validation Procedure} 

The crosswalk should be independently reproducible rather than accepted on the authority of this survey. Two raters should independently assess a random sample of at least 30 of the 100 released mappings, stratified across the standards families so that none is omitted. Each rater receives the clause text and the definitions in Tables~\ref{tab:controls} and~\ref{tab:evidence}, but not the original relationship assignment. 

Agreement should be reported as Cohen's $\kappa$ over Direct, Partial, Supporting, and Not applicable, with results reported separately by standards family because the families differ materially in prescriptiveness and scope. Disagreements should be adjudicated by a third reader against the clause text, with the adjudicated relationship and rationale retained in the released crosswalk. A value of $\kappa \geq 0.6$ per family is used here as the threshold for treating the mapping as sufficiently stable for assessment planning. Below that threshold, the crosswalk remains suitable for orientation but not for planning without additional review. Lower agreement concentrated in Supporting mappings should be reported separately rather than hidden in a pooled statistic. 

\subsubsection{Maintenance Protocol} Revalidation is triggered when a referenced clause is revised or withdrawn, a new document assumes part of its scope, a supplier, process, or design within the assessed scope changes, the required assurance level or mission profile changes, or a documented incident exposes an exposure not governed by the existing mapping. In the absence of one of these triggers, an annual review provides a scheduled check for version drift. 

A paper table is insufficient for maintaining this history. Each mapping therefore needs a machine-readable record containing at least the standards family, document revision, clause identifier, control category, bound actor, relationship strength, rationale, validation status, and supersession state. OSCAL already provides machine-readable structures for NIST control catalogs and assessments~\cite{NIST2026OSCAL}, whereas equivalent representations are not available across all of the SAE, IPC, and IEC documents used here. The released crosswalk records one row per mapping and explicitly marks the current mappings as not yet independently validated. 

\begin{table*}[!tb]
\centering
\caption{Validation and Maintenance Protocol for the Standards Crosswalk}
\label{tab:crosswalkval}
\footnotesize
\setlength{\tabcolsep}{4pt}
\renewcommand{\arraystretch}{1.13}
\begin{tabularx}{\textwidth}{@{}L{3.6cm}Y@{}}
\toprule
Element & Specification \\
\midrule
Artifact version & Crosswalk 1.0, pinned to the clause revisions cited in Section~\ref{sec:crosswalk}, September 2026 \\
Current status & Produced by one team without an independent rater, so no inter-rater agreement statistic is available \\
Sampling for validation & At least 30 of the 100 released clause mappings, stratified across the five standards families so that none is unsampled \\
Raters and blinding & Two independent raters with access only to clause text and the definitions in Tables~\ref{tab:controls} and~\ref{tab:evidence} \\
Agreement statistic & Cohen's $\kappa$ on Direct, Partial, Supporting, and Not applicable, reported per family rather than pooled \\
Acceptance threshold & $\kappa \geq 0.6$ per family for use in assessment planning, while values below this threshold support orientation only \\
Adjudication & A third reader resolves disagreements against clause text, with the rationale recorded in the released file \\
Revalidation triggers & Clause revision or withdrawal, assumption of part of the scope by a new document, supplier, process, or design change, assurance level change, or an incident exposing an ungoverned exposure \\
Scheduled review & Annual, between triggers \\
Machine-readable form & Released as one row per mapping with clause, version, bound actor, relationship strength, and validation status, with a rationale field to be completed at validation. OSCAL~\cite{NIST2026OSCAL} covers the NIST columns, but no equivalent representation is available for the SAE, IPC, or IEC columns \\
Deprecation rule & A mapping whose clause is withdrawn is retained with its version and marked superseded rather than deleted, so that earlier assessments remain interpretable \\
\bottomrule
\end{tabularx}
\end{table*}

\begin{figure*}[!hb] 
\centering 
\includegraphics[ width=.85\textwidth, keepaspectratio ]{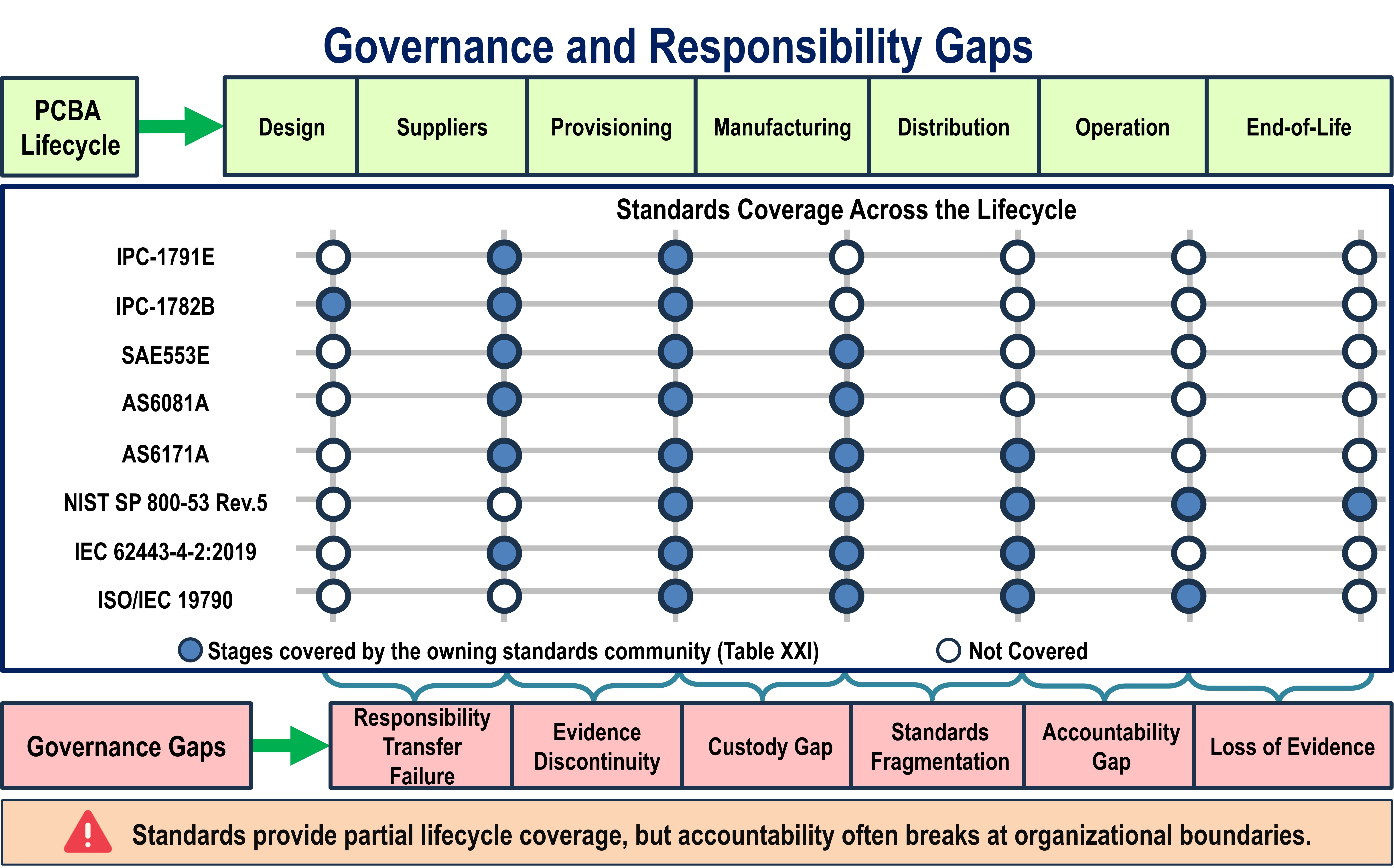}
\vspace{-0.5em}
\caption{Governance and responsibility gaps across the PCBA lifecycle. The examined standards provide partially overlapping coverage across lifecycle stages, leaving seams at organizational boundaries where responsibility, custody, accountability, and assurance evidence may fail to transfer continuously.}
\label{fig:governance_gaps} 
\vspace{-1.2em}
\end{figure*}

\subsection{Coverage Gaps in the Standards}\label{sec:stdgaps} 

Reading Table~\ref{tab:crosswalk} against the exposure classes of Table~\ref{tab:exposures} identifies six places where the examined documents provide no Direct relationship for the assurance claim required by the exposure, Fig.~\ref{fig:governance_gaps}. This subsection records only the normative gap, while the technical consequences and candidate mechanisms are treated in Sections~\ref{sec:mitigation} and~\ref{sec:inspection}. 

\textit{X2 toolchain and library integrity.} No examined PCBA clause directly binds R2 to provide provenance for an EDA tool, library, or third-party block, or requires an attested or reproducible transformation from the approved design release to fabrication data. SP~800-218, in-toto, SLSA, and reproducible-build mechanisms address related software-production concerns~\cite{Souppaya2022SP800218,TorresArias2019InToto,OpenSSF2023SLSA,Lamb2022Reproducible}, but none is invoked by a PCBA requirement in the crosswalk. Section~\ref{sec:toolchain} establishes the corresponding X2 exposure, and Section~\ref{sec:attest} treats the missing transformation binding. 

\textit{X1 design-release integrity.} The examined clauses govern configuration management and protection of design information, but none requires R1 to issue a signed, verifiable design-release statement that a downstream R5 or R8 can independently validate. Section~\ref{sec:attest} defines the required design-release binding. 

\textit{Security-oriented verification against approved design data.} C7 has Direct mappings for purchased-part verification and standardized part-level test methods, but no examined clause requires security verification of the assembled PCBA against an integrity-protected approved design reference. Section~\ref{sec:reference} develops the technical reference problem, while the standards result here is limited to the absence of such a requirement. 

\textit{Declared inspection coverage.} The examined acceptance and inspection clauses do not require the resulting evidence artifact to state what fraction of the assembly, nets, or reference features was within the effective scope of the method. Section~\ref{sec:hdi} establishes why this coverage declaration matters technically. 

\textit{X12 integrity of process and assurance records.} The examined quality and process requirements produce records such as material certificates, reflow profiles, floor-life records, inspection reports, and traceability data~\cite{IPC_JSTD001H,JEDEC_JSTD033D,IPC_6012F}. The crosswalk contains requirements governing their content and retention, but no Direct mapping requiring the producing organization to protect all such records against falsification by its own authorized personnel. 

\textit{X9 provenance beyond the immediate supplier.} AS5553E, AS6081A, IPC-1782B, IPC-1791E, and the NIST SR controls create sourcing, traceability, provenance, and flow-down obligations for R3, R4, R5, and R7. The obligations propagate through supplier relationships, but the examined clauses do not require a tier-$n$ evidence artifact that a tier-0 acquirer can verify independently of the intermediate parties. The distinction is therefore between transitive contractual obligation and transitive verifiable evidence, while Section~\ref{sec:ntier} develops the technical scalability problem. 

Three attestation-specific consequences can be read directly from these gaps. The crosswalk contains no requirement for a standardized signed design-release attestation, no requirement for an attested design-to-fabrication transformation, and no requirement for attestation of the provisioning station that establishes identities and secrets used in later device attestation. Their technical consequences are treated in Sections~\ref{sec:attest} and~\ref{sec:toolchain} and are not re-derived here. 

These gaps should be interpreted as limits of normative coverage, not as evidence that the corresponding controls are infeasible. NIST SP~800-161r1 and SP~800-53 Rev.~5 provide organizational control structures into which additional board-level evidence can be incorporated~\cite{Boyens2024SP800161,NIST80053r5}, while NIST IR~8517 supplies hardware-security failure scenarios that can support corresponding assurance claims~\cite{Mell2024IR8517}. Section~\ref{sec:open} uses the technical and normative results together to define the remaining research problems.

\section{Representative Lifecycle Assurance Cases}\label{sec:cases}
\begin{figure*}[!hb] 
\centering 
\includegraphics[ width=.80\textwidth, keepaspectratio ]{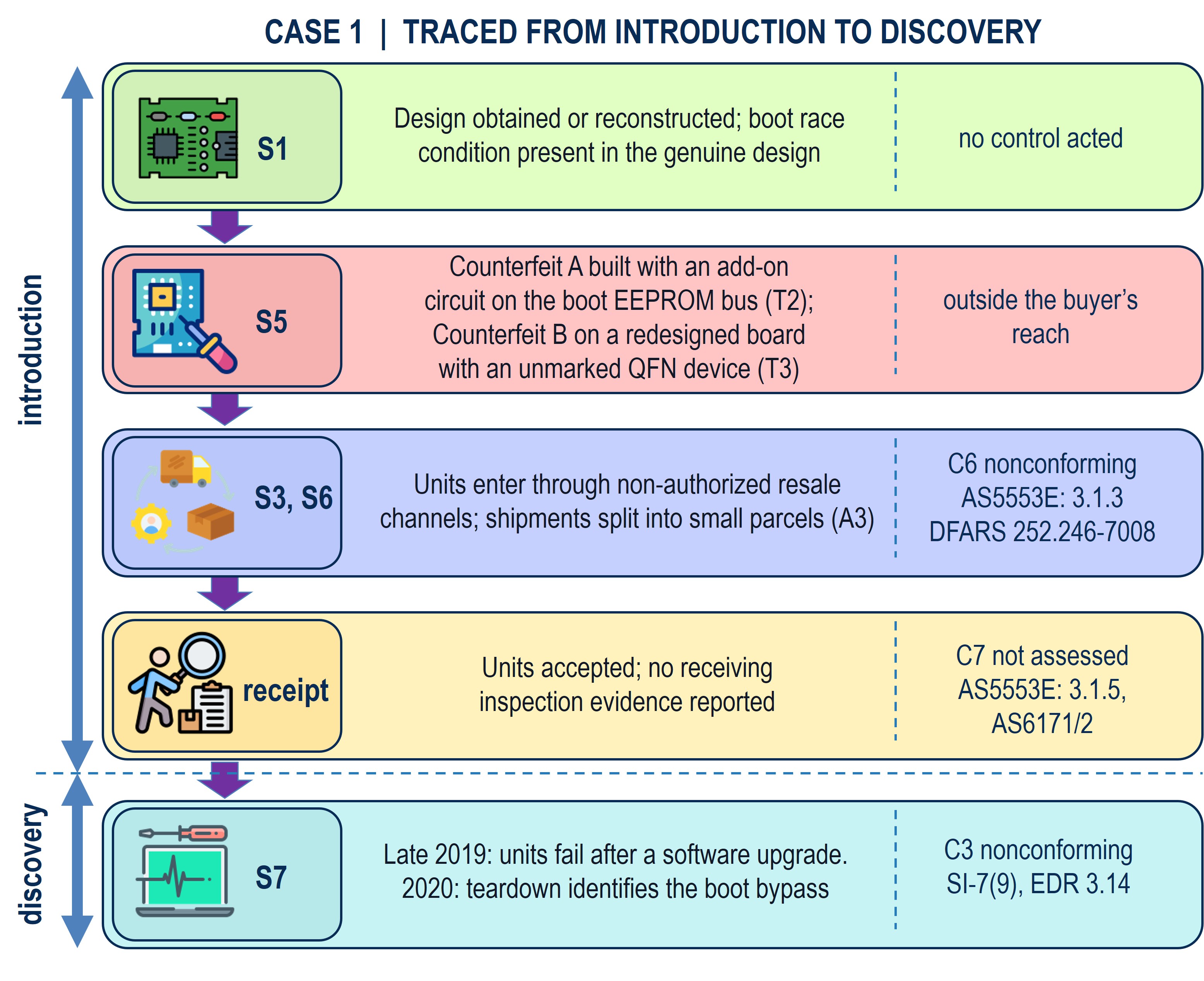}
\vspace{-0.5em}
\caption{Case~1 traced from introduction to discovery. The exposure entered at S1, at S5, and at S3 and S6, and was discovered at S7 by an operator who could not have prevented it. The right column gives the control concerned, the governing clause, and the resulting disposition.}
\label{fig:case1} 
\vspace{-1.2em}
\end{figure*}

Three documented incidents are traced end to end through the chain of Fig.~\ref{fig:chain}. They were chosen to cover different exposure classes, different consequence classes, and different kinds of evidence. A technical teardown with a parallel court record, an official investigation, and two operational incidents with independent forensic analysis. The analysis uses only public technical reports, government findings, and court records. Dispositions evaluate the reported practices against the current clauses of Table~\ref{tab:crosswalk} and, for reporting, AS6081A 3.4.9, to illustrate the method. They are not findings about the contractual or legal compliance of any organization at the time of the incident. Table~\ref{tab:cases} gives the three records, and Fig.~\ref{fig:case1} traces the first from introduction to discovery.

\subsection{Case 1: Counterfeit Network Switches}\label{sec:case1}
\textit{Evidence.} In late 2019 an information-technology company found that some Cisco Catalyst 2960-X switches stopped working after a software upgrade. F-Secure analyzed two suspected counterfeits against a genuine unit bought from an authorized distributor~\cite{Janushkevich2020FakeCisco}. The counterfeit units lacked the holographic label of the genuine unit. Counterfeit~A carried an add-on circuit, covered by resin and with its top marking erased, wired through vias to the bus of the boot EEPROM, and showed flux residue and rework around its flash memory. The board of Counterfeit~B had been redesigned to integrate the same function, replacing the EEPROM with an unmarked integrated circuit in a QFN package and changing the orientation and pinout of another component. In both units the added hardware intercepted the EEPROM signals and patched the authenticated application image as it was loaded, exploiting a time-of-check-to-time-of-use race condition in the boot code of the security processor, so that platform authentication was circumvented on every boot. The analysts found no additional backdoor functionality and concluded that the counterfeiters either had access to proprietary design documentation or invested heavily in replicating the board. A separate prosecution concerned a business that imported counterfeit Cisco-branded equipment assembled from older devices with pirated software and unauthorized components. Customs seized about 180 shipments between 2014 and 2022, while the business split shipments into smaller parcels sent to false addresses, sold the equipment through at least 19 companies and numerous online storefronts and reached U.S. military platforms, and generated more than US\$100 million in revenue~\cite{DOJ2024Aksoy}.

\textit{Chain.} The exposure entered at three stages. Relative to the counterfeiter, the design was obtained or reconstructed at S1 (X1, access A2 or A4). The boards were built at S5 (X8), with tier T2 applying to the add-on circuit and T3 to the redesigned board because redesigning and manufacturing a board requires multiple experts, sensitive knowledge, and production equipment. The boards then entered the buyer's supply through non-authorized resale channels at S3 and S6 (X9, access A3). A fourth exposure belonged to the genuine platform. The boot race condition was an S1 architecture exposure (X3) in the legitimate product, without which the add-on circuit would have had nothing to exploit. Discovery occurred at S7 and was triggered by a failure, not by inspection. The consequences were K3 for the bypassed authentication, K7 for the buyer and the brand, K5 for the reported malfunctions, and K1 for the weakened security posture of every deployment.

\textit{Responsible actors and dispositions.} R4 and R7 held entry, while R1 held responsibility for the boot weakness. Against the clauses of Table~\ref{tab:crosswalk}, the claim that equipment came from authorized sources is \emph{nonconforming} (C6, AS5553E 3.1.3 and, for defense contractors, DFARS 252.246-7008). The claim that received units were genuine is \emph{not assessed}, because no receiving evidence was reported, and it was later contradicted (C7, AS5553E 3.1.5, AS6171/2). The claim that units boot only authenticated software is \emph{nonconforming} for the counterfeit units (C3, SI-7(9), EDR~3.14). Per-unit platform certificates verified at receipt~\cite{TCG2024PlatformCert,Boyens2022SP180034} or a physical fingerprint such as a power-delivery signature~\cite{Mosavirik2022ScatterVerif} would have produced evidence before deployment. Neither was available, and Table~\ref{tab:attest} explains why the first of them stops short of the build.

\subsection{Case 2: Counterfeit Parts in U.S. Defense Systems}\label{sec:case2}
\textit{Evidence.} The Senate Armed Services Committee identified about 1,800 cases of suspect counterfeit electronic parts, involving more than one million parts, supplied by more than 650 companies~\cite{SASC2012Counterfeit}. Of the more than 100 cases traced through the supply chain, more than 70\% of the suspect parts were traced to China, and a single Shenzhen supplier provided about 84,000 suspect parts that reached assemblies for several aircraft and weapon systems. A witness described sidewalks covered with components harvested from electronic waste. Parts in electromagnetic interference filters for SH-60B helicopters changed hands five times before a subcontractor bought them, and neither the prime contractor nor the Department of Defense knew their origin. In one case a supplier chose a sample of 18 parts for testing, and once these passed, more than ten thousand chips were accepted without independent laboratory testing. Most cases went unreported, with only 271 reports submitted to the Government-Industry Data Exchange Program during 2009 and 2010. According to the Missile Defense Agency, failure of suspect devices in THAAD mission computers would likely have caused the missile to fail.

\textit{Chain.} The parts were introduced at S8 by harvesting (X13), entered sub-tier sourcing and distribution at S3 and S6 through brokers and independent distributors (X5, X9, access A4 then A3, capability T1 to T2 since remarking and resurfacing at scale require organization but little specialized equipment), were installed at S5, and were fielded at S7. Falsified traceability was the enabling exposure throughout (X12). The consequences were K5 from accumulated prior aging, K7 through fraud, and K6 in the assessment quoted above.

\textit{Responsible actors and dispositions.} R4 and R3 across several tiers. The traceability claim is \emph{nonconforming} because the ultimate source was unknown after five transfers (C6, AS5553E 3.1.3 and 3.1.7, AS6081A 3.4.3 and 3.4.5, SR-4 and SR-4(2)). The verification claim is \emph{nonconforming} because acceptance was based on a supplier-selected sample (C7, AS5553E 3.1.5, AS6081A 3.4.6, AS6171/1, SR-11(3)). The reporting claim is \emph{nonconforming} because cases were not reported (AS5553E 3.1.8, AS6081A 3.4.9). The end-of-life exposure lay outside the buyers' control, which is why controls at S3 and S6 must assume that harvested parts are present rather than treat them as an upstream failure. DFARS 252.246-7008 later made sourcing restrictions contractual for defense suppliers~\cite{DFARS2023_7008}. This case is the empirical basis for the $n$-tier provenance argument of Section~\ref{sec:ntier}, in which every actor discharged obligations that reached one hop, and the aggregate claim failed at five.

\subsection{Case 3: Firmware Bricking of Field Devices}\label{sec:case3}
\textit{Evidence.} In the December 2015 attack on Ukrainian distribution utilities, attackers with remote access to control networks uploaded custom malicious firmware to serial-to-Ethernet converters at substations, rendering them inoperable and unrecoverable so that operators could not send remote commands to re-close breakers~\cite{Lee2016Ukraine}. On 24 February 2022, attackers entered the management segment of the KA-SAT satellite network through a misconfigured VPN appliance and issued commands that disabled tens of thousands of user modems, which also cut remote monitoring and control of about 5,800 wind turbines~\cite{Viasat2022KASAT}. Independent analysts subsequently identified a wiper for MIPS-based modems consistent with the attack~\cite{GuerreroSaade2022AcidRain}.

\textit{Chain.} Exploitation occurred at S7 through remote infrastructure access (A1) by highly resourced actors (T3), against exposure class X10. The enabling exposures were introduced earlier and belong to S1. In Ukraine, the converters accepted attacker-built firmware through their update function. In the KA-SAT case, restoring the modems required on-site servicing or replacement because no protected remote recovery path existed. The consequences were K4 at scale and K6 through the loss of remote control of generation assets.

\textit{Responsible actors and dispositions.} R1 for firmware authentication and recovery, R8 for management-network access. The claim that field devices accept only authenticated firmware is \emph{nonconforming} for the Ukrainian converters (C3, SI-7(15), CM-14, and C8, EDR~3.10 RE(1)). The claim that devices can return to a known-good state without on-site service or replacement is \emph{nonconforming} in both incidents (C8, SP~800-193~\cite{Regenscheid2018SP800193}). Both incidents show why disruptive sabotage is a board-level concern even when the access is entirely remote: the device that must refuse unauthenticated firmware and preserve a recovery image is the PCBA and its root of trust, and that capability is decided at S1.

\subsection{Cross-Case Findings}
Four findings hold across the three cases and support F2, F5, and F6 of Section~\ref{sec:synthesis}.

\textit{The stage of introduction differed from the stage of discovery in every case.} Classification by point of discovery would have assigned responsibility to operators and buyers who could not have prevented the exposure.

\textit{Discovery rarely came from planned inspection.} Cases~1 and~3 surfaced through operational failures, and Case~2 through a combination of testing, failures, and investigation. This is a sharp contrast with the 43 corpus works on inspection and test.

\textit{The decisive missing evidence was documentary and cryptographic, not physical.} Provenance records in Cases~1 and~2 and firmware authentication and recovery in Case~3. All of it must be created before an incident and by an actor other than the one who needed it.

\textit{The preventive controls were cheaper than the detective ones.} Authorized sourcing and authenticated firmware require little capability to operate. Detecting the Case~1 counterfeits after entry would have required tomography or electrical fingerprinting against a trusted reference, which Section~\ref{sec:reference} shows was not available. For most of the failed controls a governing clause already exists, so the gaps lay in evidence and enforcement rather than in requirements, with the exception of board-level verification against design data (Section~\ref{sec:stdgaps}).

\begin{table*}[!tb]
\centering
\caption{Chain Records for Three Documented Incidents}
\label{tab:cases}
\footnotesize
\setlength{\tabcolsep}{3.5pt}
\renewcommand{\arraystretch}{1.12}
\begin{tabularx}{\textwidth}{@{}L{2.35cm}YYY@{}}
\toprule
Element & Case 1, counterfeit network switches & Case 2, counterfeit parts in defense systems & Case 3, firmware bricking of field devices \\
\midrule
Sources & Technical analysis~\cite{Janushkevich2020FakeCisco}, court record of a separate counterfeit business~\cite{DOJ2024Aksoy} & Senate committee investigation~\cite{SASC2012Counterfeit} & Utility attack analysis~\cite{Lee2016Ukraine}, operator and independent analyst reports~\cite{Viasat2022KASAT,GuerreroSaade2022AcidRain} \\
Assurance claims & Equipment comes from authorized sources; received units are genuine; units boot only authenticated software & Parts are traceable to authorized sources; parts are verified before acceptance; suspect parts are reported & Devices accept only authenticated firmware; devices recover to a known-good state \\
Exposure classes & X1 design data, X8 structure, X9 custody, X3 boot race in the genuine design & X13 harvesting, X5 components, X9 custody, X12 records & X10 update path, X3 absent recovery \\
Stage of introduction & S1 and S5 by the counterfeiter, S3 and S6 at entry, S1 for the boot race & S8 harvesting, S3 and S6 brokering, S5 installation & S1 unauthenticated update and no protected recovery \\
Stage of discovery & S7, failure after a software upgrade & S5 to S7, testing, failures, and investigation & S7, immediate loss of service \\
Access and tier & A2 or A4 for design recovery and A3 for entry, with T2 for the add-on circuit and T3 for board redesign & A4 and A3 access with T1 to T2 & A1 and T3 \\
Consequences & K3 authentication bypass, K7 fraud, K5 malfunction, K1 weakened posture & K5 aging, K7 fraud, K6 assessed mission impact & K4 at scale, K6 loss of remote control of generation \\
Responsible actors & R4 and R7 for entry, R1 for the boot weakness & R4 and R3 across several tiers & R1 for firmware authentication and recovery, R8 for management access \\
Failed or absent controls & C6 authorized sourcing, C7 receiving inspection, C3 boot integrity & C6 sourcing and traceability, C7 independent verification, reporting & C3 firmware authentication, C8 recovery \\
Governing clauses & AS5553E 3.1.3 and 3.1.5, AS6171/2, DFARS 252.246-7008, SI-7(9), EDR~3.14 & AS5553E 3.1.3, 3.1.5, 3.1.7, 3.1.8, AS6081A 3.4.3, 3.4.5, 3.4.6, 3.4.9, AS6171/1, SR-4(2), SR-11(3) & SI-7(15), CM-14, EDR~3.10 RE(1), SP~800-193 \\
Available evidence & Board imaging, bus captures, boot logs, customs seizure records & Test reports, transfer records, a small number of exchange reports & Incident forensics, recovered malware samples \\
Missing evidence & Authorized-source records, receiving inspection records, per-unit hardware attestation & Ultimate-source records, independent test results, timely reports & Device-side firmware authentication records, recovery images \\
Dispositions & Sourcing is nonconforming, authenticity was not assessed at receipt, and boot integrity is nonconforming for the counterfeit units & Traceability, verification, and reporting are nonconforming & Firmware authentication nonconforming in Ukraine, while recovery is nonconforming in both incidents \\
\bottomrule
\end{tabularx}
\end{table*}

\section{Open Problems and Research Directions}
\label{sec:open} 

Sections~\ref{sec:model}--\ref{sec:cases} instantiate the analytical chain of Fig.~\ref{fig:chain} from lifecycle stage through exposure, attack mechanism, consequence, responsible actor, control, verification evidence, and residual gap. The open problems below are derived from the final step of that chain rather than introduced as an additional taxonomy. 

An issue is elevated to an open problem when the preceding analysis establishes a persistent residual exposure, incomplete lifecycle binding, insufficient verification coverage or evidence maturity, lack of comparable evaluation data, an organizational or standards handoff at which assurance evidence ceases to compose, a documented operational consequence, or a recurring gap across multiple stages, controls, actors, or evidence types. OP1--OP6 therefore synthesize results already established in Sections~\ref{sec:intro}--\ref{sec:cases}. They do not add lifecycle stages, exposure classes, control categories, or evidence grades. 

The open-problem selection is also distinct from the lifecycle prioritization of Fig.~\ref{fig:salience}. The salience index ranks lifecycle stages using the criteria of Section~\ref{sec:salience}, while OP1--OP6 identify residual assurance problems that cut across those stages. The six problems are grouped into five assurance domains, and their identifiers are retained for traceability to the preceding analysis. 

\begin{table*}[t] 
\centering 
\caption{Derivation of the Open Problems from Sections I--IX} 
\label{tab:open_problem_derivation} 
\scriptsize 
\setlength{\tabcolsep}{3.5pt} 
\renewcommand{\arraystretch}{1.08} 
\begin{tabularx}{\textwidth}{
>{\raggedright\arraybackslash}p{0.145\textwidth} 
>{\raggedright\arraybackslash}p{0.205\textwidth} 
>{\raggedright\arraybackslash}X 
>{\raggedright\arraybackslash}p{0.205\textwidth}} 
\toprule 
\textbf{Open Problem} & \textbf{Antecedents in Sections I--IX} & \textbf{Residual Evidence} & \textbf{Research Objective} \\ 
\midrule 
\textbf{OP1 Physical verification} & X8, C7, Sections VI-B--VI-D, and Tables XII, XVI & Coverage is incompletely quantified, verification depends on an integrity-protected reference, and no delivered-board security acceptance method is available & Coverage-aware, trusted-reference physical verification \\

\textbf{OP2 Trusted design chain} & X1, X2, X3, X6, with C1--C3 and Sections IV-A, IV-D, V-B & Incomplete binding from approved release through EDA/CAM and provisioning & Verifiable design-to-provisioned-device chain \\ 

\textbf{OP3 Continuous assurance} & X10 and X11, with C8, Sections IV-G and V-E, and Table XII & Bounded runtime observability, maintenance-state ambiguity, and no per-unit evidence of recovery & Evidence-bearing runtime detection and recovery \\ 

\textbf{OP4 Scalable provenance} & X5, X9, X12, X13, with C6, Section V-D, and Table XIV & Predominantly adjacent-party or enrollment-to-verification assurance, with physical identity changes at transformation points & Transitive provenance with physical re-anchoring \\ 

\textbf{OP5 Lifecycle attestation} & C3, Section V-B, Table XIII, Fig.~\ref{fig:attest}, and Section VIII & Stage-level evidence does not compose across artifact, actor, and custody transitions & Composable lifecycle assurance evidence \\ 

\textbf{OP6 Evidence integration} & X12, Sections VI-E and VIII-D, and evidence grades & Heterogeneous assurance records, incomplete shared datasets, and crosswalk maintenance burden & Bounded automation subordinate to deterministic verification and accountable review \\ 
\bottomrule 
\end{tabularx} 
\end{table*} 

Table~\ref{tab:open_problem_derivation} is a traceability summary rather than a second statement of the underlying evidence. The technical and empirical bases remain in the referenced sections and tables. The discussion below therefore concentrates on the unresolved assurance claim, the research question it creates, and the evidence required to close it. 

\subsection{Physical Hardware Assurance} 
\label{sec:problems-physicalHWAssurance} 

\textbf{OP1: Physical Verification Coverage and Trusted Reference} 

\textbf{Established finding.} 
Section~\ref{sec:inspection} establishes that physical-verification evidence is bounded by geometric, electrical, and reference coverage, and that these bounds become more restrictive on multilayer and high-density assemblies. Section~\ref{sec:reference} separately establishes that comparative verification requires an integrity-protected expected state. Table~\ref{tab:controlmap} therefore retains both coverage and reference integrity as residual exposures for X8. 

\textbf{Residual gap.} 
Existing detection results do not provide a reproducible assembly-level statement of what fraction of a delivered PCBA has been verified against a trustworthy reference. High performance within an enrolled, monitored, or imaged region cannot be generalized to structures outside that region, and verification against an unauthenticated reference cannot establish conformance to approved design intent. The problem is therefore not simply detector accuracy, but the absence of a bounded acceptance claim that states both coverage and reference provenance. 

\textbf{Research question.} 
How can a verifier make a bounded and reproducible claim about what portion of a delivered PCBA has been physically and electrically verified against an integrity-protected reference, while explicitly identifying what remains outside the assurance claim? 

\begin{figure*}[!htb] 
\centering 
\includegraphics[ width=.75\textwidth, keepaspectratio ]{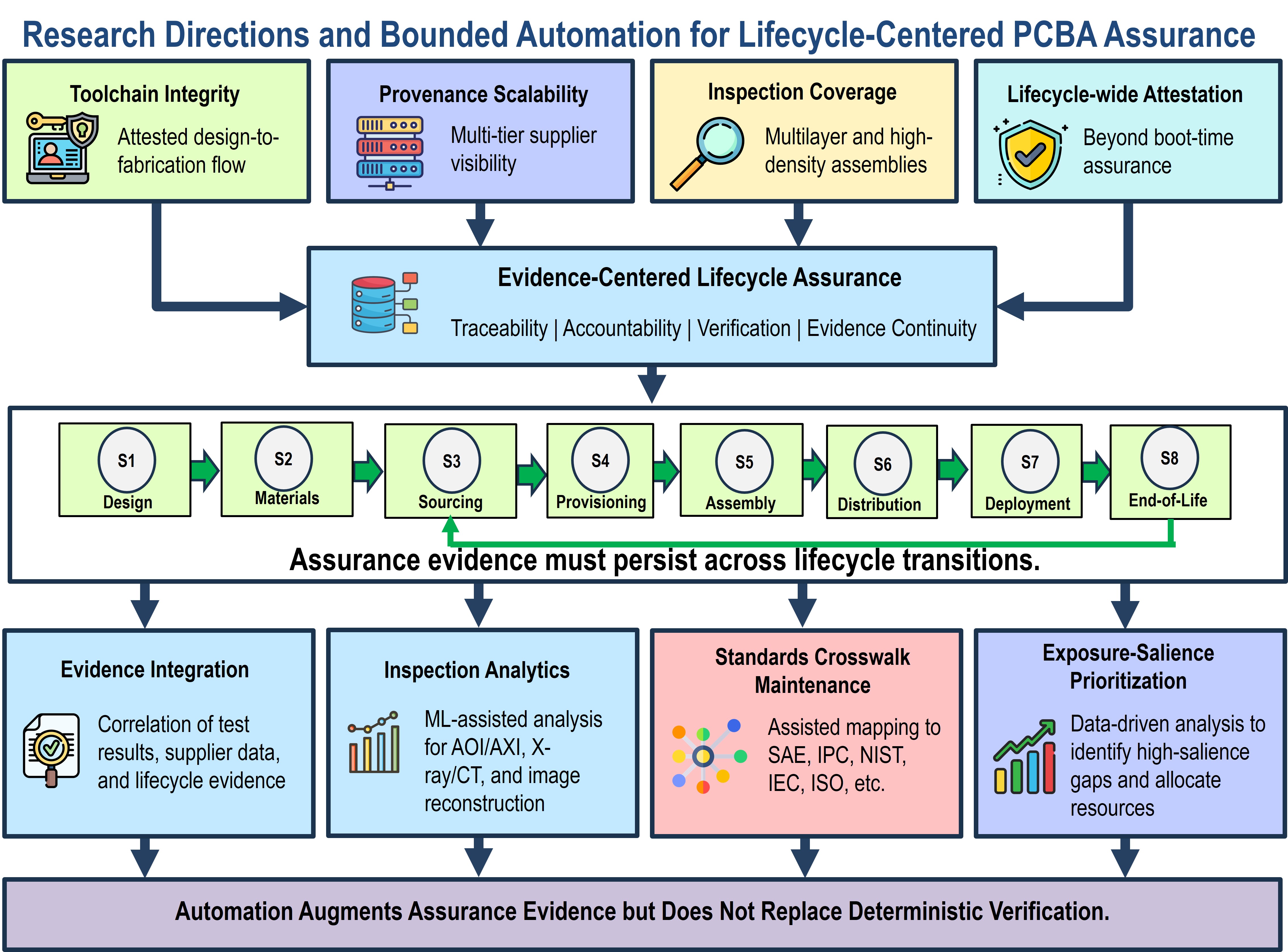}
\vspace{-0.5em}
\caption{Research directions for lifecycle-centered PCBA assurance. Work on toolchain integrity, provenance, inspection coverage, and attestation feeds evidence-centered lifecycle assurance, in which bounded automation supports but does not replace deterministic verification.}
\label{fig:research_direction} 
\vspace{-1.2em}
\end{figure*}

\textbf{Research and evaluation direction.} The target is a coverage-aware physical-verification record. It should bind the result to the applicable unit or lot and approved design revision, report geometric, electrical, and reference coverage separately, identify verified and unverified structures, state which exposure classes the evidence addresses, and retain the measurement and acceptance evidence needed for independent review, as illustrated in Fig.~\ref{fig:research_direction}. Evaluation should use representative board classes and deliberate modifications, include changes both inside and outside nominal coverage, and report false-positive and false-negative behavior together with the declared coverage. Shared datasets that bind authenticated design artifacts to corresponding physical measurements are needed to make such results comparable. 

The research objective is therefore not universal detection, but a reproducible statement of \emph{what was verified, against which authenticated reference, with what coverage, and what remains outside the claim}.

\subsection{Firmware, EDA, Provisioning, and Toolchain Assurance} 
\label{sec:problems-FW_EDA_LLM} 

\textbf{OP2: Trusted Design, EDA/CAM, and Provisioning Chain} 

\textbf{Established finding.} 
Sections~\ref{sec:s1} and~\ref{sec:s4} establish that product-wide exposures can be introduced before conventional board inspection, while Section~\ref{sec:attest} identifies incomplete bindings between approved design release, EDA/CAM transformation, and provisioning. The standards analysis in Section~\ref{sec:stdgaps} finds corresponding gaps in normative coverage. 

\textbf{Residual gap.} 
A later verifier cannot currently establish from a continuous evidence chain that a provisioned physical device resulted from the approved design inputs and authorized transformations. In particular, the chain lacks a standardized signed design-release attestation, attestation of the transformation from release to fabrication data, and attestation of the provisioning station that establishes identities and secrets subsequently relied upon by device attestation. The technical consequences of those missing bindings are developed in Sections~\ref{sec:toolchain} and~\ref{sec:attest} and are not repeated here. 

Generative design and firmware assistance belongs within this same X2 toolchain problem when it creates or modifies engineering artifacts. Such outputs remain subject to the deterministic design, simulation, synthesis, electrical-verification, testing, provenance, and accountable-review mechanisms applicable to any other toolchain component. This role is distinct from OP6, where a model may assist with interpretation of assurance evidence rather than production of the engineering artifact itself. 

\textbf{Research question.} 
How can approved design intent, tool and library state, EDA/CAM transformations, programmable content, and provisioning operations be linked into evidence that a later verifier can independently validate for a delivered device? 

\textbf{Research and evaluation direction.} 
The research target is a verifiable design-to-provisioned-device chain. It should: 
\begin{itemize} 
    \item bind an approved design release to an immutable or signed release identifier, 
    \item bind each material EDA/CAM transformation to its input and output artifacts, 
    \item associate fabrication and production evidence with the resulting physical assembly, 
    \item bind approved firmware and programmable content to the provisioned unit, and 
    \item record provisioning-station identity and state together with the per-unit identity, lifecycle state, and lock-state evidence it establishes. 
\end{itemize} 

Each transition should identify the input, responsible actor, transformation, output, and verification evidence. Evaluation should exercise legitimate engineering changes as well as incorrect, unauthorized, or mismatched transformations and provisioning states. The success criterion is independently reproducible continuity from approved design intent to the provisioned physical device, not merely provenance for individual files.

\subsection{Runtime Monitoring and Continuous Assurance} 
\label{sec:problems-RuntimeMonitoring} 

\textbf{OP3: Runtime Monitoring and Continuous Assurance} 

\textbf{Established finding.} 
Sections~\ref{sec:s7} and~\ref{sec:c8c9} establish a mismatch between the extensive literature on attacks against fielded boards and the smaller evidence base for C8 runtime controls. Table~\ref{tab:controlmap} further identifies a per-unit recovery-evidence gap. The incident analysis in Section~\ref{sec:cases} shows that compromise may be discovered through operational failure rather than planned assurance activity.

\textbf{Residual gap.} 
Acceptance testing and attestation are principally point-in-time claims. Runtime controls extend assurance over time, but only for the firmware states, configurations, physical observables, events, or behaviors they were designed to observe. A continuous-assurance claim must therefore remain bounded by the actual monitored state and must distinguish compromise from environmental variation, authorized maintenance, and legitimate updates. Recovery is likewise incomplete as an assurance claim unless evidence demonstrates that the affected unit returned to its defined known-good state. 

\textbf{Research question.} 
How can lifecycle assurance be extended from point-in-time evidence to bounded operational evidence without treating every state change as compromise or equating the monitored state with the complete device? 

\textbf{Research and evaluation direction.} 
A continuous-assurance mechanism should implement an explicit evidence chain: 
\begin{center} 
baseline $\rightarrow$ monitor $\rightarrow$ detect $\rightarrow$ attribute $\rightarrow$ record $\rightarrow$ respond $\rightarrow$ recover. 
\end{center} 

The baseline must define both the expected state and the actual monitoring scope. Detection must expose its coverage and uncertainty. Attribution must distinguish authorized change from unexplained change and link observations to the applicable configuration, maintenance event, update, or exposure. Response and recovery should produce per-unit evidence that a specified known-good state was restored. 

Evaluation should measure detection coverage, false alarms under benign variation, differentiation of authorized maintenance from unexplained changes, attribution quality, evidence retention, and demonstrated recovery. The objective is continuous and auditable assurance over an explicitly bounded monitored state rather than continuous observation of everything.

\subsection{Supply-Chain Provenance and Custody} 
\label{sec:problems-SupplyChainProvenance} 

\textbf{OP4: Scalable Physical Provenance} 

\textbf{Established finding.} 
Section~\ref{sec:ntier} establishes that current provenance mechanisms primarily provide adjacent-party, organization-local, or enrollment-to-verification assurance. Section~\ref{sec:respalign} shows the corresponding standards distinction: contractual requirements can propagate through supplier flow-down without producing a transitive evidence artifact that a tier-0 acquirer can independently verify. 

\textbf{Residual gap.} No existing provenance approach in the surveyed literature simultaneously provides transitive evidence across supplier tiers, a trustworthy binding between records and physical objects, and continuity when the object changes through manufacturing, integration, repair, replacement, or disposition. The unresolved claim is therefore end-to-end provenance across both organizational and physical transformations. 

\textbf{Research question.} How can provenance remain independently verifiable across supplier tiers and custody transfers while remaining bound to an object whose physical identity changes during assembly, repair, replacement, decommissioning, or recovery? 

\textbf{Research and evaluation direction.} A scalable scheme should combine: 
\begin{enumerate} 
    \item transitive claims that a downstream relying party can verify without a direct relationship with every upstream supplier, 
    \item interoperable event semantics and identifiers across organizational boundaries, 
    \item physical binding between documentary claims and the object they describe, and 
    \item deliberate identity re-anchoring whenever transformation makes the previous physical identity insufficient. 
\end{enumerate} 

Evaluation should exercise multi-tier sourcing, custody transfer, substitution, omitted and conflicting records, legitimate repair and replacement, supplier exit, physical re-anchoring, disposal, and harvested-part re-entry. The target is not an immutable documentary history by itself, but a provenance chain in which claims remain connected to independently verifiable physical evidence.

\subsection{Standards, Governance, and Evidence Infrastructure} 
\label{sec:problems-StandardGovernanceEvidanceStructure} 

The preceding problems concern different assurance objects, but they share one structural property: evidence is produced by different actors about artifacts whose identities, forms, and custodians change. Sections~\ref{sec:attest}, \ref{sec:ntier}, and~\ref{sec:standards} establish that locally valid evidence does not automatically compose across those transitions. OP5 addresses the composition of assurance statements across the lifecycle, while OP6 addresses the integration and interpretation of the heterogeneous evidence used to evaluate those statements. 

\textbf{OP5: Lifecycle-Wide Attestation} 

\textbf{Established finding.} 
Section~\ref{sec:attest} establishes the lifecycle-attestation problem directly, and Section~\ref{sec:standards} identifies the associated responsibility and standards boundaries. Existing mechanisms provide useful stage-level evidence, but the lifecycle contains incomplete bindings among design release, transformation, manufacturing, provisioning, custody, operation, maintenance, and disposition. 

\textbf{Residual gap.} 
Individually valid attestations do not constitute a lifecycle attestation. Assurance continuity is lost when the assured artifact changes form or responsible organization unless the relationship between the predecessor and successor artifact is explicitly established. The unresolved problem is therefore composition: how to preserve or deliberately re-establish the identity and evidentiary relationship of the assured object across physical and organizational transformations. 

\textbf{Research question.} 
How can independently verifiable stage-level evidence be composed into a lifecycle assurance claim when no actor observes the entire lifecycle and the identity of the assured artifact changes at physical and organizational transitions? 

\textbf{Research and evaluation direction.} 
Lifecycle attestation should define a common composition rule for stage-level evidence. At every transition, the evidence chain should either demonstrate continuity or record an explicit re-anchoring from the predecessor artifact to its successor. The resulting claim should preserve: 
\begin{itemize} 
    \item artifact identity and version, 
    \item responsible actor and attester, 
    \item input and output relationship at transformations, 
    \item applicable physical or cryptographic binding, 
    \item scope and evidence type, 
    \item authorized changes and maintenance events, and 
    \item any link for which evidence is absent, partial, or no longer valid. 
\end{itemize} 

Evaluation should deliberately break, reorder, omit, duplicate, or substitute lifecycle links as well as exercise legitimate transformations. A verifier should detect where continuity fails without treating valid evidence from unaffected stages as invalid. The target is composable assurance evidence across transformations, not simply a larger number of isolated attestations. 

\textbf{OP6: Evidence Integration and Bounded Automation} 

\textbf{Established finding.} 
Sections~\ref{sec:datasets}, \ref{sec:communities}, and~\ref{sec:crosswalkval} establish an evidence-integration problem spanning heterogeneous artifact types, incomplete shared datasets, multiple evidence formats and identifiers, and a standards crosswalk that itself requires validation and maintenance. X12 therefore applies to the assurance record as well as to supplier and process records. 

\textbf{Residual gap.} 
The lifecycle evidence needed to assess a PCBA does not arrive in one schema or at one assurance level. Correlation is necessary, but probabilistic interpretation cannot replace operations that admit deterministic verification. Hash and signature verification, schema validation, exact identifier matching, artifact differencing, rule evaluation, and cryptographic attestation verification should remain authoritative where applicable. The unresolved problem is how to combine such deterministic results with heterogeneous documentary and natural-language evidence without losing provenance, scope, uncertainty, or accountable decision authority. 

\textbf{Research question.} 
How can heterogeneous lifecycle evidence be integrated and partially automated without allowing probabilistic interpretation to replace deterministic verification or accountable assurance decisions? 

\textbf{Research and evaluation direction.} 
A suitable architecture should preserve the ordering 
\begin{center} 
deterministic verification $\rightarrow$ grounded interpretation $\rightarrow$ accountable human decision. 
\end{center} 

Deterministic mechanisms should establish exact relationships whenever the task admits them. Bounded automation may then assist with evidence extraction, terminology normalization, candidate record association, missing-evidence detection, cross-referencing, rationale drafting, and crosswalk maintenance. Any model-supported finding should retain the source artifact and location, extracted evidence, inference, uncertainty, contradictory or missing evidence, and verification still required. 

Evaluation should compare automation against a deterministic baseline wherever one exists and should report source-attribution accuracy separately from task-level accuracy. Test sets should include legitimate engineering changes, missing and contradictory records, misleading supplier evidence, incompatible identifiers and formats, and adversarial content. Negative results demonstrating that a task should remain deterministic are valid and useful outcomes. 

Language models are one candidate implementation mechanism for this bounded interpretation layer and are examined separately in Section~\ref{sec:llm}. They are not themselves an assurance authority. 

\textbf{Synthesis} 

The six open problems identify where the analytical chain remains incomplete after currently available controls act. OP1 requires bounded physical-verification claims. OP2 requires continuity from approved design intent to the provisioned device. OP3 requires evidence-bearing assurance during operation and recovery. OP4 requires provenance that survives supplier and physical transformations. OP5 requires composition of stage-level evidence into a lifecycle claim. OP6 requires disciplined integration of heterogeneous assurance evidence. 

The common research objective is not to eliminate uncertainty by assertion, but to make the boundary of every assurance claim explicit and to preserve verifiable evidence as the artifact, custodian, responsible actor, and applicable requirement change across the lifecycle.

\subsection{Large Language Models as an Evidence-Integration Aid} 
\label{sec:llm} 

OP6 defines evidence integration as the open problem and bounded automation as a research direction. Language-model assistance is considered here only as one possible implementation mechanism for tasks whose bottleneck is interpretation or organization of heterogeneous evidence. It does not define another open problem, replace deterministic verification, or hold authority to issue an assurance disposition. 

\subsubsection{Candidate Role for Language-Model Assistance} 

Potentially suitable tasks are those involving natural-language or weakly structured evidence, including extracting claims and identifiers from supplier and assessment documents, normalizing terminology across actors and standards communities, proposing candidate associations between evidence and assurance claims, identifying potentially missing or contradictory records, drafting source-linked rationale, organizing heterogeneous records, and assisting with maintenance of the standards crosswalk. 

These are candidate assistance tasks rather than validated assurance capabilities. Any proposed association remains an inference until the relevant artifact, identifier, lifecycle stage, requirement, relationship strength, scope, and evidence type have been independently checked. 

The motivation for examining such assistance follows from the integration limitations already established in Sections~\ref{sec:datasets}, \ref{sec:communities}, and~\ref{sec:crosswalkval}. It does not follow from general language-model capability. Reported results on schematic generation, test-procedure generation, or board-image analysis concern different tasks and therefore cannot establish performance on lifecycle evidence integration~\cite{Qiu2026HWEBench,Lidback2025PCBTest,Sun2026UniPCB}. 

Table~\ref{tab:llmtasks} consequently treats each candidate task separately and specifies its grounding artifacts, dominant failure mode, safeguard, and evaluation metric. 

\subsubsection{Where Deterministic Automation Is Preferable} 

Tasks that admit exact, reproducible, or rule-based verification should remain deterministic. Examples include file and hash comparison, digital-signature verification, netlist and BOM differencing, schema validation, exact identifier matching, known-clause lookup, required-field checking, rule and acceptance-criteria evaluation, and cryptographic attestation verification. 

The governing rule is: 

\begin{quote} 
If a task can be performed deterministically with equivalent or stronger assurance, the deterministic mechanism remains authoritative. 
\end{quote} 

A model may organize or explain the output of such a mechanism but should not probabilistically reproduce it. The intended workflow is therefore 

\begin{center} 
deterministic tool $\rightarrow$ grounded interpretation $\rightarrow$ accountable human verification. 
\end{center} 

The first step establishes reproducible technical evidence where exact verification is possible. The second associates heterogeneous evidence with candidate claims while retaining provenance and uncertainty. The third determines whether the evidence is sufficient for the applicable requirement, scope, and disposition.

\subsubsection{Safeguards and Evidence Requirements} 

Every model-supported finding should retain: 
\begin{itemize} 
    \item the source artifact and relevant location, 
    \item the physical or digital object to which the evidence refers, 
    \item the applicable lifecycle stage and assurance claim, 
    \item the evidence directly extracted or deterministically established, 
    \item the inference drawn from that evidence, 
    \item uncertainty, contradictory evidence, and missing evidence, and 
    \item the deterministic or human verification required before acceptance. 
\end{itemize} 

Evidence, inference, and recommendation should remain distinct. A supplier statement is evidence that the supplier made that statement, but it is not by itself technical evidence that the corresponding physical object is authentic. 

Externally authored and supplier-supplied material should be treated as untrusted evidence input rather than as instructions. Retrieved content must not be allowed to alter the assessment task, suppress contrary evidence, broaden access privileges, or change the applicable assurance claim. This requirement is relevant because indirect prompt injection has been demonstrated in systems that consume untrusted external content~\cite{Greshake2023Injection}. Retrieval can ground interpretation in authoritative engineering artifacts~\cite{Lewis2020RAG}, but exact discrepancy detection should remain deterministic where possible. 

Access to design and assurance artifacts should follow least-privilege and need-to-know constraints. Where model-assisted processing enters an assessment workflow, the applicable task instructions, accessed evidence, deterministic results, model outputs, reviewer corrections, rationale, decisions, and dispositions should be retained for audit. 

Model output must not independently become an authenticity determination, conformity finding, inspection-coverage claim, supplier nonconformance, assessment disposition, or product acceptance or rejection decision. Accountable engineering or assessment review remains the authority. 

These safeguards map back to existing exposure classes rather than creating an additional one. Unsupported model output entering an assurance record is an X12 record-integrity problem~\cite{Ji2023Hallucination}. A model incorporated into engineering production becomes an X2 toolchain component, including where poisoned training data can affect generated hardware artifacts~\cite{Mankali2025RTLBreaker}. Model access to controlled design information can create an X1 confidentiality exposure.

\subsubsection{Evaluation Protocol} 

Evaluation should target the specific evidence-processing task rather than general model capability. At minimum it should separately measure: 
\begin{itemize} 
    \item correct evidence identification, 
    \item correct source, object, revision, and identifier attribution, 
    \item support of the inference by the cited evidence, 
    \item contradictory-evidence detection, 
    \item missing-evidence detection, 
    \item unsupported-claim or fabrication rate, 
    \item reviewer correction and disagreement, and 
    \item review time or workload. 
\end{itemize} 

Test sets should contain legitimate engineering changes and benign lifecycle variation, deliberately withheld evidence, conflicting records, forged or misleading supplier documents, incorrect requirement associations, altered identifiers, incompatible formats, and adversarial instructions embedded in retrieved content. 

Every task admitting an exact or rule-based method should include that method as a baseline. Citation and source-attribution accuracy should be reported separately from final task accuracy because a correct conclusion supported by the wrong artifact is unusable assurance evidence. Where deterministic processing provides equivalent results with stronger reproducibility, the task should remain deterministic. 

A negative result showing that a proposed model-assisted task should remain deterministic is therefore a useful research outcome. 

Under this framing, language models are candidate evidence-integration aids. Their outputs remain subordinate to source evidence, deterministic verification, stated uncertainty, and accountable human review. 


\begin{table*}[!t] 
\centering 
\caption{Candidate LLM-Assisted Assurance Tasks, Open-Problem Linkages, Safeguards, and Evaluation Metrics} 
\label{tab:llmtasks} 
\footnotesize 
\setlength{\tabcolsep}{3pt} 
\renewcommand{\arraystretch}{1.15} 
\begin{tabularx}{\textwidth}{ 
>{\raggedright\arraybackslash}p{2.2cm} 
>{\raggedright\arraybackslash}p{1.6cm} 
>{\raggedright\arraybackslash}X 
>{\raggedright\arraybackslash}X 
>{\raggedright\arraybackslash}X 
>{\raggedright\arraybackslash}X} 
\toprule 
\textbf{Candidate Task} & \textbf{Open-Problem Linkage} & \textbf{Grounding Artifacts} & \textbf{Dominant Failure Mode} & \textbf{Safeguard} & \textbf{Evaluation Metric} \\ 
\midrule 
Design-artifact consistency review & \textbf{OP2 / OP6} & Approved schematic, netlist, layout, Gerber or IPC-2581 data, BOM, firmware manifests, and deterministic difference reports & Invented nets, parts, or discrepancies, as well as authorized changes incorrectly treated as malicious & Perform file, hash, netlist, and BOM comparisons deterministically, restrict retrieval to the approved release, and use the model only to organize verified differences & Precision and recall by discrepancy class, false-alarm rate on authorized changes, and source-attribution accuracy \\ 

\midrule 
Supplier-document evidence extraction & \textbf{OP4 / OP6} & Certificates, supplier declarations, purchase records, traceability records, test reports, and custody events & Treating documentary assertions as physical proof and omitting qualifiers, identifiers, or contradictory records & Separate documentary claims from technical evidence and require source location, issuer, object identifier, and lot or unit scope & Field-extraction precision and recall, identifier accuracy, contradiction recall, and unsupported-claim rate \\ 

\midrule 
Inspection-evidence association with design intent & \textbf{OP1 / OP6} & Inspection images and reports, approved design revision, coverage declarations, test logs, and deterministic measurements & Associating evidence with the wrong unit or revision and claiming coverage outside the observed region & Verify identifiers and registration deterministically, require declared geometric, electrical, \& reference coverage, and prohibit inference outside inspected scope & Association accuracy, coverage-overstatement rate, revision and unit attribution accuracy, and false-positive \& false-omission rates \\ 

\midrule 
Custody and provenance record correlation & \textbf{OP4 / OP6} & Supplier identities, serial and lot identifiers, custody events, verifiable credentials, physical-fingerprint results, repair records, and disposition records & Joining records that describe different objects, treating an intact documentary chain as proof of physical authenticity & Match exact identifiers deterministically, require a physical anchor at enrollment or transformation, and expose missing or ambiguous identity transitions & Record-linkage precision \& recall, broken-link detection, identity-transition accuracy, and missing-event recall \\ 

\midrule 
Requirements-to-evidence traceability & \textbf{OP5 / OP6} & Clause text, validated crosswalk, control implementation, relationship strength, assurance claim, and submitted evidence & Incorrect clause attribution, converting Partial or Supporting relationships into complete conformity & Resolve clause identifiers deterministically, constrain candidate mappings to the validated crosswalk, require reviewer confirmation of scope and relationship strength & Clause-attribution accuracy, relationship-strength accuracy, and reviewer correction rate \\ 

\midrule 
Identification of missing evidence & \textbf{OP6} & Assurance claim, applicable requirements, deterministic expected-evidence list, assessment scope, and available evidence & Treating silence as compliance, inventing evidence requirements, and confusing unavailable with out-of-scope evidence & Derive expected evidence from the validated crosswalk and assessment scope rather than from the model, and preserve the \emph{Not assessed} disposition & Precision and recall for deliberately withheld evidence, false missing-evidence rate, and disposition accuracy \\ 

\midrule 
Crosswalk-maintenance assistance & \textbf{OP5 / OP6} & Current and prior clause text, issuing-body change records, crosswalk entries, relationship strengths, and reviewer decisions & Assuming that a renumbered, split, merged, or revised clause retains the same meaning & Detect clause and text changes deterministically, use the model only to propose candidate remapping and rationale, and require independent validation & Changed-clause recall, candidate-mapping precision, and reviewer acceptance and correction rates \\ 

\midrule 
Drafting threat models and assurance rationale & \textbf{OP1--OP6} & Product block diagram, interfaces, lifecycle stages, verified evidence, applicable exposure and control mappings, and assurance claims & Generic, incomplete, or unsupported claims and omission of relevant stages or exposures & Use lifecycle- and exposure-structured templates, require source-linked evidence \& engineering review, and prohibit direct issuance of a disposition & Coverage of known applicable exposures, false-omission rate, unsupported-claim rate, and reviewer effort \\ 

\midrule 
Heterogeneous-record organization & \textbf{OP6} & Design, supplier, inspection, provisioning, custody, attestation, maintenance, runtime, standards, and assessment records & Loss of provenance during normalization and duplicate or conflicting records merged without disclosure & Preserve source identifiers \& links to original artifacts, retain conflicts \& duplicates, and separate normalized fields from source text & Provenance-retention rate, duplicate-resolution accuracy, conflict-detection recall, and human-review burden \\ 
\bottomrule 
\end{tabularx} 
\end{table*}

\subsection{Ethics and Responsible Disclosure}\label{sec:ethics} 

This survey catalogs attack surfaces and techniques for defensive analysis, risk assessment, and lifecycle assurance and omits step-by-step exploitation procedures and target-specific guidance. Researchers who identify previously unknown PCBA vulnerabilities, counterfeit pathways, inspection bypasses, or supply-chain weaknesses should validate the finding, limit release of sensitive detail, notify affected manufacturers, suppliers, integrators, or asset owners through coordinated disclosure channels, allow reasonable time for remediation, and publish the information defenders need to reproduce the defensive conclusion. 

For safety-critical, defense, medical, transportation, and infrastructure systems, disclosure should additionally account for operational safety, export-control obligations, and applicable procurement rules. The incident analyses in Section~\ref{sec:cases} rely on published reports and court records, while the resulting dispositions illustrate the analytical method rather than assess the compliance of the organizations involved.

\section{Conclusion}\label{sec:conclusion}
PCBA security is a lifecycle assurance problem. Organizing the field primarily by attack or detection technique obscures the question that determines whether an exposure can be prevented where it originated, which actor controlled that stage, which control was available, and what evidence could demonstrate that the control operated. This survey therefore followed a single analytical chain from lifecycle stage to exposure, attack mechanism, consequence, responsible actor, control, verification evidence, residual gap, and open research problem. The analysis also separated the stage of introduction from the stage of discovery. The documented incidents show why this distinction matters. An exposure may be introduced by one actor, inherited by several others, and discovered only after failure by an organization that was never in a position to prevent it.

The corpus, control mapping, inspection analysis, standards crosswalk, responsibility mapping, and incident records point to a consistent result. Publication concentration measures research attention rather than operational risk, and the most studied stages are not necessarily those with the greatest residual assurance need. Research is substantially stronger on physical objects, attacks, and detection mechanisms than on the evidence required to establish assurance about those objects. Inspection results remain bounded by geometric, electrical, and reference coverage, because a verification method cannot support claims about structures it does not observe or against a reference whose own integrity has not been established. Provenance records weaken across supplier tiers and custody transfers, physical identities do not automatically survive transformation, and individually valid standards obligations do not necessarily compose into an end-to-end assurance claim. Across these cases, the recurring limitation is not simply the absence of a control, but the absence of trustworthy evidence that remains connected to the relevant design revision, lot, unit, lifecycle event, and responsible actor.

The analysis yields six open problems. These are syntheses of the preceding lifecycle, control, evidence, corpus, standards, and incident analyses rather than an independent taxonomy. They span five assurance domains. The first is physical hardware assurance. The second is firmware, EDA, and provisioning assurance. The third is runtime monitoring and continuous assurance. The fourth is supply-chain provenance and custody. Finally, the fifth is standards, governance, and evidence infrastructure. Together, they identify where current assurance claims fail to close as physical verification cannot yet state complete and reference-trusted assembly coverage, transformations from approved design intent to the provisioned device remain incompletely attested, operational assurance observes only selected states, provenance does not reliably survive organizational and physical transformations, independently valid stage-level evidence does not automatically compose into lifecycle attestation, and heterogeneous assurance records cannot be integrated safely by replacing deterministic verification with probabilistic interpretation.

The resulting research objective is lifecycle-linked assurance in which evidence remains attributable, trustworthy, and independently verifiable as the product, its representation, its custody, and its responsible actor change. Where an assurance claim admits exact evaluation, authoritative artifacts and deterministic mechanisms should remain controlling. Bounded automation, including language-model assistance, may support retrieval, organization, and interpretation of heterogeneous evidence, but its output is neither evidence nor an assurance disposition and must remain subordinate to deterministic verification and accountable review. The research challenge is not just to detect more attacks but to build an assurance chain that keeps evidence verifiable, attributable, and composable throughout the PCBA  design through, fabrication, provisioning, operation, maintenance, and disposal.

\vspace{-1em}


\section*{Data and Code Availability}
The coding sheet for the 107 corpus works, the counting scripts, the figure-generating scripts, the exposure-salience index computation, and the 100-row standards crosswalk are available at \url{https://github.com/parsamrf/pcba-lifecycle-survey-data}. The release reproduces the corpus counts reported in this article, so that they can be audited, the index recomputed with different component definitions or weights, and the coding independently repeated.


\bibliographystyle{IEEEtran}
\bibliography{References_Working_Corrected}

\begin{thebibliography}{100}
\providecommand{\url}[1]{#1}
\csname url@samestyle\endcsname
\providecommand{\newblock}{\relax}
\providecommand{\bibinfo}[2]{#2}
\providecommand{\BIBentrySTDinterwordspacing}{\spaceskip=0pt\relax}
\providecommand{\BIBentryALTinterwordstretchfactor}{4}
\providecommand{\BIBentryALTinterwordspacing}{\spaceskip=\fontdimen2\font plus
\BIBentryALTinterwordstretchfactor\fontdimen3\font minus \fontdimen4\font\relax}
\providecommand{\BIBforeignlanguage}[2]{{%
\expandafter\ifx\csname l@#1\endcsname\relax
\typeout{** WARNING: IEEEtran.bst: No hyphenation pattern has been}%
\typeout{** loaded for the language `#1'. Using the pattern for}%
\typeout{** the default language instead.}%
\else
\language=\csname l@#1\endcsname
\fi
#2}}
\providecommand{\BIBdecl}{\relax}
\BIBdecl

\bibitem{SASC2012Counterfeit}
{Committee on Armed Services, United States Senate}, ``{Inquiry Into Counterfeit Electronic Parts In The Department Of Defense Supply Chain},'' U.S. Government Printing Office, Washington, DC, USA, Senate Report 112-167, May 2012.

\bibitem{BIS2010Counterfeit}
{U.S. Department of Commerce, Bureau of Industry and Security, Office of Technology Evaluation}, ``{Defense Industrial Base Assessment: Counterfeit Electronics},'' U.S. Department of Commerce, Washington, DC, USA, Tech. Rep., Jan. 2010.

\bibitem{Guin2014ProcIEEE}
U.~Guin, K.~Huang, D.~DiMase, J.~M. Carulli, M.~Tehranipoor, and Y.~Makris, ``{Counterfeit Integrated Circuits: A Rising Threat In The Global Semiconductor Supply Chain},'' \emph{Proceedings of the IEEE}, vol. 102, no.~8, pp. 1207--1228, 2014.

\bibitem{Janushkevich2020FakeCisco}
D.~Janushkevich, ``{The Fake Cisco: Hunting For Backdoors In Counterfeit Cisco Devices},'' F-Secure Consulting, Helsinki, Finland, Tech. Rep. Version 1.0, Jul. 2020.

\bibitem{DOJ2024Aksoy}
\BIBentryALTinterwordspacing
{U.S. Attorney's Office, District of New Jersey}, ``{CEO Of Dozens Of Companies Sentenced To 78 Months In Prison For Massive Scheme To Traffic In Fraudulent And Counterfeit Cisco Networking Equipment},'' U.S. Department of Justice, May 2024. [Online]. Available: \url{https://www.justice.gov/usao-nj/pr/ceo-dozens-companies-sentenced-78-months-prison-massive-scheme-traffic-fraudulent-and}
\BIBentrySTDinterwordspacing

\bibitem{Robertson2018BigHack}
\BIBentryALTinterwordspacing
J.~Robertson and M.~Riley, ``{The Big Hack: How China Used A Tiny Chip To Infiltrate U.S. Companies},'' Bloomberg Businessweek, Oct. 2018. [Online]. Available: \url{https://www.bloomberg.com/news/features/2018-10-04/the-big-hack-how-china-used-a-tiny-chip-to-infiltrate-america-s-top-companies}
\BIBentrySTDinterwordspacing

\bibitem{Mehta2020BigHack}
D.~Mehta, H.~Lu, O.~P. Paradis, M.~A. Mallaiyan~Sathiaseelan, M.~T. Rahman, Y.~Iskander, P.~Chawla, D.~L. Woodard, M.~Tehranipoor, and N.~Asadizanjani, ``{The Big Hack Explained: Detection And Prevention Of PCB Supply Chain Implants},'' \emph{ACM Journal on Emerging Technologies in Computing Systems}, vol.~16, no.~4, pp. 1--25, 2020.

\bibitem{Harrison2025SoK}
J.~Harrison, N.~Jessurun, and M.~Tehranipoor, ``{SoK: A Security Architect's View Of Printed Circuit Board Attacks},'' in \emph{Proc. USENIX Security Symposium (USENIX Security)}, 2025, pp. 1907--1924.

\bibitem{Tehranipoor2010Survey}
M.~Tehranipoor and F.~Koushanfar, ``{A Survey Of Hardware Trojan Taxonomy And Detection},'' \emph{IEEE Design \& Test of Computers}, vol.~27, no.~1, pp. 10--25, 2010.

\bibitem{Karri2010Trustworthy}
R.~Karri, J.~Rajendran, K.~Rosenfeld, and M.~Tehranipoor, ``{Trustworthy Hardware: Identifying And Classifying Hardware Trojans},'' \emph{Computer}, vol.~43, no.~10, pp. 39--46, 2010.

\bibitem{Bhunia2014Trojan}
S.~Bhunia, M.~S. Hsiao, M.~Banga, and S.~Narasimhan, ``{Hardware Trojan Attacks: Threat Analysis And Countermeasures},'' \emph{Proceedings of the IEEE}, vol. 102, no.~8, pp. 1229--1247, 2014.

\bibitem{Xiao2016Trojans}
K.~Xiao, D.~Forte, Y.~Jin, R.~Karri, S.~Bhunia, and M.~Tehranipoor, ``{Hardware Trojans: Lessons Learned After One Decade Of Research},'' \emph{ACM Transactions on Design Automation of Electronic Systems}, vol.~22, no.~1, pp. 1--23, 2016.

\bibitem{Quadir2016Survey}
S.~E. Quadir, J.~Chen, D.~Forte, N.~Asadizanjani, S.~Shahbazmohamadi, L.~Wang, J.~Chandy, and M.~Tehranipoor, ``{A Survey On Chip To System Reverse Engineering},'' \emph{ACM Journal on Emerging Technologies in Computing Systems}, vol.~13, no.~1, pp. 1--34, 2016.

\bibitem{Botero2021Tutorial}
U.~J. Botero, R.~Wilson, H.~Lu, M.~T. Rahman, M.~A. Mallaiyan, F.~Ganji, N.~Asadizanjani, M.~M. Tehranipoor, D.~L. Woodard, and D.~Forte, ``{Hardware Trust And Assurance Through Reverse Engineering: A Tutorial And Outlook From Image Analysis And Machine Learning Perspectives},'' \emph{ACM Journal on Emerging Technologies in Computing Systems}, vol.~17, no.~4, pp. 1--53, 2021.

\bibitem{Valea2019Survey}
E.~Valea, M.~Da~Silva, G.~Di~Natale, M.-L. Flottes, and B.~Rouzeyre, ``{A Survey On Security Threats And Countermeasures In IEEE Test Standards},'' \emph{IEEE Design \& Test}, vol.~36, no.~3, pp. 95--116, 2019.

\bibitem{Giechaskiel2020Taxonomy}
I.~Giechaskiel and K.~Rasmussen, ``{Taxonomy And Challenges Of Out-Of-Band Signal Injection Attacks And Defenses},'' \emph{IEEE Communications Surveys \& Tutorials}, vol.~22, no.~1, pp. 645--670, 2020.

\bibitem{CISA2021Rockwell}
\BIBentryALTinterwordspacing
{Cybersecurity and Infrastructure Security Agency}, ``{Rockwell Automation Logix Controllers (Update A)},'' ICS Advisory ICSA-21-056-03, Feb. 2021. [Online]. Available: \url{https://www.cisa.gov/news-events/ics-advisories/icsa-21-056-03}
\BIBentrySTDinterwordspacing

\bibitem{Belmonte2026Water}
\BIBentryALTinterwordspacing
K.~Belmonte, ``{Iranian Hackers Exploited Unpatchable PLC Flaw To Breach 30 Minnesota Water Systems},'' TechTimes, Jul. 2026. [Online]. Available: \url{https://www.techtimes.com/articles/322059/20260729/iranian-hackers-exploited-unpatchable-plc-flaw-breach-30-minnesota-water-systems.htm}
\BIBentrySTDinterwordspacing

\bibitem{SAE_AS5553E}
\emph{{Counterfeit Electrical, Electronic, And Electromechanical (EEE) Parts; Avoidance, Detection, Mitigation, And Disposition}}, {SAE International} Aerospace Standard AS5553 Rev. E, Nov. 2025.

\bibitem{SAE_AS6081A}
\emph{{Counterfeit Electrical, Electronic, And Electromechanical (EEE) Parts: Avoidance, Detection, Mitigation, And Disposition---Independent Distribution}}, {SAE International} Aerospace Standard AS6081 Rev. A, Apr. 2023.

\bibitem{IPC_1791E}
\emph{{Trusted Electronic Designer, Fabricator And Assembler Requirements}}, {IPC} Standard IPC-1791E, Dec. 2025.

\bibitem{Boyens2024SP800161}
J.~Boyens, A.~Smith, N.~Bartol, K.~Winkler, A.~Holbrook, and M.~Fallon, ``{Cybersecurity Supply Chain Risk Management Practices For Systems And Organizations},'' National Institute of Standards and Technology, Gaithersburg, MD, USA, NIST Special Publication 800-161 Rev. 1, Update 1, Nov. 2024.

\bibitem{IEC62443_4_2}
\emph{{Security For Industrial Automation And Control Systems---Part 4-2: Technical Security Requirements For IACS Components}}, {International Electrotechnical Commission} IEC Standard 62\,443-4-2:2019, Feb. 2019.

\bibitem{OUSD2026TAM}
\BIBentryALTinterwordspacing
{Office of the Under Secretary of Defense for Research and Engineering}, ``{Trusted And Assured Microelectronics},'' 2026, accessed Sep. 16, 2026. [Online]. Available: \url{https://www.cto.mil/tam/}
\BIBentrySTDinterwordspacing

\bibitem{ISO18045}
\emph{{Information Security, Cybersecurity And Privacy Protection---Evaluation Criteria For IT Security---Methodology For IT Security Evaluation}}, {International Organization for Standardization and International Electrotechnical Commission} ISO/IEC Standard 18\,045:2022, 2022.

\bibitem{JIL2023AttackPotential}
{Joint Interpretation Library}, ``{Application Of Attack Potential To Hardware Devices With Security Boxes},'' Senior Officials Group Information Systems Security (SOG-IS), Version 3.1, Nov. 2023.

\bibitem{vanEck1985}
W.~van Eck, ``{Electromagnetic Radiation From Video Display Units: An Eavesdropping Risk?}'' \emph{Computers \& Security}, vol.~4, no.~4, pp. 269--286, 1985.

\bibitem{Kocher1999DPA}
P.~Kocher, J.~Jaffe, and B.~Jun, ``{Differential Power Analysis},'' in \emph{Proc. Advances in Cryptology (CRYPTO)}, 1999, pp. 388--397.

\bibitem{Boneh1997Faults}
D.~Boneh, R.~A. DeMillo, and R.~J. Lipton, ``{On The Importance Of Checking Cryptographic Protocols For Faults},'' in \emph{Proc. Advances in Cryptology (EUROCRYPT)}, 1997, pp. 37--51.

\bibitem{Anderson1996Tamper}
R.~Anderson and M.~Kuhn, ``{Tamper Resistance: A Cautionary Note},'' in \emph{Proc. USENIX Workshop on Electronic Commerce}, 1996, pp. 1--11.

\bibitem{Weingart2000Physical}
S.~H. Weingart, ``{Physical Security Devices For Computer Subsystems: A Survey Of Attacks And Defenses},'' in \emph{Proc. Cryptographic Hardware and Embedded Systems (CHES)}, 2000, pp. 302--317.

\bibitem{Lando1979CAF}
D.~J. Lando, J.~P. Mitchell, and T.~L. Welsher, ``{Conductive Anodic Filaments In Reinforced Polymeric Dielectrics: Formation And Prevention},'' in \emph{Proc. International Reliability Physics Symposium (IRPS)}, 1979, pp. 51--63.

\bibitem{Kitano1988Cracking}
M.~Kitano, A.~Nishimura, S.~Kawai, and K.~Nishi, ``{Analysis Of Package Cracking During Reflow Soldering Process},'' in \emph{Proc. International Reliability Physics Symposium (IRPS)}, 1988, pp. 90--95.

\bibitem{Thompson1984Trust}
K.~Thompson, ``{Reflections On Trusting Trust},'' \emph{Communications of the ACM}, vol.~27, no.~8, pp. 761--763, 1984.

\bibitem{IPC_2581C}
\emph{{Generic Requirements For Printed Board Assembly Products Manufacturing Description Data And Transfer Methodology}}, {IPC} Standard IPC-2581C, Nov. 2020.

\bibitem{IPC_6012F}
\emph{{Qualification And Performance Specification For Rigid Printed Boards}}, {IPC} Standard IPC-6012F, Sep. 2023.

\bibitem{IPC_A610J}
\emph{{Acceptability Of Electronic Assemblies}}, {IPC} Standard IPC-A-610J, Mar. 2024.

\bibitem{IPC_JSTD001H}
\emph{{Requirements For Soldered Electrical And Electronic Assemblies}}, {IPC} Standard IPC J-STD-001J, Mar. 2024.

\bibitem{IPC_2226A}
\emph{{Sectional Design Standard For High Density Interconnect (HDI) Printed Boards}}, {IPC} Standard IPC-2226A, Sep. 2017.

\bibitem{Russ2021MCU}
S.~H. Russ, ``{Surreptitiously Adding A Microcontroller To A Printed Circuit Board},'' in \emph{Proc. IEEE Physical Assurance and Inspection of Electronics (PAINE)}, 2021, pp. 1--6.

\bibitem{Russ2022WLAN}
S.~H. Russ, M.~H. Khan, and S.~I. Latif, ``{Surreptitiously Adding A WLAN Antenna To A Printed Circuit Board},'' in \emph{Proc. IEEE Physical Assurance and Inspection of Electronics (PAINE)}, 2022, pp. 1--5.

\bibitem{Zhu2021PCBench}
H.~Zhu, X.~Guo, Y.~Jin, and X.~Zhang, ``{PCBench: Benchmarking Of Board-Level Hardware Attacks And Trojans},'' in \emph{Proc. Asia and South Pacific Design Automation Conference (ASP-DAC)}, 2021, pp. 396--401.

\bibitem{Zhao2025PCBFen}
X.~Zhao, X.~Li, P.~Zou, and L.~Liu, ``{PCBFen: Bug Detection In PCB Design Tool Chain Through Functionally Equivalent Netlist Mutation},'' in \emph{Proc. IEEE International Conference on Software Quality, Reliability and Security (QRS)}, 2025, pp. 485--496.

\bibitem{Mankali2025RTLBreaker}
L.~L. Mankali, J.~Bhandari, M.~Alam, R.~Karri, M.~Maniatakos, O.~Sinanoglu, and J.~Knechtel, ``{RTL-Breaker: Assessing The Security Of LLMs Against Backdoor Attacks On HDL Code Generation},'' in \emph{Proc. Design, Automation and Test in Europe Conference (DATE)}, 2025, pp. 1--7.

\bibitem{Maene2018Trusted}
P.~Maene, J.~G{\"o}tzfried, R.~de~Clercq, T.~M{\"u}ller, F.~Freiling, and I.~Verbauwhede, ``{Hardware-Based Trusted Computing Architectures For Isolation And Attestation},'' \emph{IEEE Transactions on Computers}, vol.~67, no.~3, pp. 361--374, 2018.

\bibitem{Mell2024IR8517}
P.~Mell and I.~Bojanova, ``{Hardware Security Failure Scenarios: Potential Hardware Weaknesses},'' National Institute of Standards and Technology, Gaithersburg, MD, USA, NIST Interagency Report 8517, Nov. 2024.

\bibitem{Goyal2002ENIG}
D.~Goyal, T.~Lane, P.~Kinzie, C.~Panichas, K.~M. Chong, and O.~Villalobos, ``{Failure Mechanism Of Brittle Solder Joint Fracture In The Presence Of Electroless Nickel Immersion Gold (ENIG) Interface},'' in \emph{Proc. Electronic Components and Technology Conference (ECTC)}, 2002, pp. 732--739.

\bibitem{Pecht2006Bogus}
M.~Pecht and S.~Tiku, ``{Bogus: Electronic Manufacturing And Consumers Confront A Rising Tide Of Counterfeit Electronics},'' \emph{IEEE Spectrum}, vol.~43, no.~5, pp. 37--46, 2006.

\bibitem{Obermaier2020DropIn}
J.~Obermaier, M.~Schink, and K.~Moczek, ``{One Exploit To Rule Them All? On The Security Of Drop-In Replacement And Counterfeit Microcontrollers},'' in \emph{Proc. USENIX Workshop on Offensive Technologies (WOOT)}, 2020.

\bibitem{Ender2020Starbleed}
M.~Ender, A.~Moradi, and C.~Paar, ``{The Unpatchable Silicon: A Full Break Of The Bitstream Encryption Of Xilinx 7-Series FPGAs},'' in \emph{Proc. USENIX Security Symposium (USENIX Security)}, 2020, pp. 1803--1819.

\bibitem{Obermaier2017Shedding}
J.~Obermaier and S.~Tatschner, ``{Shedding Too Much Light On A Microcontroller's Firmware Protection},'' in \emph{Proc. USENIX Workshop on Offensive Technologies (WOOT)}, 2017.

\bibitem{OpenTitan2026Lifecycle}
\BIBentryALTinterwordspacing
{lowRISC and the OpenTitan Project}, ``{OpenTitan Device Life Cycle Specification},'' 2026, accessed Sep. 16, 2026. [Online]. Available: \url{https://opentitan.org/book/doc/security/specs/device_life_cycle/index.html}
\BIBentrySTDinterwordspacing

\bibitem{Yunus2003Voids}
M.~Yunus, K.~Srihari, J.~M. Pitarresi, and A.~Primavera, ``{Effect Of Voids On The Reliability Of BGA/CSP Solder Joints},'' \emph{Microelectronics Reliability}, vol.~43, no.~12, pp. 2077--2086, 2003.

\bibitem{Bernasko2009Reflow}
P.~K. Bernasko, S.~Mallik, N.~N. Ekere, A.~Seman, and G.~Takyi, ``{Effect Of Reflow Profile And Thermal Cycle Ageing On The Intermetallic Formation And Growth In Lead-Free Soldering},'' in \emph{Proc. Electronics Packaging Technology Conference (EPTC)}, 2009, pp. 986--990.

\bibitem{JEDEC_JSTD033D}
\emph{{Handling, Packing, Shipping And Use Of Moisture, Reflow, And Process Sensitive Devices}}, {IPC and JEDEC} Joint Industry Standard IPC/JEDEC J-STD-033D, Apr. 2018.

\bibitem{Kabin2024Stealth}
I.~Kabin, J.~Schaeffner, A.~Sigourou, D.~Petryk, Z.~Dyka, D.~Klein, S.~Freud, and P.~Langendoerfer, ``{Stealth Attacks On PCBs: An Experimental Plausibility Analysis},'' in \emph{Proc. IEEE International Conference on Cyber Security and Resilience (CSR)}, 2024, pp. 905--912.

\bibitem{Kinugawa2019Interceptor}
M.~Kinugawa, D.~Fujimoto, and Y.~Hayashi, ``{Electromagnetic Information Extortion From Electronic Devices Using Interceptor And Its Countermeasure},'' \emph{IACR Transactions on Cryptographic Hardware and Embedded Systems}, vol. 2019, no.~4, pp. 62--90, 2019.

\bibitem{Appelbaum2013ANT}
\BIBentryALTinterwordspacing
J.~Appelbaum, J.~Horchert, and C.~St{\"o}cker, ``{Catalog Reveals NSA Has Back Doors For Numerous Devices},'' Der Spiegel, Dec. 2013. [Online]. Available: \url{https://www.spiegel.de/international/world/catalog-reveals-nsa-has-back-doors-for-numerous-devices-a-940994.html}
\BIBentrySTDinterwordspacing

\bibitem{Rosenfeld2010JTAG}
K.~Rosenfeld and R.~Karri, ``{Attacks And Defenses For JTAG},'' \emph{IEEE Design \& Test of Computers}, vol.~27, no.~1, pp. 36--47, 2010.

\bibitem{Vasile2018Firmware}
S.~Vasile, D.~Oswald, and T.~Chothia, ``{Breaking All The Things---A Systematic Survey Of Firmware Extraction Techniques For IoT Devices},'' in \emph{Proc. Smart Card Research and Advanced Applications (CARDIS)}, 2019, pp. 171--185.

\bibitem{Lee2016Ukraine}
R.~M. Lee, M.~J. Assante, and T.~Conway, ``{Analysis Of The Cyber Attack On The Ukrainian Power Grid: Defense Use Case},'' Electricity Information Sharing and Analysis Center and SANS Industrial Control Systems, Washington, DC, USA, Tech. Rep., Mar. 2016.

\bibitem{Asadizanjani2017PCBRE}
N.~Asadizanjani, M.~Tehranipoor, and D.~Forte, ``{PCB Reverse Engineering Using Nondestructive X-Ray Tomography And Advanced Image Processing},'' \emph{IEEE Transactions on Components, Packaging and Manufacturing Technology}, vol.~7, no.~2, pp. 292--299, 2017.

\bibitem{Xia2023SBOM}
B.~Xia, T.~Bi, Z.~Xing, Q.~Lu, and L.~Zhu, ``{An Empirical Study On Software Bill Of Materials: Where We Stand And The Road Ahead},'' in \emph{Proc. IEEE/ACM International Conference on Software Engineering (ICSE)}, 2023, pp. 2630--2642.

\bibitem{IPC_1782}
\emph{{Standard For Manufacturing And Supply Chain Traceability Of Electronic Products}}, {IPC} Standard IPC-1782B, Sep. 2023.

\bibitem{Skorobogatov2005Remanence}
S.~Skorobogatov, ``{Data Remanence In Flash Memory Devices},'' in \emph{Proc. Cryptographic Hardware and Embedded Systems (CHES)}, 2005, pp. 339--353.

\bibitem{Wei2011SSD}
M.~Wei, L.~Grupp, F.~E. Spada, and S.~Swanson, ``{Reliably Erasing Data From Flash-Based Solid State Drives},'' in \emph{Proc. USENIX Conference on File and Storage Technologies (FAST)}, 2011.

\bibitem{Balde2024Ewaste}
C.~P. Bald{\'e} \emph{et~al.}, ``{The Global E-Waste Monitor 2024},'' International Telecommunication Union and United Nations Institute for Training and Research, Geneva, Switzerland and Bonn, Germany, Tech. Rep., 2024.

\bibitem{NIST80030r1}
{Joint Task Force Transformation Initiative}, ``{Guide For Conducting Risk Assessments},'' National Institute of Standards and Technology, Gaithersburg, MD, USA, NIST Special Publication 800-30 Rev. 1, Sep. 2012.

\bibitem{DSB2013Resilient}
{Defense Science Board}, ``{Task Force Report: Resilient Military Systems And The Advanced Cyber Threat},'' Office of the Under Secretary of Defense for Acquisition, Technology and Logistics, Washington, DC, USA, Tech. Rep., Jan. 2013.

\bibitem{Abraham1991TSS}
D.~G. Abraham, G.~M. Dolan, G.~P. Double, and J.~V. Stevens, ``{Transaction Security System},'' \emph{IBM Systems Journal}, vol.~30, no.~2, pp. 206--229, 1991.

\bibitem{Ladisa2023SoK}
P.~Ladisa, H.~Plate, M.~Martinez, and O.~Barais, ``{SoK: Taxonomy Of Attacks On Open-Source Software Supply Chains},'' in \emph{Proc. IEEE Symposium on Security and Privacy (S\&P)}, 2023, pp. 1509--1526.

\bibitem{Genkin2015Radio}
D.~Genkin, L.~Pachmanov, I.~Pipman, and E.~Tromer, ``{Stealing Keys From PCs Using A Radio: Cheap Electromagnetic Attacks On Windowed Exponentiation},'' in \emph{Proc. Cryptographic Hardware and Embedded Systems (CHES)}, 2015, pp. 207--228.

\bibitem{Chen2021VoltPillager}
Z.~Chen, G.~Vasilakis, K.~Murdock, E.~Dean, D.~Oswald, and F.~D. Garcia, ``{VoltPillager: Hardware-Based Fault Injection Attacks Against Intel SGX Enclaves Using The SVID Voltage Scaling Interface},'' in \emph{Proc. USENIX Security Symposium (USENIX Security)}, 2021, pp. 699--716.

\bibitem{Shostack2014Threat}
A.~Shostack, \emph{{Threat Modeling: Designing For Security}}.\hskip 1em plus 0.5em minus 0.4em\relax Indianapolis, IN, USA: Wiley, 2014.

\bibitem{Viasat2022KASAT}
\BIBentryALTinterwordspacing
{Viasat Inc.}, ``{KA-SAT Network Cyber Attack Overview},'' Mar. 2022. [Online]. Available: \url{https://news.viasat.com/blog/corporate/ka-sat-network-cyber-attack-overview}
\BIBentrySTDinterwordspacing

\bibitem{GuerreroSaade2022AcidRain}
\BIBentryALTinterwordspacing
J.~A. Guerrero-Saade and M.~van Amerongen, ``{AcidRain: A Modem Wiper Rains Down On Europe},'' SentinelLabs, Mar. 2022. [Online]. Available: \url{https://www.sentinelone.com/labs/acidrain-a-modem-wiper-rains-down-on-europe/}
\BIBentrySTDinterwordspacing

\bibitem{Arm2022ADAC}
{Arm Limited}, ``{Authenticated Debug Access Control Specification},'' Arm Limited, Cambridge, U.K., Specification DEN0101, Version 1.0, 2022.

\bibitem{ISO11889}
\emph{{Information Technology---Trusted Platform Module Library---Part 1: Architecture}}, {International Organization for Standardization and International Electrotechnical Commission} ISO/IEC Standard 11\,889-1:2015, 2015.

\bibitem{TCG2018DICE}
{Trusted Computing Group}, ``{Hardware Requirements For A Device Identifier Composition Engine},'' Trusted Computing Group, Beaverton, OR, USA, Specification Family 2.0, Level 00, Revision 78, Mar. 2018.

\bibitem{CHIPS2026Caliptra}
\BIBentryALTinterwordspacing
{CHIPS Alliance}, ``{Caliptra: A Datacenter System On A Chip (SoC) Root Of Trust (RoT)},'' Specification, Version 2.0, 2026, accessed Sep. 16, 2026. [Online]. Available: \url{https://chipsalliance.github.io/Caliptra/2.0/specification/HEAD/}
\BIBentrySTDinterwordspacing

\bibitem{DMTF2024SPDM}
{Distributed Management Task Force}, ``{Security Protocol And Data Model (SPDM) Specification},'' DMTF, Portland, OR, USA, Specification DSP0274, Version 1.3.2, Aug. 2024.

\bibitem{Birkholz2023RFC9334}
H.~Birkholz, D.~Thaler, M.~Richardson, N.~Smith, and W.~Pan, ``{Remote ATtestation procedureS (RATS) Architecture},'' Internet Engineering Task Force, RFC 9334, Jan. 2023.

\bibitem{CISA2023HBOM}
{Cybersecurity and Infrastructure Security Agency, ICT Supply Chain Risk Management Task Force}, ``{A Hardware Bill Of Materials (HBOM) Framework For Supply Chain Risk Management},'' Cybersecurity and Infrastructure Security Agency, Washington, DC, USA, Tech. Rep., Sep. 2023.

\bibitem{Regenscheid2018SP800193}
A.~Regenscheid, ``{Platform Firmware Resiliency Guidelines},'' National Institute of Standards and Technology, Gaithersburg, MD, USA, NIST Special Publication 800-193, May 2018.

\bibitem{Chandramouli2025SP80088}
R.~Chandramouli and E.~Hibbard, ``{Guidelines For Media Sanitization},'' National Institute of Standards and Technology, Gaithersburg, MD, USA, NIST Special Publication 800-88 Rev. 2, Sep. 2025.

\bibitem{SAE_AS6171A}
\emph{{Test Methods Standard; General Requirements, Suspect/Counterfeit, Electrical, Electronic, And Electromechanical Parts}}, {SAE International} Aerospace Standard AS6171 Rev. A, Apr. 2018.

\bibitem{King2008Malicious}
S.~T. King, J.~Tucek, A.~Cozzie, C.~Grier, W.~Jiang, and Y.~Zhou, ``{Designing And Implementing Malicious Hardware},'' in \emph{Proc. USENIX Workshop on Large-Scale Exploits and Emergent Threats (LEET)}, 2008.

\bibitem{Yang2016A2}
K.~Yang, M.~Hicks, Q.~Dong, T.~Austin, and D.~Sylvester, ``{A2: Analog Malicious Hardware},'' in \emph{Proc. IEEE Symposium on Security and Privacy (S\&P)}, 2016, pp. 18--37.

\bibitem{Skorobogatov2012Backdoor}
S.~Skorobogatov and C.~Woods, ``{Breakthrough Silicon Scanning Discovers Backdoor In Military Chip},'' in \emph{Proc. Cryptographic Hardware and Embedded Systems (CHES)}, 2012, pp. 23--40.

\bibitem{Adee2008KillSwitch}
S.~Adee, ``{The Hunt For The Kill Switch},'' \emph{IEEE Spectrum}, vol.~45, no.~5, pp. 34--39, 2008.

\bibitem{Guin2014JETTA}
U.~Guin, D.~DiMase, and M.~Tehranipoor, ``{Counterfeit Integrated Circuits: Detection, Avoidance, And The Challenges Ahead},'' \emph{Journal of Electronic Testing}, vol.~30, no.~1, pp. 9--23, 2014.

\bibitem{Tehranipoor2015Book}
M.~Tehranipoor, U.~Guin, and D.~Forte, \emph{{Counterfeit Integrated Circuits: Detection And Avoidance}}.\hskip 1em plus 0.5em minus 0.4em\relax Cham, Switzerland: Springer, 2015.

\bibitem{Shwartz2018IoTRE}
O.~Shwartz, Y.~Mathov, M.~Bohadana, Y.~Elovici, and Y.~Oren, ``{Reverse Engineering IoT Devices: Effective Techniques And Methods},'' \emph{IEEE Internet of Things Journal}, vol.~5, no.~6, pp. 4965--4976, 2018.

\bibitem{MITRE2026CWE}
\BIBentryALTinterwordspacing
{The MITRE Corporation}, ``{Common Weakness Enumeration (CWE), Version 4.20},'' 2026. [Online]. Available: \url{https://cwe.mitre.org}
\BIBentrySTDinterwordspacing

\bibitem{Kataria2019Thangrycat}
J.~Kataria, R.~Housley, J.~Pantoga, and A.~Cui, ``{Defeating Cisco Trust Anchor: A Case-Study Of Recent Advancements In Direct FPGA Bitstream Manipulation},'' in \emph{Proc. USENIX Workshop on Offensive Technologies (WOOT)}, 2019.

\bibitem{Guitard2004ESD}
N.~Guitard, D.~Tremouilles, S.~Alves, M.~Bafleur, F.~Beaudoin, P.~Perdu, and A.~Wislez, ``{ESD Induced Latent Defects In CMOS ICs And Reliability Impact},'' in \emph{Proc. Electrical Overstress/Electrostatic Discharge Symposium (EOS/ESD)}, 2004, pp. 1--8.

\bibitem{Ning2019ARMDebug}
Z.~Ning and F.~Zhang, ``{Understanding The Security Of ARM Debugging Features},'' in \emph{Proc. IEEE Symposium on Security and Privacy (S\&P)}, 2019, pp. 602--619.

\bibitem{Winter2013TPM}
J.~Winter and K.~Dietrich, ``{A Hijacker's Guide To Communication Interfaces Of The Trusted Platform Module},'' \emph{Computers \& Mathematics with Applications}, vol.~65, no.~5, pp. 748--761, 2013.

\bibitem{Koblah2023Via}
D.~S. Koblah, U.~J. Botero, S.~P. Costello, O.~P. Dizon-Paradis, F.~Ganji, D.~L. Woodard, and D.~Forte, ``{A Fast Object Detection-Based Framework For Via Modeling On PCB X-Ray CT Images},'' \emph{ACM Journal on Emerging Technologies in Computing Systems}, vol.~19, no.~4, pp. 1--20, 2023.

\bibitem{Kune2013GhostTalk}
D.~F. Kune, J.~Backes, S.~S. Clark, D.~Kramer, M.~Reynolds, K.~Fu, Y.~Kim, and W.~Xu, ``{Ghost Talk: Mitigating EMI Signal Injection Attacks Against Analog Sensors},'' in \emph{Proc. IEEE Symposium on Security and Privacy (S\&P)}, 2013, pp. 145--159.

\bibitem{Yan2020SoK}
C.~Yan, H.~Shin, C.~Bolton, W.~Xu, Y.~Kim, and K.~Fu, ``{SoK: A Minimalist Approach To Formalizing Analog Sensor Security},'' in \emph{Proc. IEEE Symposium on Security and Privacy (S\&P)}, 2020, pp. 233--248.

\bibitem{Mohammed2024IEMI}
A.~Z. Mohammed, L.~Jenkins, R.~Hatch, G.~Y. Dayan{\i}kl{\i}, C.~Simpson, R.~Gerdes, and H.~Wang, ``{The IEMI Effect: On The Efficacy Of PCB-Level Countermeasures In Adversarial Environments},'' in \emph{Proc. IEEE European Symposium on Security and Privacy (EuroS\&P)}, 2024, pp. 361--380.

\bibitem{Garfinkel2003Remembrance}
S.~L. Garfinkel and A.~Shelat, ``{Remembrance Of Data Passed: A Study Of Disk Sanitization Practices},'' \emph{IEEE Security \& Privacy}, vol.~1, no.~1, pp. 17--27, 2003.

\bibitem{Ghosh2015PCBTrojan}
S.~Ghosh, A.~Basak, and S.~Bhunia, ``{How Secure Are Printed Circuit Boards Against Trojan Attacks?}'' \emph{IEEE Design \& Test}, vol.~32, no.~2, pp. 7--16, 2015.

\bibitem{ElMiligi2013PCBSecure}
H.~ElMiligi, F.~Gebali, M.~W. El-Kharashi, M.~S. Yasein, and I.~Traore, ``{PCBSecure: A New Software Tool To Evaluate The Security Of Printed Circuit Boards},'' in \emph{Proc. IEEE Pacific Rim Conference on Communications, Computers and Signal Processing (PACRIM)}, 2013, pp. 212--216.

\bibitem{Faruque2025GHOST}
M.~O. Faruque, P.~Jamieson, A.~Patooghy, and A.-H.~A. Badawy, ``{Unleashing GHOST: An LLM-Powered Framework For Automated Hardware Trojan Design},'' \emph{Electronics}, vol.~14, no.~23, 2025, art. no. 4745.

\bibitem{Chaudhuri2025LATENT}
J.~Chaudhuri, A.~Chaudhuri, and K.~Chakrabarty, ``{LATENT: LLM-Augmented Trojan Insertion And Evaluation Framework For Analog Netlist Topologies},'' arXiv:2505.06364, 2025.

\bibitem{Qiu2026HWEBench}
W.~Qiu, Y.~Xiao, and R.~Pan, ``{HWE-Bench: Can Language Models Perform Board-Level Schematic Designs?}'' arXiv:2603.18102, 2026.

\bibitem{TorresArias2019InToto}
S.~Torres-Arias, H.~Afzali, T.~K. Kuppusamy, R.~Curtmola, and J.~Cappos, ``{in-toto: Providing Farm-To-Table Guarantees For Bits And Bytes},'' in \emph{Proc. USENIX Security Symposium (USENIX Security)}, 2019, pp. 1393--1410.

\bibitem{Lamb2022Reproducible}
C.~Lamb and S.~Zacchiroli, ``{Reproducible Builds: Increasing The Integrity Of Software Supply Chains},'' \emph{IEEE Software}, vol.~39, no.~2, pp. 62--70, 2022.

\bibitem{OpenSSF2023SLSA}
\BIBentryALTinterwordspacing
{Open Source Security Foundation}, ``{Supply-Chain Levels For Software Artifacts (SLSA), Version 1.0},'' 2023, accessed Sep. 18, 2026. [Online]. Available: \url{https://slsa.dev/spec/v1.0/}
\BIBentrySTDinterwordspacing

\bibitem{Souppaya2022SP800218}
M.~Souppaya, K.~Scarfone, and D.~Dodson, ``{Secure Software Development Framework (SSDF) Version 1.1: Recommendations For Mitigating The Risk Of Software Vulnerabilities},'' National Institute of Standards and Technology, Gaithersburg, MD, USA, NIST Special Publication 800-218, Feb. 2022.

\bibitem{Ott2009}
H.~W. Ott, \emph{{Electromagnetic Compatibility Engineering}}.\hskip 1em plus 0.5em minus 0.4em\relax Hoboken, NJ, USA: Wiley, 2009.

\bibitem{DiMase2015Framework}
D.~DiMase, Z.~A. Collier, K.~Heffner, and I.~Linkov, ``{Systems Engineering Framework For Cyber Physical Security And Resilience},'' \emph{Environment Systems and Decisions}, vol.~35, no.~2, pp. 291--300, 2015.

\bibitem{Krishnamurthy2023Testbed}
P.~Krishnamurthy, H.~Pearce, V.~R. Surabhi, J.~Trujillo, R.~Karri, and F.~Khorrami, ``{An Integrated Testbed For Trojans In Printed Circuit Boards With Fuzzing Capabilities},'' in \emph{Proc. IEEE International Symposium on On-Line Testing and Robust System Design (IOLTS)}, 2023, pp. 1--4.

\bibitem{Bauer2013Embedded}
C.~E. Bauer and H.~J. Neuhaus, ``{Embedded Packaging And Assembly; Reliability And Supply Chain Implications},'' \emph{Microelectronics Reliability}, vol.~53, no. 9-11, pp. 1179--1182, 2013.

\bibitem{MITRE2023CAPEC}
\BIBentryALTinterwordspacing
{The MITRE Corporation}, ``{Common Attack Pattern Enumeration And Classification (CAPEC), Version 3.9},'' 2023. [Online]. Available: \url{https://capec.mitre.org}
\BIBentrySTDinterwordspacing

\bibitem{IEEE1149_1}
\emph{{IEEE Standard For Test Access Port And Boundary-Scan Architecture}}, {IEEE} Standard IEEE Std 1149.1-2013, 2013.

\bibitem{Moghimi2020TPMFAIL}
D.~Moghimi, B.~Sunar, T.~Eisenbarth, and N.~Heninger, ``{TPM-FAIL: TPM Meets Timing And Lattice Attacks},'' in \emph{Proc. USENIX Security Symposium (USENIX Security)}, 2020, pp. 2057--2073.

\bibitem{Botero2020Via}
U.~J. Botero, D.~Koblah, D.~E. Capecci, F.~Ganji, N.~Asadizanjani, D.~L. Woodard, and D.~Forte, ``{Automated Via Detection For PCB Reverse Engineering},'' in \emph{Proc. International Symposium for Testing and Failure Analysis (ISTFA)}, 2020, pp. 157--171.

\bibitem{Fafard2023Rectification}
A.~Fafard, ``{Rectification For Computed Tomography Scans Of Printed Circuit Boards Using Vias As Landmarks},'' in \emph{Proc. IEEE Physical Assurance and Inspection of Electronics (PAINE)}, 2023, pp. 1--7.

\bibitem{True2022AngledCT}
J.~True, W.~Yun, J.~Gelb, S.~Gul, D.~Vine, S.~Lewis, D.~Johnson, and S.~H. Lau, ``{Revisiting 3D-X-Ray For Rapid Reverse Engineering In Large Electronic Packages And PCBs},'' in \emph{Proc. IEEE Physical Assurance and Inspection of Electronics (PAINE)}, 2022, pp. 1--6.

\bibitem{Langner2011Stuxnet}
R.~Langner, ``{Stuxnet: Dissecting A Cyberwarfare Weapon},'' \emph{IEEE Security \& Privacy}, vol.~9, no.~3, pp. 49--51, 2011.

\bibitem{MITRE2026ATTACK}
\BIBentryALTinterwordspacing
{The MITRE Corporation}, ``{MITRE ATT\&CK For Enterprise And ICS},'' 2026, accessed Sep. 16, 2026. [Online]. Available: \url{https://attack.mitre.org}
\BIBentrySTDinterwordspacing

\bibitem{Pramerdorfer2015DSLR}
C.~Pramerdorfer and M.~Kampel, ``{A Dataset For Computer-Vision-Based PCB Analysis},'' in \emph{Proc. International Conference on Machine Vision Applications (MVA)}, 2015, pp. 378--381.

\bibitem{Junior2022WPCB}
A.~A.~F. Junior, L.~H. d.~S. Silva, B.~J.~T. Fernandes, G.~O.~A. Azevedo, and S.~C. Oliveira, ``{Learning From Pseudo-Labels: Self-Training Electronic Components Detector For Waste Printed Circuit Boards},'' in \emph{Proc. SIBGRAPI Conference on Graphics, Patterns and Images (SIBGRAPI)}, 2022, pp. 252--257.

\bibitem{Shiyanovskii2010Reliability}
Y.~Shiyanovskii, F.~Wolff, A.~Rajendran, C.~Papachristou, D.~Weyer, and W.~Clay, ``{Process Reliability Based Trojans Through NBTI And HCI Effects},'' in \emph{Proc. NASA/ESA Conference on Adaptive Hardware and Systems (AHS)}, 2010, pp. 215--222.

\bibitem{Cook2019ReliabilityTrojan}
C.~Cook, S.~Sadiqbatcha, Z.~Sun, and S.~X.-D. Tan, ``{Reliability Based Hardware Trojan Design Using Physics-Based Electromigration Models},'' \emph{Integration, the VLSI Journal}, vol.~66, pp. 9--15, 2019.

\bibitem{Shook1992SAM}
R.~L. Shook, ``{Moisture Sensitivity Characterization Of Plastic Surface Mount Devices Using Scanning Acoustic Microscopy},'' in \emph{Proc. International Reliability Physics Symposium (IRPS)}, 1992, pp. 157--168.

\bibitem{Zhang2014Recycled}
X.~Zhang and M.~Tehranipoor, ``{Design Of On-Chip Lightweight Sensors For Effective Detection Of Recycled ICs},'' \emph{IEEE Transactions on Very Large Scale Integration (VLSI) Systems}, vol.~22, no.~5, pp. 1016--1029, 2014.

\bibitem{Ray2018SoCAssurance}
S.~Ray, E.~Peeters, M.~M. Tehranipoor, and S.~Bhunia, ``{System-On-Chip Platform Security Assurance: Architecture And Validation},'' \emph{Proceedings of the IEEE}, vol. 106, no.~1, pp. 21--37, 2018.

\bibitem{Cheng2023DELVer}
D.~Cheng, Y.~Shi, Y.-Y. Tee, J.~Song, X.~Wang, B.~Wen, and B.-H. Gwee, ``{Deep-Learning-Based X-Ray CT Slice Analysis For Layout Verification In Printed Circuit Boards},'' in \emph{Proc. IEEE International Conference on Artificial Intelligence Circuits and Systems (AICAS)}, 2023, pp. 1--5.

\bibitem{Mosavirik2022ScatterVerif}
T.~Mosavirik, F.~Ganji, P.~Schaumont, and S.~Tajik, ``{ScatterVerif: Verification Of Electronic Boards Using Reflection Response Of Power Distribution Network},'' \emph{ACM Journal on Emerging Technologies in Computing Systems}, vol.~18, no.~4, pp. 1--24, 2022.

\bibitem{Guo2017Obfuscation}
Z.~Guo, J.~Di, M.~M. Tehranipoor, and D.~Forte, ``{Obfuscation-Based Protection Framework Against Printed Circuit Boards Unauthorized Operation And Reverse Engineering},'' \emph{ACM Transactions on Design Automation of Electronic Systems}, vol.~22, no.~3, pp. 1--31, 2017.

\bibitem{Himuro2024SCA}
M.~Himuro, K.~Iokibe, and Y.~Toyota, ``{Derivation Of Target Transfer Function In Simulated IC Switching Current To Design PCB Secure Against Side-Channel Attack},'' in \emph{Proc. International Symposium on Electromagnetic Compatibility (EMC Europe)}, 2024, pp. 51--56.

\bibitem{Schaffer2020SP800140}
K.~Schaffer, ``{FIPS 140-3 Derived Test Requirements (DTR): CMVP Validation Authority Updates To ISO/IEC 24759},'' National Institute of Standards and Technology, Gaithersburg, MD, USA, NIST Special Publication 800-140, Mar. 2020.

\bibitem{Xu2019Blockchain}
X.~Xu, F.~Rahman, B.~Shakya, A.~Vassilev, D.~Forte, and M.~Tehranipoor, ``{Electronics Supply Chain Integrity Enabled By Blockchain},'' \emph{ACM Transactions on Design Automation of Electronic Systems}, vol.~24, no.~3, pp. 1--25, 2019.

\bibitem{W3C2025VCDM}
\BIBentryALTinterwordspacing
{World Wide Web Consortium}, ``{Verifiable Credentials Data Model v2.0},'' W3C Recommendation, May 2025, accessed Sep. 18, 2026. [Online]. Available: \url{https://www.w3.org/TR/vc-data-model-2.0/}
\BIBentrySTDinterwordspacing

\bibitem{TCG2024PlatformCert}
{Trusted Computing Group}, ``{TCG Platform Certificate Profile},'' Trusted Computing Group, Beaverton, OR, USA, Specification Version 2.0, Revision 39, Jul. 2024.

\bibitem{Boyens2022SP180034}
J.~Boyens, T.~Diamond, N.~Grayson, C.~Paulsen, W.~Polk, A.~Regenscheid, M.~Souppaya, C.~Brown, C.~Deane, J.~Hurlburt, and K.~Scarfone, ``{Validating The Integrity Of Computing Devices},'' National Institute of Standards and Technology, Gaithersburg, MD, USA, NIST Special Publication 1800-34, Dec. 2022.

\bibitem{GS1_EPCIS20}
\emph{{EPC Information Services (EPCIS) Standard, Release 2.0}}, {GS1} GS1 Standard Release 2.0, Jun. 2022.

\bibitem{Obermaier2018Enclosures}
J.~Obermaier and V.~Immler, ``{The Past, Present, And Future Of Physical Security Enclosures: From Battery-Backed Monitoring To PUF-Based Inherent Security And Beyond},'' \emph{Journal of Hardware and Systems Security}, vol.~2, no.~4, pp. 289--296, 2018.

\bibitem{Staat2022ATR}
P.~Staat, J.~Tobisch, C.~Zenger, and C.~Paar, ``{Anti-Tamper Radio: System-Level Tamper Detection For Computing Systems},'' in \emph{Proc. IEEE Symposium on Security and Privacy (S\&P)}, 2022, pp. 1722--1736.

\bibitem{Mosavirik2023ImpedanceVerif}
T.~Mosavirik, P.~Schaumont, and S.~Tajik, ``{ImpedanceVerif: On-Chip Impedance Sensing For System-Level Tampering Detection},'' \emph{IACR Transactions on Cryptographic Hardware and Embedded Systems}, vol. 2023, no.~1, pp. 301--325, 2023.

\bibitem{Haga2025SVM}
R.~Haga, S.~Kaji, D.~Fujimoto, and Y.~Hayashi, ``{Anomaly-Based Hardware Trojan Detection In PCB Supply Chains Using One-Class SVM Analysis Of Capacitance Sensor Data},'' in \emph{Proc. IEEE Physical Assurance and Inspection of Electronics (PAINE)}, 2025, pp. 1--6.

\bibitem{ISO19790}
\emph{{Information Technology---Security Techniques---Security Requirements For Cryptographic Modules}}, {International Organization for Standardization and International Electrotechnical Commission} ISO/IEC Standard 19\,790:2012, 2012.

\bibitem{Lippmann2023VEFIDES}
B.~Lippmann, J.~Hatsch, S.~Seidl, D.~Houdeau, N.~P. Subrahmanyam, D.~Schneider, M.~Safieh, A.~Passarelli, A.~Maftun, M.~Brunner, T.~Music, M.~Pehl, T.~Siddiqui, R.~Brederlow, U.~Schlichtmann, B.~Driemeyer, M.~Ortmanns, R.~Hesselbarth, and M.~Hiller, ``{VE-FIDES: Designing Trustworthy Supply Chains Using Innovative Fingerprinting Implementations},'' in \emph{Proc. Design, Automation and Test in Europe Conference (DATE)}, 2023, pp. 1--6.

\bibitem{NTIA2021SBOM}
{National Telecommunications and Information Administration}, ``{The Minimum Elements For A Software Bill Of Materials (SBOM)},'' U.S. Department of Commerce, Washington, DC, USA, Tech. Rep., Jul. 2021.

\bibitem{Zhang2015CounterfeitPCB}
F.~Zhang, A.~Hennessy, and S.~Bhunia, ``{Robust Counterfeit PCB Detection Exploiting Intrinsic Trace Impedance Variations},'' in \emph{Proc. IEEE VLSI Test Symposium (VTS)}, 2015, pp. 1--6.

\bibitem{Hennessy2016JTAG}
A.~Hennessy, Y.~Zheng, and S.~Bhunia, ``{JTAG-Based Robust PCB Authentication For Protection Against Counterfeiting Attacks},'' in \emph{Proc. Asia and South Pacific Design Automation Conference (ASP-DAC)}, 2016, pp. 56--61.

\bibitem{Wei2015BoardPUF}
L.~Wei, C.~Song, Y.~Liu, J.~Zhang, F.~Yuan, and Q.~Xu, ``{BoardPUF: Physical Unclonable Functions For Printed Circuit Board Authentication},'' in \emph{Proc. IEEE/ACM International Conference on Computer-Aided Design (ICCAD)}, 2015, pp. 152--158.

\bibitem{Herder2014PUF}
C.~Herder, M.-D. Yu, F.~Koushanfar, and S.~Devadas, ``{Physical Unclonable Functions And Applications: A Tutorial},'' \emph{Proceedings of the IEEE}, vol. 102, no.~8, pp. 1126--1141, 2014.

\bibitem{Safa2024Circus}
M.~S. Safa, P.~Schaumont, and S.~Tajik, ``{Parasitic Circus: On The Feasibility Of Golden-Free PCB Verification},'' in \emph{Proc. IEEE International Symposium on the Physical and Failure Analysis of Integrated Circuits (IPFA)}, 2024, pp. 1--7.

\bibitem{Safa2025Waldo}
M.~S. Safa, S.~Nouraniboosjin, F.~Ganji, and S.~Tajik, ``{There's Waldo: PCB Tamper Forensic Analysis Using Explainable AI On Impedance Signatures},'' in \emph{Proc. IEEE International Symposium on Electromagnetic Compatibility, Signal and Power Integrity (EMC+SIPI)}, 2025, pp. 76--81.

\bibitem{Guo2017MPA}
Z.~Guo, X.~Xu, M.~M. Tehranipoor, and D.~Forte, ``{MPA: Model-Assisted PCB Attestation Via Board-Level RO And Temperature Compensation},'' in \emph{Proc. Asian Hardware Oriented Security and Trust Symposium (AsianHOST)}, 2017, pp. 25--30.

\bibitem{Chorosinski2017SHIELD}
L.~Chorosinski, V.~Sundaram, K.~Wolter, R.~Calatayud, P.~Ralston, S.~Suko, D.~Fry, and N.~Ellerhoff, ``{Supply Chain Hardware Integrity For Electronics Defense (SHIELD) Using Small ``Dielets''},'' in \emph{Proc. International Symposium on Microelectronics (IMAPS)}, 2017, pp. 699--704.

\bibitem{DFARS2023_7008}
\BIBentryALTinterwordspacing
{U.S. Department of Defense}, ``{Sources Of Electronic Parts},'' Defense Federal Acquisition Regulation Supplement, Clause 252.246-7008, Jan. 2023. [Online]. Available: \url{https://www.acquisition.gov/dfars/252.246-7008-sources-electronic-parts.}
\BIBentrySTDinterwordspacing

\bibitem{NIST80053r5}
{Joint Task Force}, ``{Security And Privacy Controls For Information Systems And Organizations},'' National Institute of Standards and Technology, Gaithersburg, MD, USA, NIST Special Publication 800-53 Rev. 5, Release 5.2.0, Sep. 2020.

\bibitem{Ahi2018THz}
K.~Ahi, S.~Shahbazmohamadi, and N.~Asadizanjani, ``{Quality Control And Authentication Of Packaged Integrated Circuits Using Enhanced-Spatial-Resolution Terahertz Time-Domain Spectroscopy And Imaging},'' \emph{Optics and Lasers in Engineering}, vol. 104, pp. 274--284, 2018.

\bibitem{He2017EMTrojan}
J.~He, Y.~Zhao, X.~Guo, and Y.~Jin, ``{Hardware Trojan Detection Through Chip-Free Electromagnetic Side-Channel Statistical Analysis},'' \emph{IEEE Transactions on Very Large Scale Integration (VLSI) Systems}, vol.~25, no.~10, pp. 2939--2948, 2017.

\bibitem{Starodubov2022FOXi}
D.~Starodubov, S.~Danishvar, R.~Ott, A.~A. R.~M. Abu~Ebayyeh, N.~Cummings, and A.~Mousavi, ``{Printed Circuit Board Inspection: Fusion Of Optical And X-Ray Images (FOXi) For Electronic Components Classification},'' in \emph{Proc. IEEE Physical Assurance and Inspection of Electronics (PAINE)}, 2022, pp. 1--7.

\bibitem{Mallaiyan2021Challenging}
M.~A. Mallaiyan~Sathiaseelan, O.~P. Paradis, S.~Taheri, and N.~Asadizanjani, ``{Why Is Deep Learning Challenging For Printed Circuit Board (PCB) Component Recognition And How Can We Address It?}'' \emph{Cryptography}, vol.~5, no.~1, 2021, art. no. 9.

\bibitem{Baeuerle2025Foundation}
S.~Baeuerle, P.~Khanna, N.~Friederich, A.~J. Yamachui~Sitcheu, D.~Shakirov, A.~Steimer, and R.~Mikut, ``{Are Foundation Models Ready For Industrial Defect Recognition? A Reality Check On Real-World Data},'' arXiv:2509.20479, 2025.

\bibitem{Lidback2025PCBTest}
A.~Lidb{\"a}ck and E.~Larsson, ``{Large Language Models For Printed Circuit Board Test Generation},'' in \emph{Proc. IEEE Latin American Test Symposium (LATS)}, 2025, pp. 1--2.

\bibitem{Kaji2023Golden}
S.~Kaji, D.~Fujimoto, and Y.~Hayashi, ``{Simulation-Based Approach To Generating Golden Data For PCB-Level Hardware Trojan Detection Using Capacitive Sensor},'' in \emph{Proc. IEEE Physical Assurance and Inspection of Electronics (PAINE)}, 2023, pp. 1--7.

\bibitem{Parlecha2025AOI}
P.~Parlecha, S.~Biswas, G.~{S. V.}, and T.~V. Prabhakar, ``{Smart Automated Optical Inspection Of PCBs},'' in \emph{Proc. IEEE Physical Assurance and Inspection of Electronics (PAINE)}, 2025, pp. 1--7.

\bibitem{Chen2026PCBClip}
Z.~Chen, F.~Guo, Z.~Chen, L.~Zuo, and Y.~Liu, ``{PCBClip: Vision-Language Defect Detection Model For Low-Sample Inspection Systems},'' \emph{IEEE Transactions on Pattern Analysis and Machine Intelligence}, 2026, early Access.

\bibitem{Sun2026UniPCB}
F.~Sun, X.~Jiang, J.~Wu, H.~Zhang, F.~Zheng, and J.~Yang, ``{UniPCB: A Unified Vision-Language Benchmark For Open-Ended PCB Quality Inspection},'' arXiv:2601.19222, 2026.

\bibitem{Jessurun2023FPIC}
N.~Jessurun, O.~P. Dizon-Paradis, J.~Harrison, S.~Ghosh, M.~M. Tehranipoor, D.~L. Woodard, and N.~Asadizanjani, ``{FPIC: A Novel Semantic Dataset For Optical PCB Assurance},'' \emph{ACM Journal on Emerging Technologies in Computing Systems}, vol.~19, no.~2, pp. 1--21, 2023.

\bibitem{Lu2020FICSPCB}
\BIBentryALTinterwordspacing
H.~Lu, D.~Mehta, O.~P. Paradis, N.~Asadizanjani, M.~Tehranipoor, and D.~L. Woodard, ``{FICS-PCB: A Multi-Modal Image Dataset For Automated Printed Circuit Board Visual Inspection},'' Cryptology ePrint Archive, Paper 2020/366, 2020. [Online]. Available: \url{https://eprint.iacr.org/2020/366}
\BIBentrySTDinterwordspacing

\bibitem{Tang2019DeepPCB}
S.~Tang, F.~He, X.~Huang, and J.~Yang, ``{Online PCB Defect Detector On A New PCB Defect Dataset},'' arXiv:1902.06197, 2019.

\bibitem{Salmani2013TrustHub}
H.~Salmani, M.~Tehranipoor, and R.~Karri, ``{On Design Vulnerability Analysis And Trust Benchmarks Development},'' in \emph{Proc. IEEE International Conference on Computer Design (ICCD)}, 2013, pp. 471--474.

\bibitem{DoD2018DoDI520044}
{U.S. Department of Defense}, ``{Protection Of Mission Critical Functions To Achieve Trusted Systems And Networks (TSN)},'' U.S. Department of Defense, Washington, DC, USA, DoD Instruction 5200.44, Incorporating Change 3, Oct. 2018.

\bibitem{NIST2026OSCAL}
\BIBentryALTinterwordspacing
{National Institute of Standards and Technology}, ``{Open Security Controls Assessment Language (OSCAL)},'' 2026, accessed Sep. 18, 2026. [Online]. Available: \url{https://pages.nist.gov/OSCAL/}
\BIBentrySTDinterwordspacing

\bibitem{Greshake2023Injection}
K.~Greshake, S.~Abdelnabi, S.~Mishra, C.~Endres, T.~Holz, and M.~Fritz, ``{Not What You've Signed Up For: Compromising Real-World LLM-Integrated Applications With Indirect Prompt Injection},'' in \emph{Proc. ACM Workshop on Artificial Intelligence and Security (AISec)}, 2023, pp. 79--90.

\bibitem{Lewis2020RAG}
P.~Lewis, E.~Perez, A.~Piktus, F.~Petroni, V.~Karpukhin, N.~Goyal, H.~K{\"u}ttler, M.~Lewis, W.-t. Yih, T.~Rockt{\"a}schel, S.~Riedel, and D.~Kiela, ``{Retrieval-Augmented Generation For Knowledge-Intensive NLP Tasks},'' in \emph{Proc. Advances in Neural Information Processing Systems (NeurIPS)}, vol.~33, 2020, pp. 9459--9474.

\bibitem{Ji2023Hallucination}
Z.~Ji, N.~Lee, R.~Frieske, T.~Yu, D.~Su, Y.~Xu, E.~Ishii, Y.~J. Bang, A.~Madotto, and P.~Fung, ``Survey of hallucination in natural language generation,'' \emph{ACM Computing Surveys}, vol.~55, no.~12, 2023.

\end{thebibliography}

\begin{IEEEbiography}[{%
\raisebox{0.2in}{%
\includegraphics[width=1in,height=1.25in,clip,keepaspectratio]{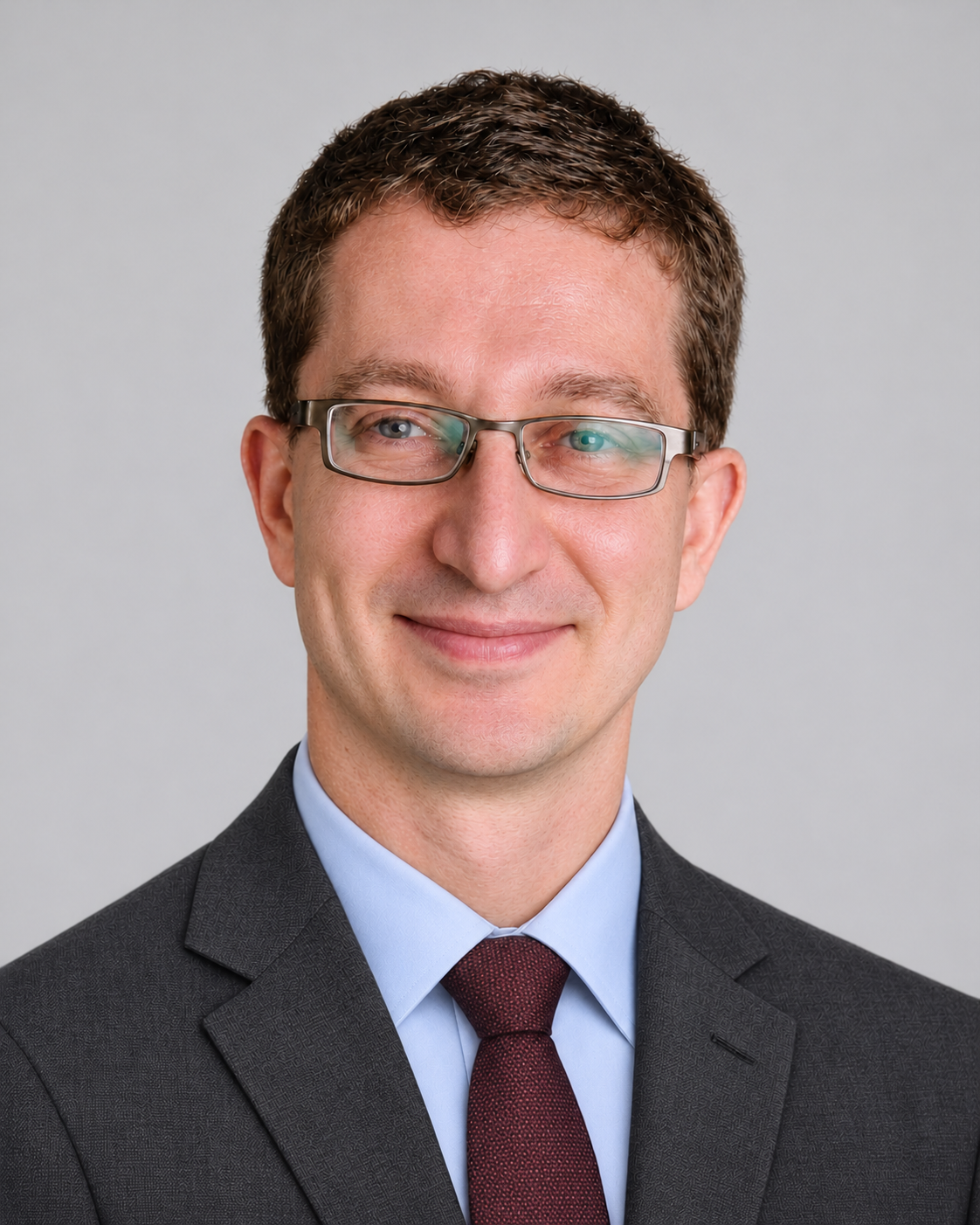}%
}}]{Xavier Ramus} is a Ph.D. student in Electrical and Computer Engineering at the University of Arizona, Tucson, AZ, USA. He holds master's degrees in Electrical Engineering from San Jos\'{e} State University and \'{E}cole Sup\'{e}rieure de M\'{e}canique et d'\'{E}lectricit\'{e} Sudria, France. His professional experience spans analog and mixed-signal circuit design, high-performance signal chains, semiconductor product development, and technical leadership. His research interests include hardware security and printed circuit board assembly (PCBA) security.
\end{IEEEbiography}

\vspace{-3em}

\begin{IEEEbiography}[{%
\includegraphics[width=1in,height=1.25in,clip,keepaspectratio]{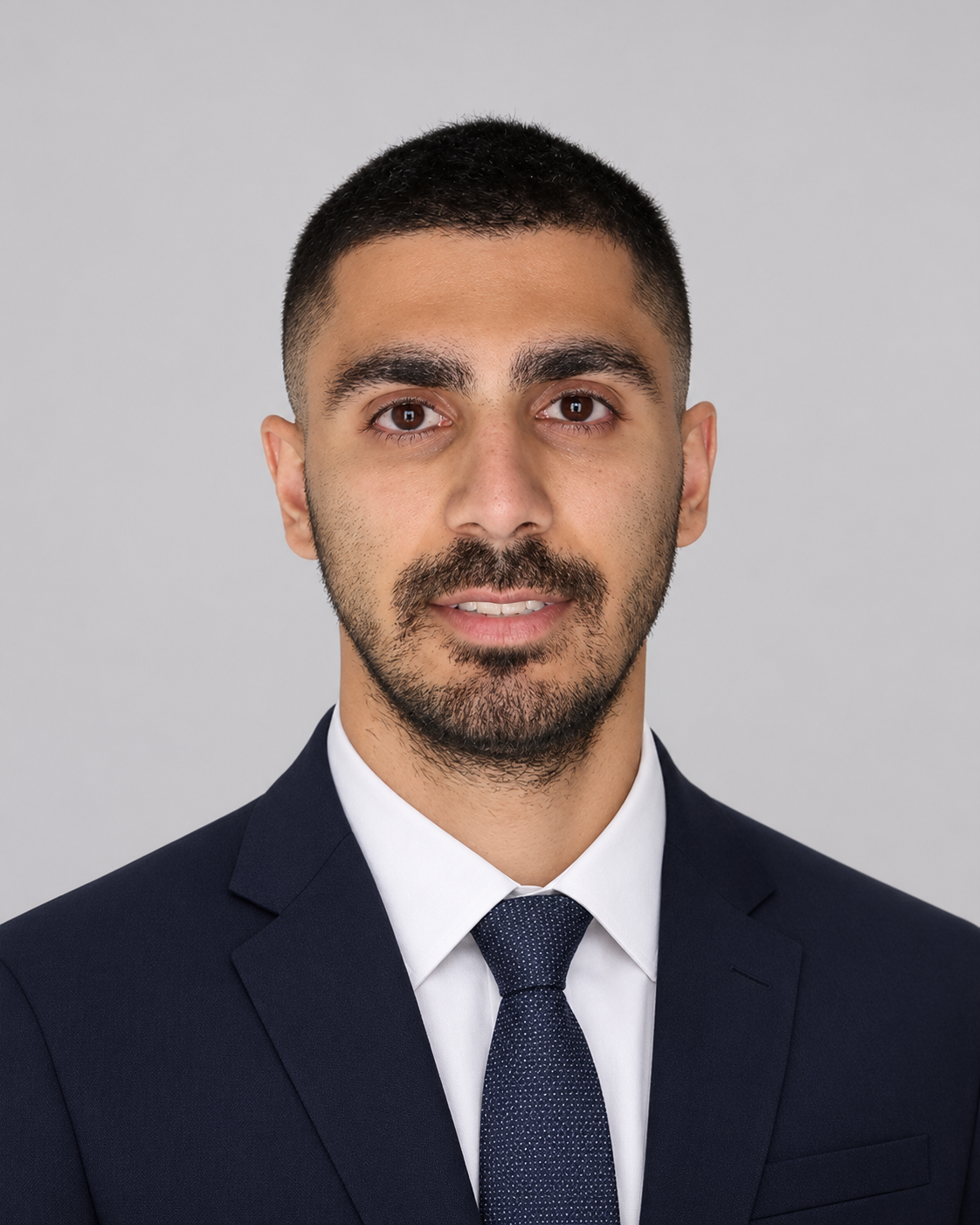}}]{Parsa Mirfasihi} is pursuing the Ph.D. degree in electrical and computer engineering at the University of Arizona, Tucson, AZ, USA, where he is a Herbold Fellow and a Graduate Research Assistant with the PRISM Laboratory. He received the M.S. degree in electrical and computer engineering from San Francisco State University, San Francisco, CA, USA, in 2026. His research interests include hardware security and trustworthiness, printed circuit board assurance, trustworthy artificial intelligence, and machine learning for electronic design automation.
\end{IEEEbiography}

\vspace{-3em}

\begin{IEEEbiography}[{%
\includegraphics[width=1in,height=1.25in,clip,keepaspectratio]{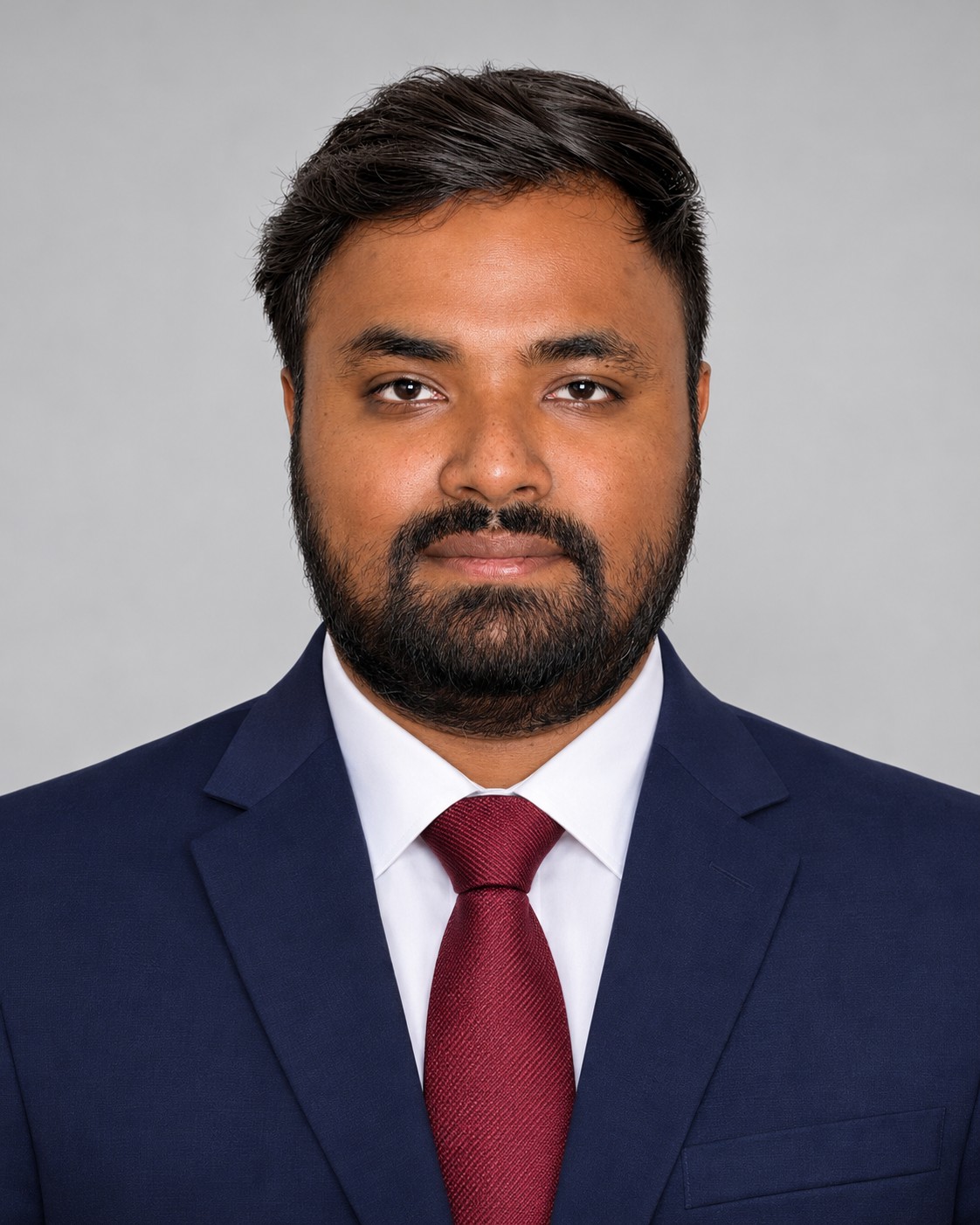}}]{Muhtasim Alam Chowdhury} is a Ph.D. candidate with the School of Electrical, Computing, and Software Engineering at the University of Arizona, Tucson, AZ, USA, where he received his M.S. degree. He is a Graduate Research Associate with the PRISM Laboratory. His research interests include hardware security and trust, side-channel analysis, secure and reliable in-memory computing, emerging memory technologies, and trustworthy AI hardware. He is a recipient of the Herbold Fellowship and was selected as a DAC Young Fellow in 2024 and 2025.
\end{IEEEbiography}

\vspace{-3em}

\begin{IEEEbiography}[{%
\includegraphics[width=1in,height=1.25in,clip,keepaspectratio]{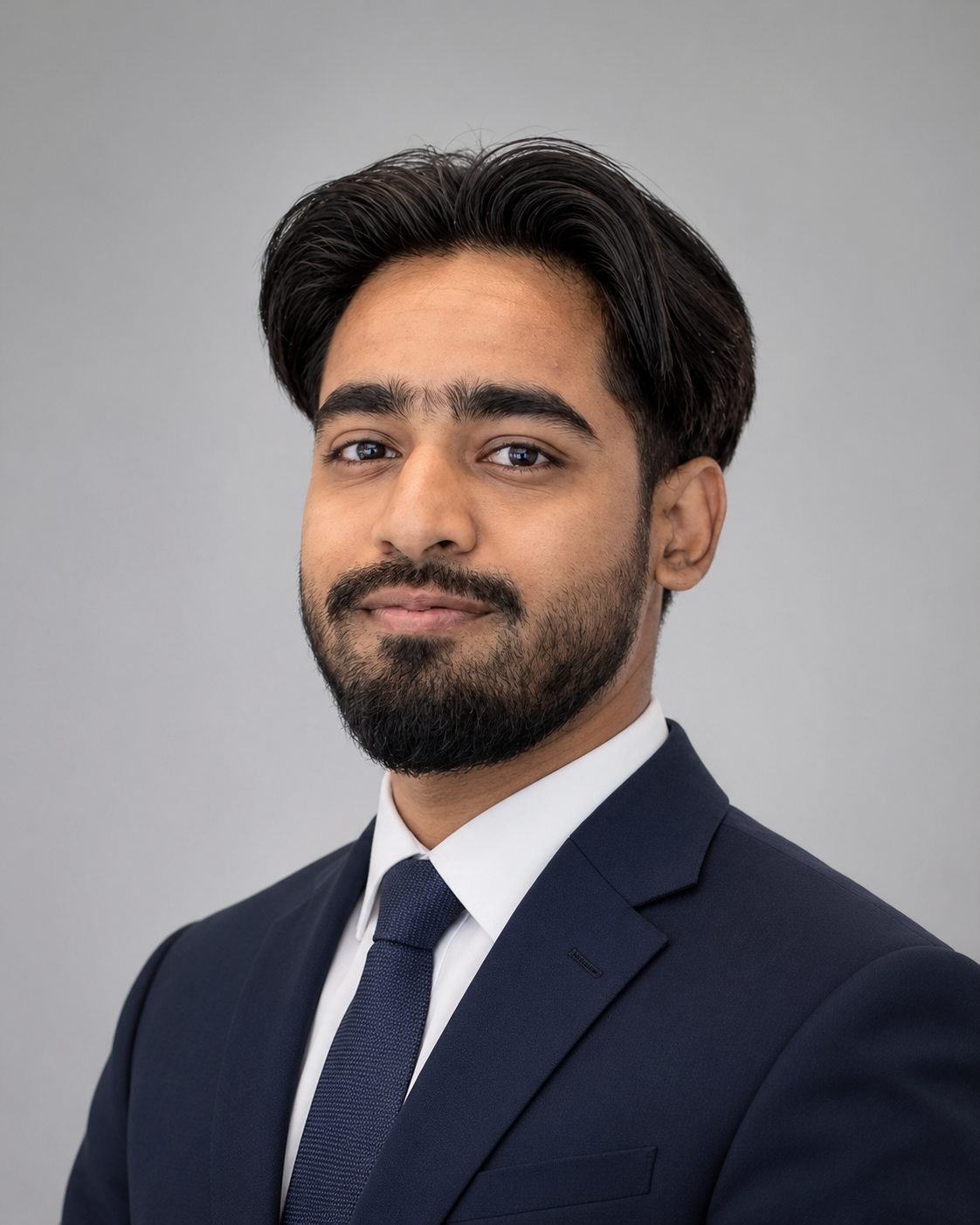}}]{Md Sadman Shahil} is an undergraduate student in Computer Science and Engineering at the University of Arizona, Tucson, AZ, USA, and an undergraduate researcher at the PRISM Lab. His research interests include secure hardware design, hardware vulnerability assessment, agentic AI, and AI-driven automation for scaling business operations.
\end{IEEEbiography}

\vspace{-3em}

\begin{IEEEbiography}[{%
\includegraphics[width=1in,height=1.25in,clip,keepaspectratio]{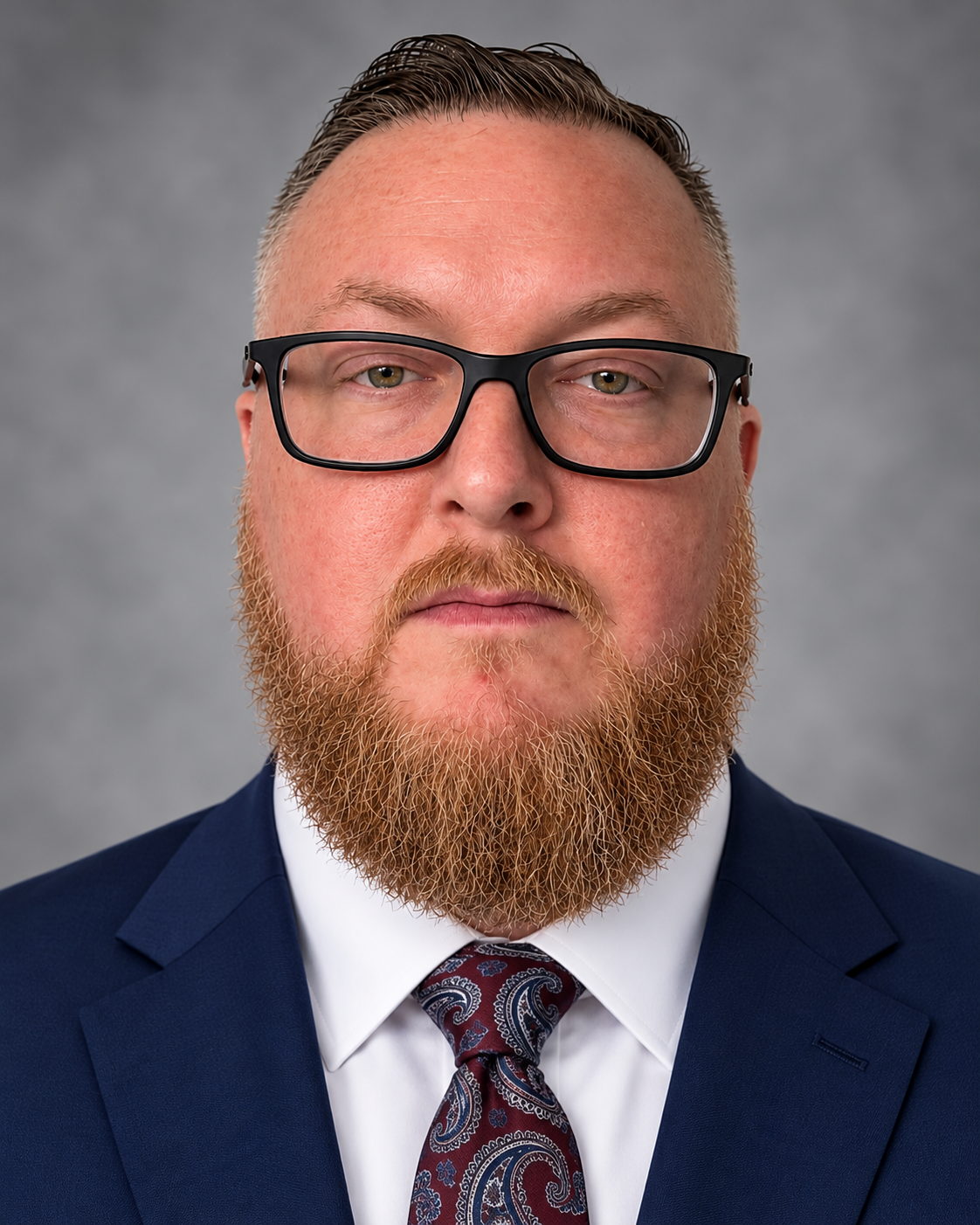}}]{Josh Dean} is a Ph.D. student in Electrical, Computing, and Software Engineering at the University of Arizona. His research focuses on software and systems security, as well as applications of agentic AI to cybersecurity.
\end{IEEEbiography}

\vspace{-3em}

\begin{IEEEbiography}[{%
\includegraphics[width=1in,height=1.25in,clip,keepaspectratio]{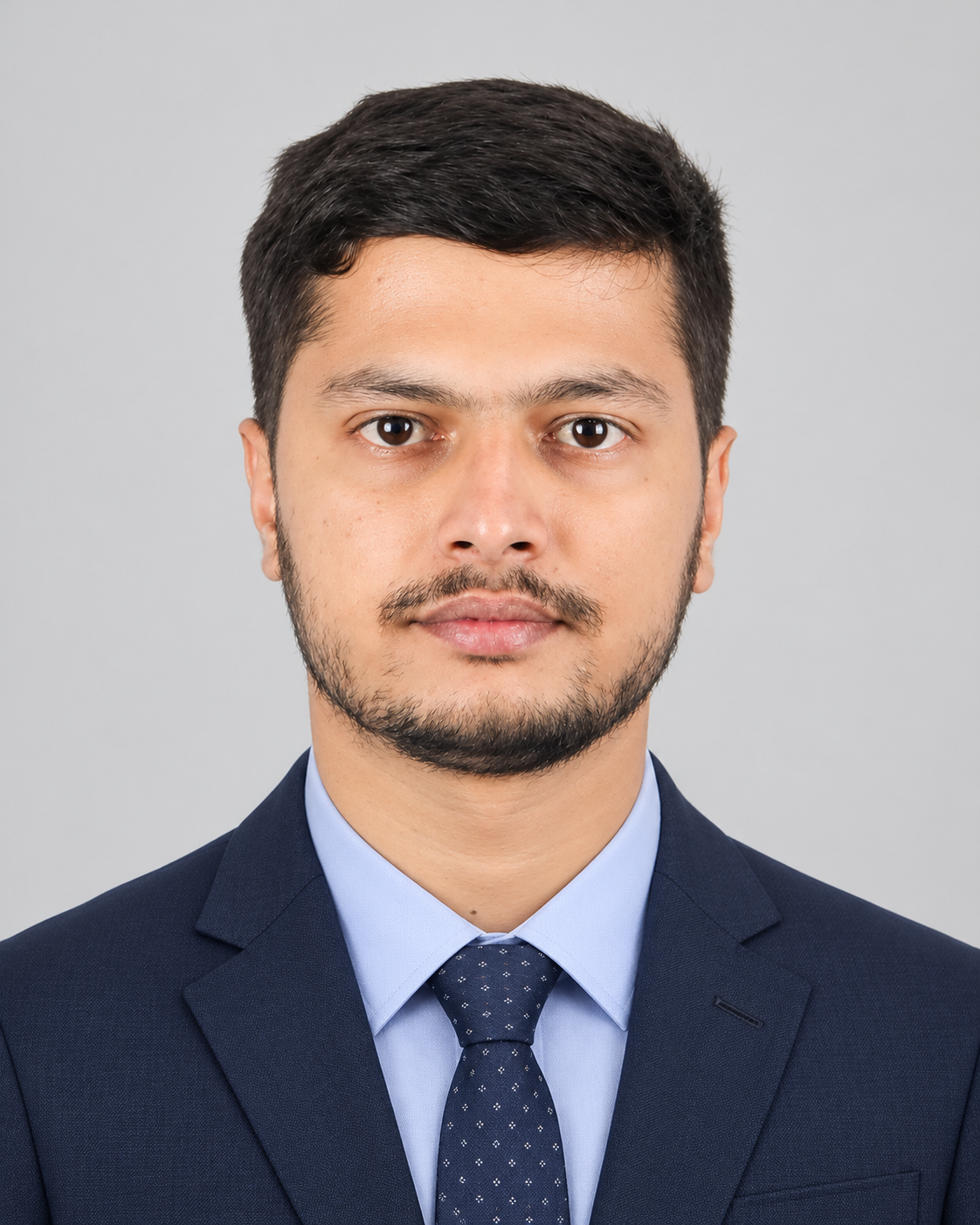}}]{Sujan Ghimire} is a Ph.D. student in Software Engineering at the University of Arizona, Tucson, AZ, USA. His research interests include software and hardware security, firmware security, binary analysis and hardening, and AI-assisted vulnerability detection. He is a student member of IEEE and a member of ACM.
\end{IEEEbiography}

\vspace{-3em}

\begin{IEEEbiography}[{%
\includegraphics[width=1in,height=1.25in,clip,keepaspectratio]{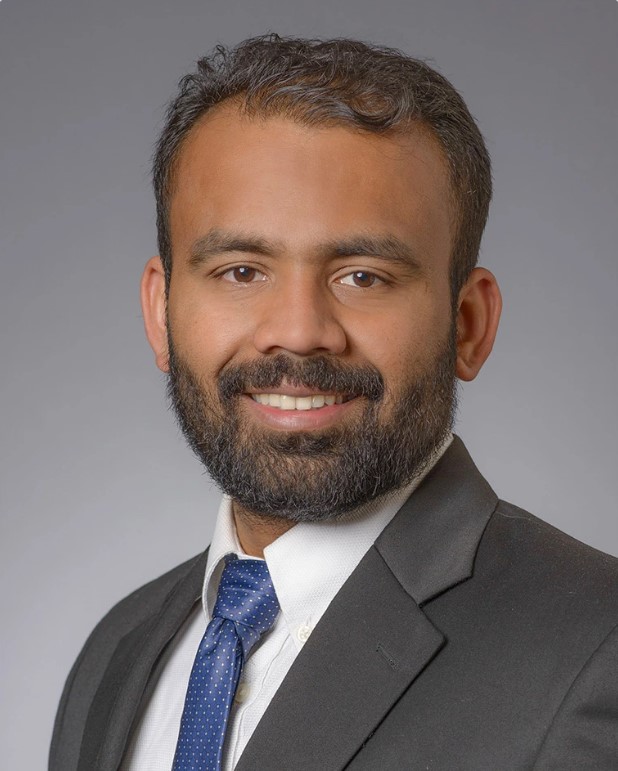}}]{Pratik Satam} received the bachelor's degree in electronics and telecommunications engineering from Mumbai University, in 2013, and the master's and Ph.D. degrees from the Department of Electrical and Computer Engineering, The University of Arizona, in 2015 and 2019, respectively. He is currently a Research Assistant Professor with The University of Arizona. His research interests include network security, IoT security, and the application of machine learning to cybersecurity.
\end{IEEEbiography}

\vspace{-3em}

\begin{IEEEbiography}[{%
\includegraphics[width=1in,height=1.25in,clip,keepaspectratio]{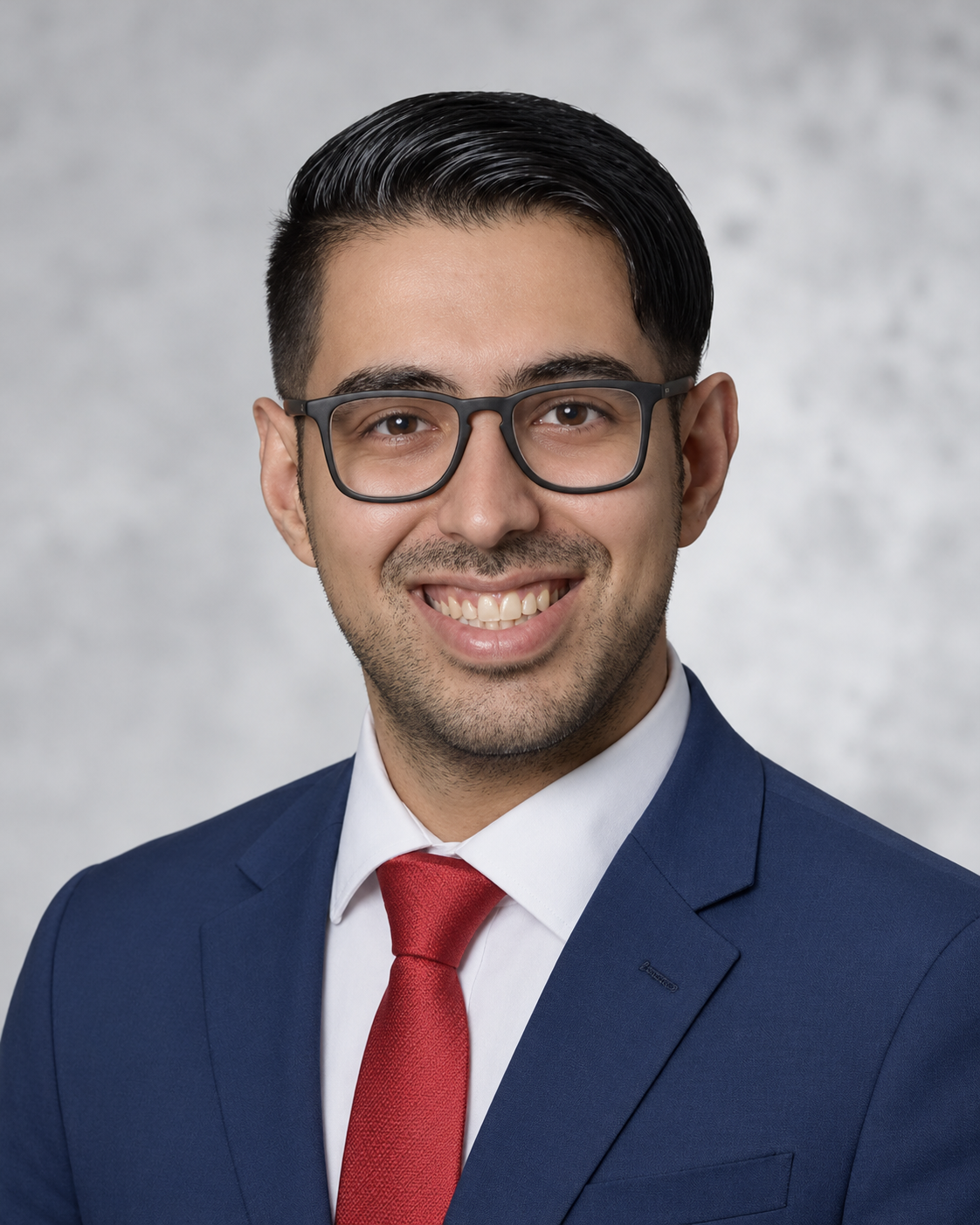}}]{Soheil Salehi} is a Tenure-Track Assistant Professor in the School of Electrical, Computing, and Software Engineering at the University of Arizona, a Fellow of the Center for Semiconductor Manufacturing (CSM), and the Director of the Power-efficient, Resilient, Intelligent, and Secure Microsystems (PRISM) Lab. Before joining the University of Arizona in August 2022, he served as an NSF-Sponsored Computing Innovation Fellow (CIFellow) and Postdoctoral Research Fellow at the University of California, Davis. He received his Ph.D. and M.S. in Computer Engineering from the University of Central Florida. His research spans hardware security and secure AI hardware design, emerging architectures and resilient low-power VLSI, and generative AI for chip design and workforce development.
\end{IEEEbiography}

\end{document}